\documentclass[final, 12pt]{article}

\usepackage[utf8]{inputenc}
\usepackage{geometry,setspace}
\usepackage{pdfpages,fixme}
\usepackage[title]{appendix}
\usepackage{soul}
\usepackage[position=top]{subcaption}

\usepackage{booktabs, caption, widetable, threeparttable}
\usepackage{tikz}
\usetikzlibrary{arrows,	petri, topaths}
\usepackage{rotating, graphicx, lscape, xr-hyper, pgf, float, color}
\usepackage{pgfplots}
\usepgfplotslibrary{groupplots}
\usepgfplotslibrary{fillbetween}
\pgfplotsset{compat=1.18}
 
\usepackage[authoryear,longnamesfirst]{natbib}
\usepackage{bibentry}

\usepackage{url}
\usepackage[colorlinks = true, allcolors = blue]{hyperref}
\usepackage[inline]{enumitem}
\usepackage{listings}
\usepackage[reftex]{theoremref}
\usepackage{amsmath, amsthm, amssymb, bm, mathtools, amsfonts, subdepth}
\mathtoolsset{showonlyrefs}

\theoremstyle{remark}
\newtheorem{remark}{Remark}
\newtheorem{innercustomrem}{Remark}
\newenvironment{customrem}[1]
    {\renewcommand\theinnercustomrem{#1}\innercustomrem}
    {\endinnercustomrem}

\theoremstyle{definition}
\newtheorem*{example}{Example}
\newtheorem{case}{Case}

\newtheorem{innercustomthm}{Case}
\newenvironment{customthm}[1]
    {\renewcommand\theinnercustomthm{#1}\innercustomthm}
    {\endinnercustomthm}

\theoremstyle{plain}
\newtheorem{thm}{Theorem}
\newtheorem{assumption}{Assumption}
\newtheorem{lemma}{Lemma}

\newtheorem{innercustomass}{Assumption}
\newenvironment{customass}[1]{
\renewcommand\theinnercustomass{#1}\innercustomass}{\endinnercustomass}

\usepackage{fixme}

\newcommand{\bunderline}[1]{\underline{#1\mkern-4mu}\mkern4mu }
\DeclarePairedDelimiter{\abs}{\lvert}{\rvert}
\DeclarePairedDelimiter{\norm}{\lVert}{\rVert}

\newcommand\inverse{^{-1}}
\newcommand{\R}{\mathbb{R}}
\newcommand{\N}{\mathbb{N}}

\newcommand{\E}{\mathbb{E}}

\newcommand{\GLR}{\mathrm{GLR}}

\title{ Approximately Parallel Trends

}

\author{
    Nikolaj A. Harmon\thanks{University of Copenhagen; \href{mailto:nikolaj.harmon@econ.ku.dk}{nikolaj.harmon@econ.ku.dk}.}\and 
    Timo Schenk\thanks{Erasmus University Rotterdam and Tinbergen Institute; \href{mailto:schenk@ese.eur.nl}{schenk@ese.eur.nl}.}\and 
    Mikkel Sølvsten\thanks{Aarhus University; \href{mailto:miso@econ.au.dk}{miso@econ.au.dk}. \protect \\ 
    We thank Ulrich M\"uller, Samuel Engle, and colleagues at ACE 2025, DAEINA 2025, SMU, NTU, Princeton, Tinbergen Institute, CBS, Bonn, Lund, Copenhagen, IAAE 2026, IPDC 2026, Bristol ESG 2026, Maastricht and Florida State for insightful comments. Jose M. Cueto provided excellent research assistance. Mikkel S{\o}lvsten acknowledges financial support from the Danish National and Aarhus University Research Foundations (Aarhus Center for Econometrics, DNRF grant DNRF186 and AUFF grant AUFF-E-2022-7-3).}}

\date{December 2026}

\begin{document}

\maketitle

\begin{abstract}
    \noindent

    Canonical event study designs require parallel trends but are also applied when this assumption is hard to defend or pre-trend tests show economically small but significant violations. To rationalize this practice, we reinterpret event studies as function approximation: rather than assuming exact parallel trends, researchers treat the control group's outcome path as a local approximation to the treatment group’s counterfactual outcome path. Standard inference is invalid under this interpretation because it ignores uncertainty about the implied approximation error. We develop inference procedures that use pre-treatment data to account for this uncertainty and remain valid when parallel trends hold only approximately.

\bigskip
    

\bigskip
    

\end{abstract}

\clearpage

\section{Introduction}
Canonical event study or difference-in-differences designs require that the parallel trends assumption is known to hold: mean untreated outcomes for the treatment and control groups must evolve identically over time. As noted in previous work, however, this requirement is sometimes at odds with current applied practice, e.g.,~\cite{rambachan_more_2023}. Often, event study designs are applied in settings where trends are unlikely to be exactly parallel across the treatment and control groups. In this paper, we propose a formal framework that resolves this tension by allowing parallel trends to hold only approximately. We then develop a new method for conducting valid inference within this framework.\looseness=-1

Our approach is motivated by two observed tensions between the required parallel trends assumption and current applied practice. In many applied event studies, the treatment group is defined as units experiencing some life or policy event, while the control group is defined simply as observationally similar units that do not experience the event or experience it only later. Since the incidence of such events can reflect unobserved factors and decisions, however, a host of possible theories typically predict at least \emph{some} differential trends in outcomes for the two groups~\citep[see, e.g.,][]{ghanem_when_2026}. Importantly, this tension is not resolved by the common practice of examining differences in observed trends prior to treatment. If parallel trends can fail, standard inference methods can become invalid when conducted conditional on passing pre-trend tests (see discussions in~\cite{rothPretestCautionEventStudy2022} and~\cite{dechaisemartin2026inferenceconditionalrejectingpretest}). A second, separate tension concerns how applied researchers respond when such pre-trend tests show statistically significant but economically small trend differences. In such cases, applied researchers sometimes proceed with the event study design, despite parallel trends being formally rejected by the data.

Rather than reject the uses of event studies in the empirical settings described above, we present a modified framework that rationalizes them. Our framework formally reinterprets event studies as a form of local function approximation: Rather than imposing exact parallel trends, researchers conducting event studies only treat the control group as providing a useful approximation to the untreated outcome path in the treatment group, locally around the time of treatment onset. If the approximation is sufficiently good, we show that standard event study estimands will be informative about the treatment effects of interest. This rationalizes the use of event studies in the settings described above: Event studies may well be informative even if exact parallel trends are hard to argue ex ante. Moreover, while pre-trend differences can inform us about the quality of the implied approximation, statistically nonzero pre-trend differences do not imply that the design must be discarded entirely.

Despite rationalizing a broader use of event study designs, we show that our reinterpretation renders standard event study inference invalid. When parallel trends do not hold exactly, the control group's mean outcome path only imperfectly proxies the untreated potential outcomes in the treatment group, and the resulting approximation error drives a wedge between treatment effect estimators and the true treatment effects. Viewing the approximation error as unknown and stochastic introduces uncertainty beyond the usual sampling error. Because standard inference procedures fail to account for this, they understate the overall uncertainty about treatment effects and lose size control.

In two steps, we proceed to develop a procedure for treatment effect inference that remains valid in our framework. Motivated by standard ideas from function approximation and current best practices observed in applied work, we first propose a set of distributional restrictions on the approximation error. These restrictions are weaker than the usual parallel trends assumption and aim to formalize what applied researchers consider plausible when conducting event studies under what we refer to as \emph{approximately parallel trends}. Together with regularity conditions on the behavior of the usual sampling error, the restrictions allow us to derive a limit experiment that characterizes the joint asymptotic behavior of standard pre- and post-treatment estimators. The estimators turn out to be jointly asymptotically Gaussian with a covariance matrix that depends on the usual sampling error covariance plus a new scalar nuisance parameter governing how good an approximation the control group can be expected to deliver in the given setting. 

Second, we use this limit experiment to propose an inference procedure that we show delivers uniform size control without knowledge of the approximation quality, even with a fixed number of pre-treatment periods. The procedure is based on a generalized likelihood ratio statistic formed on the full vector of pre- and post-treatment estimates. Despite delivering uniform size control over all values of the nuisance parameter, the procedure maintains power against a wide range of alternatives because the pre-treatment estimates are informative about how well the control group approximates the untreated potential outcomes in the treatment group. Taking as inputs the usual pre- and post-treatment estimates and a conventional estimate of their sampling error covariance matrix, our procedure delivers confidence intervals for treatment effects that account for uncertainty about the extent of deviations from exact parallel trends.

Using analytical results, simulations, and an empirical application building on~\cite{deschenes2017defensive}, we illustrate several intuitive and attractive features of our inference procedure. Compared with efficient inference under exact parallel trends, our procedure always produces wider confidence intervals because it accounts for uncertainty about deviations from parallel trends. The width of our proposed confidence interval tends to increase with the magnitude of the estimated pre-trend violations since larger violations in the pre-periods indicate larger possible deviations in the post period. As a power benchmark, we also compare our procedure to an infeasible oracle test that imposes approximately parallel trends but knows the nuisance parameter governing the quality of the approximation. We find that the power loss relative to the oracle falls with the number and precision of the pre-trend estimates. Indeed, as the number of pre-trend estimates grows, we show that our procedure becomes asymptotically equivalent to the oracle test. This convergence is rapid in our simulations; with five pre-trend estimates and the covariance matrix from~\cite{deschenes2017defensive}, the power loss relative to the oracle test never exceeds 15 percentage points.

While we focus our main exposition on the canonical sharp event study design and differences-in-differences estimators, our inference procedure and theoretical results apply immediately to any estimator that can be viewed as subject to sampling and approximation errors satisfying our restrictions. We show how this extends our procedure to the common case of event studies with staggered treatment timing or conditioning on covariates. 

Our analysis relates to several strands of literature that discuss the usage of pre-treatment data in the context of the parallel trends assumption.~\cite{langPromisePitfallsDifferencesinDifferences2020} and~\cite{rothPretestCautionEventStudy2022} discuss the need to justify parallel trends and the pitfalls of relying solely on pre-tests, while~\cite{dechaisemartin2026inferenceconditionalrejectingpretest} add nuance by highlighting when pre-testing can reduce bias.~\cite{detteTestingEquivalencePreTrends2024} and~\cite{bilinskiNothingSeeHere2026} propose equivalence tests requiring sufficient evidence in favor of parallel trends.~\cite{mikhaeil2026validinferencetestingviolations} propose an extrapolation assumption that motivates pre-trend testing and a subsequent correction to inference conditional on passing pretests. 

Most closely related is previous work on inference by~\cite{manski2018right,rambachan_more_2023} and~\cite{kwon_empirical_2024}, which explicitly allows for violations of parallel trends. Viewed through the lens of our framework, these papers are complementary approaches that rely on different restrictions on the approximation error.~\cite{manski2018right} and~\cite{rambachan_more_2023} impose conditional support restrictions that bound the extent of post-treatment approximation error relative to the pre-treatment errors. This leads to a partial identification approach that offers researchers great flexibility in tailoring restrictions to their specific application but may require sensitivity analyses over a wide range of plausible restrictions.~\cite{kwon_empirical_2024} instead show how to apply Bayesian inference tools by specifying parametric priors on the approximation errors. Our inference procedure differs by imposing distributional restrictions on the approximation error within a frequentist framework.

More broadly, our framework connects event study designs to the literature on inference under approximate moment conditions~\citep[e.g.,][]{andrewsMeasuringSensitivityParameter2017,armstrong2021sensitivity}. As in these papers, we treat the identifying moments as approximate and account for the resulting misspecification when conducting inference. In contrast to their deterministic support restrictions on the moment values, we model the moment deviations as stochastic, an idea with precedents in the literature on models defined by moment conditions~\cite[e.g.,][]{conley2012plausibly,chernozhukovPlausibleGMMQuasiBayesian2026}. A key advantage of this approach in an event-study design is that the pre-treatment data can be used to infer some distributional features of the deviations.\looseness=-1

A complementary strand of the literature seeks to remove, rather than account for, the bias from non-parallel trends by bringing in additional data and assumptions.~\cite{freyaldenhovenPreeventTrendsPanel2019}, \cite{callaway2023treatment}, and~\cite{brown2025dynamic} exploit exclusion restrictions on additional covariates to remove such biases. Within interactive fixed effects models, the estimators in~\cite{arkhangelsky2021synthetic} and~\cite{brown2026direct} achieve the same goal under assumptions on the structure of the confounding factors. Our use of stochastic restrictions on counterfactual evolution is also related to~\cite{botosaru2023forecasted}, who establish conditions under which forecasts based on pre-treatment outcomes yield unbiased treatment-effect estimators in settings without a control group.

The remainder of this paper is structured as follows. Section~\ref{sec: DiD} presents our framework, which reinterprets event studies as a form of function approximation, and shows that standard inference fails to account for the uncertainty arising from approximation error. Section~\ref{sec:distributional_result} derives the asymptotic distribution of event-study estimators when imposing the \emph{approximately parallel trends} assumption. Section~\ref{sec:inference} develops and discusses our proposed inference procedure, and Section~\ref{sec: recommend} concludes with practical recommendations.

\section{Event study designs as function approximation}
\label{sec: DiD}

In this section, we present a framework that views event study designs as a form of approximation that does not require parallel trends to hold with certainty. We start by extending the canonical event study framework to allow for uncertainty about the identifying assumption and then compare this to current applied practices. Finally, we discuss how this framework can be interpreted as a form of function approximation.

\subsection{Event study designs with identification uncertainty}
\label{sec: identifUnc}

The key aim of our framework is to allow for uncertainty about possible deviations from the identifying assumption of parallel trends. Formally, we introduce this via an unobserved study-level random variable $\omega$ summarizing aggregate circumstances shared by all observations in the study setting. Crucially, these circumstances include shocks that potentially affect the untreated outcome paths of the treatment and control groups differently. For a given event study, we treat the data as pertaining to \emph{one} realization of $\omega$ and a corresponding sample of observations. As a consequence, even in large samples, the data can at most recover $\omega$-specific means. Variation in $\omega$ can therefore generate uncertainty about whether and how standard estimands differ from the treatment effect of interest.

Conditional on $\omega$, our framework matches the canonical sharp event study design. A sample of $n_1$ units receives treatment from time $t=1$ onwards. These eventually treated units are indicated by the observed treatment variable $D_i$ being equal to one. The causal parameter of interest is the study-specific average treatment effect on the treated (ATT) in some post-treatment period $t \ge 1$ defined as 
\begin{align} \label{eq: ATTdef}
    \tau_t(\omega) = \E[Y_{it}^1-Y_{it}^0 \mid \omega, D_i=1],
\end{align}
where $Y_{it}^1$ and $Y_{it}^0$ are the potential outcomes (for unit $i$ in period $t$) in the presence and absence of treatment, respectively. Consistent with the usual emphasis on internal validity, we target $\tau_t(\omega)$, the ATT in the study's realized setting. By contrast, statements about $\E[\tau_t(\omega)]$ would require additional restrictions on how the treatment effects vary across study environments, which we do not discuss in this paper. For expositional convenience, we will henceforth suppress the dependence of $\tau_t(\omega)$ on $\omega$, and we refer to it as the ATT. All results below extend to a weighted combination of ATTs across post-treatment periods, $\sum_{t\ge 1} v_t \tau_t$, with known weights $v_t$. Examples include the average ATT over the post-treatment window and the change in the ATT between two horizons.

The researcher observes outcomes for a balanced panel of treated units over a small number of periods, $t=-\bunderline{T},\dots,\bar T$. We make the standard assumption of no anticipatory effects in the pre-treatment periods $t \le 0$ so that the observed outcomes are
\begin{align}\label{eq: noanti}
    Y_{it} = \begin{cases}
        Y_{it}^1, & \text{if } t \in \{1,\dots,\bar T\}, \\
        Y_{it}^0, & \text{if } t \in \{-\bunderline{T},\dots,0\}, \\
    \end{cases}
    \quad \text{for } D_i = 1.
\end{align}
In the post-treatment periods, the treated group identifies $\E[Y_{it}^1 \mid \omega, D_i=1]$, but it does not identify the relevant counterfactual $\E[Y_{it}^0 \mid \omega, D_i=1]$. This fundamental identification problem is addressed by leveraging observations for a group of $n_0$ control units, indicated by $D_i=0$. The control group is observed in the same periods as the treated group but is not affected by the treatment. Their observed outcomes, therefore, equal their untreated potential outcomes, $Y_{it} = Y_{it}^0$.

\subsection{Exact parallel trends and current applied practice}

To leverage the control group, the standard parallel trends assumption requires that mean untreated outcomes change identically over time across the treatment and control groups in the realized study setting. In the notation of our framework, this corresponds to assuming\looseness=-1
\begin{align}
    \label{eq: partrends}
    \E[Y_{it}^0 - Y_{i,t-1}^0 \mid \omega, D_i=1] = \E[Y_{it}^0 - Y_{i,t-1}^0 \mid \omega, D_i=0] \quad \text{for all } t.
\end{align}
Rewriting~\eqref{eq: partrends} shows that the missing counterfactual $\E[Y_{it}^0 \mid \omega, D_i=1]$ is then identified.\looseness=-1

Motivated by the parallel trends assumption, a common applied practice is to report the difference-in-differences (DiD) estimators $\hat \beta_t = \frac{1}{n_1}\sum_{i : D_i =1} (Y_{it} - Y_{i0})   -  \frac{1}{n_0}\sum_{i : D_i = 0} (Y_{it} - Y_{i0})$ using period $0$ as the baseline and targeting the estimands\footnote{Other choices of baseline period are possible, but the most recent pre-treatment period is often chosen on grounds of efficiency~\citep{harmon2024} or because it is perceived to be least sensitive to parallel trends violation~\citep{marcus2021role}. %
}
\begin{align}\label{eq:beta}
    \beta_t(\omega) & = \E[Y_{it} -Y_{i0} \mid \omega, D_i=1] -  \E[Y_{it} - Y_{i0} \mid \omega, D_i=0]  \quad \text{for all } t.
\end{align}
The parallel trends assumption implies that the pre-treatment DiD estimands are zero ($\beta_t(\omega) = 0$ for $t \le 0$), while the post-treatment DiD estimands correspond to the ATTs ($\beta_t(\omega) = \tau_t$ for $t\geq1$). Accordingly, standard inference procedures are applied to post-treatment DiD estimators to conduct inference about the ATTs.\looseness=-1

As discussed in the introduction, these applied practices are subject to some well-known tensions. Despite building on the parallel trends assumption, event study designs are commonly applied in settings with substantial uncertainty about whether this assumption holds. This uncertainty is evidenced in the practice of trying to verify the assumption by reporting pre-treatment estimates and comparing them to zero. However, pre-trend tests cannot guarantee that parallel trends hold, so inference imposing this assumption can still be misleading even when conducted only after the pre-trend test passes \citep{rothPretestCautionEventStudy2022}. Moreover, if pre-trend testing formally rejects parallel trends in a given setting, imposing the assumption would seem wholly unjustified. Yet when the statistically nonzero pre-trend estimates are sufficiently small in magnitude, applied researchers sometimes proceed with inference and report standard confidence intervals also in such settings.

\subsection{Local function approximation}

In our view, the tensions above can be usefully resolved by reinterpreting what applied researchers aim to do in an event study design. Rather than imposing exact parallel trends, we propose that applied researchers view the control group as providing only an approximation to the treatment group's counterfactual outcomes. To illustrate the connection between event study designs and local-in-time function approximation, we introduce the following function notation for the untreated potential outcome paths in the treatment and control groups\looseness=-1
\begin{align}
    f(t;\omega) = \E[Y_{it}^0 \mid \omega,D_i=1]
        \quad \text{and} \quad 
    g(t;\omega) = \E[Y_{it}^0 \mid \omega,D_i=0].
\end{align}
In this notation, the fundamental identification problem in event study designs stems from the fact that the full path of $f(\cdot;\omega)$ is not identified. For a given realization of $\omega$, $f(t;\omega)$ is identified for $t\le 0$ but not for $t > 0$. The ATT of interest is defined for $t \ge 1$, however, and a simple manipulation of \eqref{eq: ATTdef} shows that it depends on $f(t;\omega)$ as follows:
\begin{align} \label{eq: ATTin_f}
    \tau_t = \E[Y_{it} \mid \omega, D_i=1] - f(t;\omega).
\end{align}

Meanwhile, $g(t;\omega)$ is identified for all $t$. Accordingly, the key identification step in event study designs can be viewed as constructing a local approximation for $f(t;\omega)$ by extrapolation with the evolution of $g(\cdot;\omega)$ around the most recent pre-treatment period~$t = 0$. The approximation is defined as
\begin{align}
    f_A(t;\omega) = f(0;\omega) + \big( g(t;\omega)-g(0;\omega) \big).
\end{align}
and the usual DiD estimand arises simply by replacing $ f(t;\omega)$ with~$f_A(t;\omega)$ in~\eqref{eq: ATTin_f}:
\begin{align}
    \beta_t(\omega) &= \E[Y_{it} \mid \omega, D_i=1] - f_A(t;\omega) \\
     &= \E[Y_{it} -Y_{i0} \mid \omega, D_i=1] -  \E[Y_{it} - Y_{i0} \mid \omega, D_i=0].
\end{align}

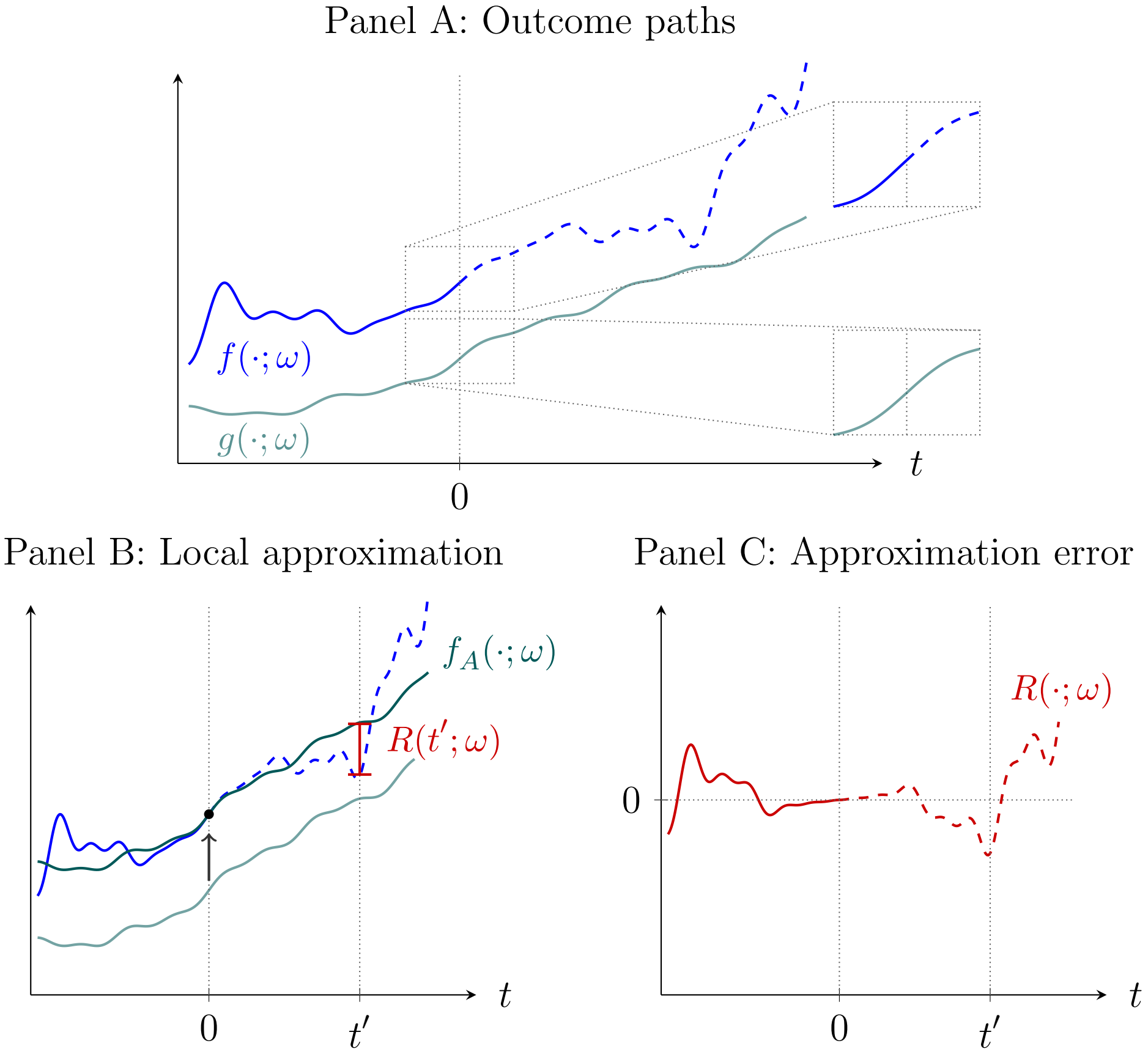
\begin{figure}[hbt]
    \centering
    \providecommand{\outcomepathscale}{1}
\providecommand{\outcomepathtitlefont}{\relax}
\providecommand{\outcomepathaxisfont}{\relax}
\begin{tikzpicture}[scale=\outcomepathscale]
\begin{groupplot}[
    group style={group size=1 by 1},
    width=9.2cm,
    height=5.8cm,
    xmin=-2.6, xmax=3.9,
    ymin=0.2, ymax=2.25,
    axis lines=left,
    xlabel={$t$},
    xtick={0},
    ytick=\empty,
    tick style={black},
    title style={font=\outcomepathtitlefont},
    tick label style={font=\outcomepathaxisfont},
    every axis x label/.style={at={(ticklabel* cs:1.02)},anchor=west,font=\outcomepathaxisfont},
    every axis y label/.style={at={(ticklabel* cs:1.02)},anchor=south,font=\outcomepathaxisfont}
]

\nextgroupplot[
    title={Panel A: Outcome paths},
    clip=false
]

\addplot[thick, blue, domain=-2.5:0, samples=200]
        {1.15 + 0.18*x + 0.02*x^2
         + 0.05*sin(deg(1.6*x))
         + 0.025*sin(deg(4.4*x))
         + 0.014*sin(deg(9.3*x))
         + (0.05*abs(x) + 0.045*x^2)
             *(0.72*sin(deg(2.6*x)) + 0.30*sin(deg(7.9*x)) + 0.18*sin(deg(13.7*x)))};
\addplot[thick, blue, dashed, domain=0:3.2, samples=200]
        {1.15 + 0.18*x + 0.02*x^2
         + 0.05*sin(deg(1.6*x))
         + 0.025*sin(deg(4.4*x))
         + 0.014*sin(deg(9.3*x))
         + (0.05*abs(x) + 0.045*x^2)
             *(0.72*sin(deg(2.6*x)) + 0.30*sin(deg(7.9*x)) + 0.18*sin(deg(13.7*x)))};

\addplot[thick, teal!70!black, opacity = 0.55, domain=-2.5:3.2, samples=200]
    {0.75 + 0.18*x + 0.02*x^2
     + 0.05*sin(deg(1.6*x))
     + 0.025*sin(deg(4.4*x))
     + 0.014*sin(deg(9.3*x))};

\node[font=\small, blue, anchor=north] at (axis cs:-1.8,{1.15 + 0.18*(-2.35) + 0.02*(-2.35)^2 + 0.05*sin(deg(1.6*(-2.35))) + 0.025*sin(deg(4.4*(-2.35))) + 0.014*sin(deg(9.3*(-2.35))) + (0.05*abs(-2.35) + 0.045*(-2.35)^2)*(0.72*sin(deg(2.6*(-2.35))) + 0.30*sin(deg(7.9*(-2.35))) + 0.18*sin(deg(13.7*(-2.35))) )}) {$f(\cdot;\omega)$};
\node[font=\small, teal!70!black, opacity = 0.65, anchor=north] at (axis cs:-1.8,{0.75 + 0.18*(-2.35) + 0.02*(-2.35)^2 + 0.05*sin(deg(1.6*(-2.35))) + 0.025*sin(deg(4.4*(-2.35))) + 0.014*sin(deg(9.3*(-2.35)))}) {$g(\cdot;\omega)$};

\addplot[black!60, densely dotted] coordinates {(0,0.2) (0,2.25)};
\node[font=\small, anchor=north] at (axis cs:0,0.2) {};

\draw[black!60, densely dotted] (axis cs:-0.5,1.0) rectangle (axis cs:0.5,1.34);
\draw[black!60, densely dotted] (axis cs:-0.5,0.62) rectangle (axis cs:0.5,0.96);

\draw[black!60, densely dotted] (axis cs:3.45,1.55) rectangle (axis cs:4.80,2.1);
\draw[black!60, densely dotted] (axis cs:3.45,0.35) rectangle (axis cs:4.80,0.9);

\draw[black!60, densely dotted] (axis cs:-0.5,1.34) -- (axis cs:3.45,2.10);
\draw[black!60, densely dotted] (axis cs:0.5,1.0) -- (axis cs:4.80,1.55);

\draw[black!60, densely dotted] (axis cs:0.5,0.96) -- (axis cs:4.80,0.9);
\draw[black!60, densely dotted] (axis cs:-0.5,0.62) -- (axis cs:3.45,0.35);

\pgfmathsetmacro{\zoomzero}{0.5*(3.45 + 4.8)}

\addplot[black!60, densely dotted] coordinates {(\zoomzero,0.35) (\zoomzero,0.9)};
\addplot[black!60, densely dotted] coordinates {(\zoomzero,1.55) (\zoomzero,2.1)};

\pgfmathsetmacro{\fzbase}{1.15
    + 0.18*(-0.35)
    + 0.02*(-0.35)^2
    + 0.05*sin(deg(1.6*(-0.35)))
    + 0.025*sin(deg(4.4*(-0.35)))
    + 0.014*sin(deg(9.3*(-0.35)))
    + (0.05*abs(-0.35) + 0.045*(-0.35)^2)
       *(0.72*sin(deg(2.6*(-0.35)))
         + 0.30*sin(deg(7.9*(-0.35)))
         + 0.18*sin(deg(13.7*(-0.35))))}
\pgfmathsetmacro{\gzbase}{0.75
    + 0.18*(-0.35)
    + 0.02*(-0.35)^2
    + 0.05*sin(deg(1.6*(-0.35)))
    + 0.025*sin(deg(4.4*(-0.35)))
    + 0.014*sin(deg(9.3*(-0.35)))}

\addplot[thick, blue, domain=3.45:4.125, samples=180]
    {1.55 + 2.0*(
        1.15
                + 0.18*(-0.35 + 0.7*(x-3.45)/1.35)
                + 0.02*(-0.35 + 0.7*(x-3.45)/1.35)^2
                + 0.05*sin(deg(1.6*(-0.35 + 0.7*(x-3.45)/1.35)))
                + 0.025*sin(deg(4.4*(-0.35 + 0.7*(x-3.45)/1.35)))
                + 0.014*sin(deg(9.3*(-0.35 + 0.7*(x-3.45)/1.35)))
                + (0.05*abs(-0.35 + 0.7*(x-3.45)/1.35) + 0.045*(-0.35 + 0.7*(x-3.45)/1.35)^2)
                     *(0.72*sin(deg(2.6*(-0.35 + 0.7*(x-3.45)/1.35)))
                         + 0.30*sin(deg(7.9*(-0.35 + 0.7*(x-3.45)/1.35)))
                         + 0.18*sin(deg(13.7*(-0.35 + 0.7*(x-3.45)/1.35))))
        - \fzbase)};
\addplot[thick, blue, dashed, domain=4.125:4.80, samples=180]
    {1.55 + 2.0*(
        1.15
                + 0.18*(-0.35 + 0.7*(x-3.45)/1.35)
                + 0.02*(-0.35 + 0.7*(x-3.45)/1.35)^2
                + 0.05*sin(deg(1.6*(-0.35 + 0.7*(x-3.45)/1.35)))
                + 0.025*sin(deg(4.4*(-0.35 + 0.7*(x-3.45)/1.35)))
                + 0.014*sin(deg(9.3*(-0.35 + 0.7*(x-3.45)/1.35)))
                + (0.05*abs(-0.35 + 0.7*(x-3.45)/1.35) + 0.045*(-0.35 + 0.7*(x-3.45)/1.35)^2)
                     *(0.72*sin(deg(2.6*(-0.35 + 0.7*(x-3.45)/1.35)))
                         + 0.30*sin(deg(7.9*(-0.35 + 0.7*(x-3.45)/1.35)))
                         + 0.18*sin(deg(13.7*(-0.35 + 0.7*(x-3.45)/1.35))))
        - \fzbase)};

\addplot[thick, teal!70!black, opacity = 0.55, domain=3.45:4.80, samples=180]
    {0.35 + 2.0*(
        0.75
    + 0.18*(-0.35 + 0.7*(x-3.45)/1.35)
    + 0.02*(-0.35 + 0.7*(x-3.45)/1.35)^2
    + 0.05*sin(deg(1.6*(-0.35 + 0.7*(x-3.45)/1.35)))
    + 0.025*sin(deg(4.4*(-0.35 + 0.7*(x-3.45)/1.35)))
    + 0.014*sin(deg(9.3*(-0.35 + 0.7*(x-3.45)/1.35)))
        - \gzbase)};

\end{groupplot}
\end{tikzpicture}
    \providecommand{\localapproxscale}{1}
\providecommand{\localapproxtitlefont}{\relax}
\providecommand{\localapproxaxisfont}{\relax}
\begin{tikzpicture}[scale=\localapproxscale]
\begin{groupplot}[
    group style={group size=2 by 1, horizontal sep=2cm},
    width=6.4cm,
    height=5.8cm,
    xmin=-2.6, xmax=3.9,
    ymin=0.2, ymax=2.25,
    axis lines=left,
    xlabel={$t$},
    xtick={0, 2.2},
    xticklabels = {0, $t'$},
    ytick=\empty,
    tick style={black},
    title style={font=\localapproxtitlefont},
    tick label style={font=\localapproxaxisfont},
    every axis x label/.style={at={(ticklabel* cs:1.02)},anchor=west,font=\localapproxaxisfont},
    every axis y label/.style={at={(ticklabel* cs:1.02)},anchor=south,font=\localapproxaxisfont}
]

\nextgroupplot[title={Panel B: Local approximation}, clip=false]

\addplot[thick, blue, domain=-2.5:0, samples=200]
        {1.15 + 0.18*x + 0.02*x^2
         + 0.05*sin(deg(1.6*x))
         + 0.025*sin(deg(4.4*x))
         + 0.014*sin(deg(9.3*x))
         + (0.05*abs(x) + 0.045*x^2)
             *(0.72*sin(deg(2.6*x)) + 0.30*sin(deg(7.9*x)) + 0.18*sin(deg(13.7*x)))};
\addplot[thick, blue, dashed, domain=0:3.2, samples=200]
        {1.15 + 0.18*x + 0.02*x^2
         + 0.05*sin(deg(1.6*x))
         + 0.025*sin(deg(4.4*x))
         + 0.014*sin(deg(9.3*x))
         + (0.05*abs(x) + 0.045*x^2)
             *(0.72*sin(deg(2.6*x)) + 0.30*sin(deg(7.9*x)) + 0.18*sin(deg(13.7*x)))};

\addplot[thick, teal!70!black, opacity=0.55, domain=-2.5:3.0, samples=200]
    {0.75 + 0.18*x + 0.02*x^2
     + 0.05*sin(deg(1.6*x))
     + 0.025*sin(deg(4.4*x))
     + 0.014*sin(deg(9.3*x))};

\addplot[thick, teal!70!black, domain=-2.5:3.2, samples=200]
    {1.15 + 0.18*x + 0.02*x^2
     + 0.05*sin(deg(1.6*x))
     + 0.025*sin(deg(4.4*x))
     + 0.014*sin(deg(9.3*x))};

\node[font=\small, teal!70!black, anchor=west] at (axis cs:3.2,{2.0}) {$f_A(\cdot;\omega)$};

\addplot[black!60, densely dotted] coordinates {(0,0.2) (0,2.25)};
\addplot[black!60, densely dotted] coordinates {(2.2,0.2) (2.2,2.25)};

\pgfmathsetmacro{\tstar}{2.2}

\pgfmathsetmacro{\gzero}{0.8}
\draw[->, black!80, thick] (axis cs:0,\gzero) -- (axis cs:0,{\gzero + 0.25});

\pgfmathsetmacro{\fAval}{1.15 + 0.18*\tstar + 0.02*\tstar*\tstar + 0.05*sin(deg(1.6*\tstar)) + 0.025*sin(deg(4.4*\tstar)) + 0.014*sin(deg(9.3*\tstar))}
\pgfmathsetmacro{\fval}{\fAval + (0.05*abs(\tstar) + 0.045*\tstar*\tstar)*(0.72*sin(deg(2.6*\tstar)) + 0.30*sin(deg(7.9*\tstar)) + 0.18*sin(deg(13.7*\tstar)))}

\draw[|-|, red!80!black, thick] (axis cs:\tstar,\fval) -- (axis cs:\tstar,\fAval);
\node[font=\small, red!80!black, anchor=west] at (axis cs:\tstar+0.19,{(\fval+\fAval)/2+0.05}) {$R(t';\omega)$};

\filldraw[black] (axis cs:0,1.15) circle (1.3pt);

\nextgroupplot[
    title={Panel C: Approximation error},
    ymin=-1.025, ymax=1.025,
    ytick={0}, clip = false
]

\addplot[thick, red!80!black, domain=-2.5:0, samples=200]
    {(0.05*abs(x) + 0.045*x^2)
     *(0.72*sin(deg(2.6*x)) + 0.30*sin(deg(7.9*x)) + 0.18*sin(deg(13.7*x)))};
\addplot[thick, red!80!black, dashed, domain=0:3.2, samples=200]
    {(0.05*abs(x) + 0.045*x^2)
     *(0.72*sin(deg(2.6*x)) + 0.30*sin(deg(7.9*x)) + 0.18*sin(deg(13.7*x)))};

\node[font=\small, red!80!black, anchor=south] at (axis cs:3.25,{(0.05*abs(3.2) + 0.045*3.2^2)*(0.72*sin(deg(2.6*3.2)) + 0.30*sin(deg(7.9*3.2)) + 0.18*sin(deg(13.7*3.2)))}) {$R(\cdot;\omega)$};
\addplot[black!60, densely dotted] coordinates {(2.2,-1.025) (2.2,1.025)};

\addplot[black!60, densely dotted] coordinates {(0,-1.025) (0,1.025)};
\addplot[black!60, densely dotted] coordinates {(-2.6,0) (3.4,0)};

\end{groupplot}
\end{tikzpicture}
    \caption{DiD as local function approximation.}
    \label{fig:local_function_approximation}
\end{figure}

Figure~\ref{fig:local_function_approximation} illustrates this function approximation logic for the textbook case where $f$ and $g$ are functions on the real line. As illustrated in Panel A, $f$ is assumed known only up to $t=0$, while $g$ is known for all $t$. If $g$ is expected to evolve similarly to $f$ around $t=0$, however, $g$ can be used to construct the local approximation, $f_A(\cdot;\omega)$. This is depicted in Panel B: the path of $g(\cdot;\omega)$ is shifted to match $f(0;\omega)$, and then used to extrapolate the missing path of~$f(\cdot;\omega)$ for~$t>0$.\looseness=-1

Importantly, the approximation $f_A(\cdot;\omega)$ naturally generates an approximation error, as illustrated in Panels B and C of Figure~\ref{fig:local_function_approximation}. We use $R(t;\omega)$ to denote the error at $t$:
\begin{align}
    R(t;\omega) &= f(t;\omega) - f_A(t;\omega).
\end{align}
By construction, the approximation error is zero at the baseline, $R(0;\omega)=0$. For general $t$, however, simple derivations show that the approximation error can be written as
\begin{align}
    R(t;\omega) &= \E[Y_{it}^0 - Y_{i0}^0 \mid \omega, D_i=1] - \E[Y_{it}^0 - Y_{i0}^0 \mid \omega, D_i=0].
\end{align}
This makes clear that the standard parallel trends assumption amounts to assuming an exact approximation ($R(t;\omega)=0$ for all $t$). Conversely, when this assumption does not hold, $R(t;\omega)$ can also be viewed as a measure of the deviation from parallel trends.

The standard DiD estimands can then be written in terms of the parameter of interest and the approximation error:
\begin{align}\label{eq: betaR}
    \beta_t(\omega) = 
    \begin{cases}
        \tau_t+ R(t;\omega) , & \text{if } t \in \{1,\dots,\bar T\}, \\
         R(t;\omega) , & \text{if } t \in \{-\bunderline{T},\dots,0\}.
    \end{cases}
\end{align}
Equation~\eqref{eq: betaR} illustrates how the approximation interpretation helps rationalize the current practice of targeting DiD estimands even when parallel trends may not hold exactly: If a researcher expects the control group to provide a sufficiently good approximation, the realized approximation error $R(t;\omega)$ is likely small in magnitude. Accordingly, the post-treatment estimand will be highly informative about the ATT of interest, $\tau_t$.  Moreover, by recovering the actual pre-treatment approximation error, pre-treatment estimands can help assess the quality of the approximation.

At the same time,~\eqref{eq: betaR} reveals an additional source of uncertainty that standard inference procedures ignore. To see this most clearly, let $u_t=\hat{\beta}_t-\beta_t(\omega)$ be the DiD estimator's usual sampling error around its target estimand. We then have the following decomposition:
\begin{align}\label{eq: decomp}
    \hat\beta_t = 
    \begin{cases}
        \tau_t+ R(t;\omega) + u_t, & \text{if } t \in \{1,\dots,\bar T\}, \\
         R(t;\omega) + u_t, & \text{if } t \in \{-\bunderline{T},\dots,0\}.
    \end{cases}
\end{align}
Under the approximation interpretation, the post-treatment estimator will deviate from the parameter of interest $\tau_t$ for two reasons: First, due to the usual sampling error $u_t$, the estimator will naturally differ from the target estimand in finite samples. This uncertainty is accounted for in standard inference methods. Second, due to the approximation error $R(t;\omega)$, the target estimand will differ from the parameter of interest. This uncertainty is not accounted for in standard inference methods. As we illustrate in Section~\ref{subsec:illustration}, standard inference methods therefore lose size control in the absence of exact parallel trends. 

Building on the approximation interpretation of event studies, the rest of this paper proposes assumptions and a corresponding inference procedure that allow for $R(t;\omega)$ to be nonzero and parallel trends to hold only approximately.

\section{Asymptotics under approximately parallel trends}
\label{sec:distributional_result}

Using the framework from the previous section, we now introduce a set of assumptions on approximation and sampling errors that allow us to characterize the limit behavior of event study estimators in large samples. The main exposition focuses on DiD estimators in the canonical event study design. Section~\ref{sec:factor} provides primitive conditions for the concrete example of an interactive fixed effects model. Extensions to settings with staggered adoption and time-invariant, discrete covariates are discussed in Section~\ref{sec: staggeredEx}. %

\subsection{Assumptions on the approximation error}\label{sec:ass_approx}

The assumptions we propose aim to formalize what applied researchers view as plausible when they apply event study designs in the absence of exact parallel trends. Accordingly, we motivate the assumptions by considering currently observed best practices in applied work, as discussed in recent reviews by \citet{roth2023s} and \citet{baker2026difference}. The practices relevant to our framework are as follows:

\begin{enumerate}
    \item Researchers conducting an event study analysis provide ex ante justifications for why the evolution of the control group's untreated potential outcomes can be expected to closely approximate that of the treatment group around the baseline and treatment periods. In the words of \citet[p.~2236]{roth2023s}, this justification is offered ``before seeing the pre-trends'' and explains ``why we might expect the two groups to have similar trends.''

    \item Researchers report pre-treatment DiD estimates, treating them as informative about the credibility of the post-treatment conclusions. As \citet[p.~529]{baker2026difference} emphasize, the ``credibility of event study analyses rests in large part'' on finding small pre-treatment estimates. \citet[p.~2232]{roth2023s} refer to this practice as ``a natural plausibility check on the identifying assumptions.''

    \item Researchers report post-treatment DiD estimates directly among their preferred point estimates of the causal parameters of interest, typically without using the pre-treatment estimates to correct for potential bias. %
    \citet[p.~531]{baker2026difference} note that, although researchers can ``parametrically model the violations of parallel trends,'' doing so with unit-specific linear trends ``deviates from the standard DiD procedures.''

    \item Researchers interpret DiD estimates for periods farther from the baseline more cautiously, even with small reported standard errors, reflecting lower trust in parallel trends over longer horizons. As \citet[p.~527]{baker2026difference} put it, ``learning about long-run effects requires stronger assumptions than learning about short-run effects.'' \citet[p.~2228]{roth2023s} note that, when ``parallel trends holds only approximately,'' violations may become more pronounced ``when we compare periods farther apart.''
    
\end{enumerate}

Taken together, we view these practices as reflecting common ideas about the properties of the approximation error: control-group outcomes should provide a good local approximation, pre-treatment deviations should be informative about the uncertainty surrounding post-treatment estimates without predicting their errors, and the approximation should become less reliable over longer horizons. Our assumptions formalize these ideas.

In the framework and notation of Section~\ref{sec: DiD}, we proceed with concrete assumptions on the approximation error $R(t;\omega)$. First, we extend the framework to continuous time and assume that all population objects are defined for any $t\in[-\bunderline{T}, \bar{T}]$. In formulating our assumptions, this allows us to draw on standard ideas from function approximation on $\mathbb{R}$ which should be familiar to applied researchers. We also view the continuous-time formulation as particularly natural for outcomes that could in principle be measured at any point in time, even if recorded in only a few periods, such as an individual's employment status or a firm's total sales over the last thirty days.

From Practice 2, we infer that applied researchers view pre-treatment estimates as informative about the quality of the approximation in the post-treatment period. From Practice 3, however, we infer that they do not view pre-treatment estimates as reliable for predicting realized post-treatment approximation errors. To formalize this, we impose two assumptions governing the behavior of approximation errors over time. Together, these assumptions imply that pre-treatment approximation errors carry information about the variance of post-treatment approximation errors but not about their realized values.

\begin{assumption}[Stationary increments]
    \label{ass:stationarity}
    The distribution of $R(t+h;\omega)-R(t;\omega)$ depends only on $h$ for any $t\in[-\bunderline{T},\bar{T}]$ and any $h\in(0,\bar{T}-t]$.
\end{assumption}

Under Assumption~\ref{ass:stationarity}, pre-treatment changes in the approximation error have the same distribution as post-treatment changes over intervals of the same length. We note that this link is particularly natural in balanced panels or repeated cross-sections sampled identically over time. For example, when the approximation error results from differential exposure to aggregate economic conditions, this assumption holds when such aggregate shocks have stationary increments. The assumption is more demanding when time-varying sampling changes the composition of the treatment or control group over time, thereby making the pre- and post-treatment approximation errors less comparable.

We also introduce an independence condition which ensures that pre-treatment errors contain no predictive information about the realized post-treatment error. This independence condition must hold for any hypothetical configuration of pre-treatment periods, treatment timing, and post-treatment period of interest.

\begin{assumption}[Approximation error independence]
    \label{ass:independent}
    Let ${R}_s(t;\omega)=R(t;\omega)-R(s;\omega)$ be the approximation error if treatment had started at time $s+1$. For any alternative baseline period $s \in [-\bunderline{T},\bar{T}]$, any finite collection of pre-treatment points in time ${\left\{t_k\right\}}_{k=1}^K\in {[-\bunderline{T},s]}^K$, and any post-treatment period of interest $t \in (s,\bar T]$, it holds that ${\{{R}_s(t_k;\omega) \}}_{k=1}^K$ and ${R}_s(t;\omega)$ are independent.
\end{assumption}

Together, the two assumptions imply that the variance of the approximation error grows linearly with the distance from the baseline period $t=0$. Specifically, $\mathrm{Var}(R(t;\omega))=|t|\mathrm{Var}(R(1;\omega))$. This implication aligns with Practice 4: event-study estimates for periods farther from the baseline are less informative because they have greater approximation uncertainty.

Our next two assumptions relate to the quality of the approximation. Reliance on local approximations is most natural when the involved functions exhibit smoothness. Accordingly, we assume that the approximation errors are continuous over time.

\begin{assumption}[Continuity]
    \label{ass:continuity}
    $R(t;\omega)$ is continuous in $t$.
\end{assumption}
A sufficient condition for this assumption is that the expected potential outcomes evolve continuously at the group level. Importantly, this can hold even for outcome variables that are highly discontinuous at the individual level; employment status changes discretely for individuals, but the employment rate may still evolve continuously over time in both the treated and control groups. More generally, our continuity assumption also allows for discontinuous jumps in group-level expected potential outcomes, provided that they are the same in both groups, so that the treatment–control difference remains continuous.

Motivated by Practice 1, we finally impose an assumption that formalizes researchers' ex ante expectation that the evolution of the control group's untreated potential outcomes provides a good approximation for the treated group near the baseline. We formalize this by analogy with the accuracy of the first-order Taylor approximation, which is commonplace throughout economics research.

\begin{assumption}[Locally vanishing approximation bias]
    \label{ass:approxpar}
    $\E\left[ R(t;\omega) \right]=o(t) \textrm{ as } t\rightarrow 0$.
\end{assumption}
Assumption~\ref{ass:approxpar} requires the mean approximation error to vanish faster than $t$ as $t$ approaches the baseline period, thus matching the local accuracy of a first-order Taylor approximation. The assumption would be violated if the control group's mean outcome had a different deterministic slope at the baseline. If known to the researcher, any such deterministic trend difference could be accounted for by appropriately de-trending the estimators. However, as noted in Practice 3, such approaches require parametric modeling of the mean outcome paths and deviate from standard DiD practices. A locally vanishing approximation bias allows us to accommodate a wide spectrum of realized potential outcome paths whose trend differences are locally centered around zero. This local centering extends to every horizon because stationary increments make the mean approximation error linear in time, while Assumption~\ref{ass:approxpar} eliminates the linear term. The event-study estimand can therefore differ from the ATT ex post in any given study while remaining centered on it ex ante across study environments. 

Together, Assumptions~\ref{ass:stationarity}--\ref{ass:approxpar} characterize the distribution of the approximation error. In particular, the assumptions imply that the approximation error is mean-zero and normal, with a variance that grows linearly with the number of time periods away from the baseline period. We refer to Assumptions~\ref{ass:stationarity}--\ref{ass:approxpar} as the \textit{approximately parallel trends} assumption.\looseness=-1

Compared to the standard parallel trends assumption, \eqref{eq: partrends}, we note that approximately parallel trends imposes strictly weaker restrictions on all the observed time periods, $t \in \{-\bunderline{T},\dots,\bar T\}$.\footnote{Formally, any DGP satisfying \eqref{eq: partrends} at the observed dates
$t \in \{-\bunderline{T},\dots,\bar T\}$ admits a continuous-time extension
satisfying Assumptions~\ref{ass:stationarity}--\ref{ass:approxpar}.
The converse fails, as the DGP in Lemma~\ref{lem:factormodel}
shows when $\bm\xi \ne 0$.} Approximately parallel trends is also weaker than versions of exact parallel trends that impose the restriction at the unit level (e.g., \citet{borusyak2024revisiting}). Conversely, by imposing restrictions on all the pre-treatment periods, approximately parallel trends does not nest alternative assumptions that require parallel trends \emph{only} across the baseline and post-treatment periods, $t \in \{0,\dots,\bar T\}$ (e.g., \citet{callaway_difference--differences_2020}). 
Such relaxations remove the informational content of pre-treatment estimands, meaning that pre-treatment estimates can no longer be used to assess the identifying assumptions or account for approximation uncertainty.

\subsection{Assumptions on the sampling error}
\label{sec:ass_samplingandresult}

We now shift attention to the sampling uncertainty in the event-study estimator $\hat{\bm{\beta}}_t = (\hat \beta_{-\bunderline{T}},\dots,\hat \beta_{-1}, \hat \beta_t)'$, which collects the DiD estimators of all pre-treatment periods and the relevant post-treatment period. We consider high-level conditions on the limiting behavior of its sampling error $\bm{u}_t = (u_{-\bunderline{T}},\dots,u_{-1},u_t)'$ as $n = n_0+n_1$ grows while $\bunderline{T}$ is kept fixed.

\begin{assumption}[Asymptotic normality and independence]
    \label{ass:uasymp}
    There exists a random vector $\tilde{\bm u}_t$ such that 
    (i) $\bm{u}_t   = \tilde{\bm{u}}_t + o_p\big(n^{-1/2}\big)$, 
    (ii) $\sqrt{n}\tilde{\bm u}_t \xrightarrow{d} N\!\left(0, \Upsilon_t\right) \text{ as } n \rightarrow \infty \text{ with } \Upsilon_t > 0$,
    and (iii) $\tilde{\bm{u}}_t$ is independent of the collection of approximation errors ${\{R(s;\omega) \}}_{s=-\bunderline{T}}^{\bar{T}}$.
\end{assumption}

\begin{assumption}[Consistent sampling error variance estimator]
    \label{ass:consV}
    There exists a variance estimator $\hat{\Upsilon}_t$ such that $\hat{\Upsilon}_t\xrightarrow{p}\Upsilon_t$ as $n \rightarrow \infty$.
\end{assumption}

In the absence of approximation uncertainty, these assumptions enable standard inference by implying that the DiD estimator $\hat{\bm{\beta}}_t$ is asymptotically normal with an asymptotic variance that can be consistently estimated. To leave approximation and sampling errors as orthogonal sources of uncertainty, we further assume they are asymptotically independent. This is in line with Practice 3, as it rules out the possibility of bias-correcting the treatment effect estimator using pre-treatment data. We require the convergence in probability statements in Assumptions~\ref{ass:uasymp}(i) and~\ref{ass:consV} to hold uniformly over the allowable distributions of the approximation error, such that our approach yields uniformly valid inference.

\subsection{Asymptotic normality under both sources of uncertainty}
\label{sec: normality}

We now derive the asymptotic distribution of the estimator $\hat{\bm{\beta}}_t$, leading us to the limiting experiment which we use to derive an inference procedure later. For ease of exposition, we present the result for the transformed estimator $\Delta \hat{\bm{\beta}}_t = (\hat \beta_{-\bunderline{T}}-\hat \beta_{1-\bunderline{T}},\dots,\hat \beta_{-2}-\hat \beta_{-1},\hat \beta_{-1}, \hat \beta_t)'$, where $\Delta$ is the $(\bunderline{T}+1)\times (\bunderline{T}+1)$ matrix transforming the pre-treatment estimates to short differences.\footnote{Note that $\hat \beta_{-1}$ is already a short difference and is therefore not transformed.}
Let $V_t = \Delta \Upsilon_t \Delta'$ and $\hat V_t = \Delta \hat \Upsilon_t \Delta'$ be the corresponding covariance matrix and its consistent estimator, respectively. 

Under the preceding assumptions, $\hat{\bm{\beta}}_t$ is asymptotically normal in the presence of both approximation and sampling uncertainty. This is best illustrated by expressing the decompositions of~\eqref{eq: decomp} as 
\begin{align}
   \Delta \hat{\bm{\beta}}_t = \bm e \tau_t  + \Delta \bm R_t + \Delta \bm u_t
\end{align}
where $\bm R_t$ stacks the relevant approximation errors and  $\bm e = ( 0,\dots,0, 1)'$. The standard assumptions on the sampling uncertainty imply $\sqrt{n}\Delta \bm u_t \xrightarrow{d} N(0,V_t)$ conditional on $\bm R_t$, guaranteeing asymptotic normality of the sampling error with a variance that can be consistently estimated.
Combined with our assumptions on the approximation error, the previous observations imply joint asymptotic normality of $\Delta \bm u_t$ and $\Delta \bm R_t$, where the joint variance depends on the usual asymptotic variance and a single nuisance parameter governing the variance of the approximation error.

These conditions are sufficient to characterize the asymptotic distribution of $\hat{\bm{\beta}}_t$, as the following theorem formalizes in the important special case where the sampling and approximation uncertainty are of the same order of magnitude.\footnote{Proofs of the theorems and lemmas stated in the main text are collected in Appendix~\ref{app: proofs}.}

\begin{thm}[Limiting experiment]
    \label{thm:limitexp}
    Suppose Assumptions~\ref{ass:stationarity}--\ref{ass:consV} hold. If $\mathrm{Var}(\sqrt{n}R(1;\omega))\xrightarrow{}\sigma^2$ as $n \rightarrow \infty$ for some $\sigma^2 \in [0,\infty)$, then
    \begin{align}
        \sqrt{n} (\Delta \hat{\bm{\beta}}_t - \bm e \tau_t) \xrightarrow{d} 
        N\!\left( 0, \begin{bmatrix} I_{\bunderline{T}}  & 0 \\ 0 & t \end{bmatrix} \sigma^2 + V_t \right)
        \quad \text{and} \quad 
        \hat V_t \xrightarrow{p} V_t > 0 
        \quad \text{as } n \rightarrow \infty.
    \end{align}
\end{thm}

The theorem introduces the variance of the approximation errors as the key nuisance parameter in our framework, normalized here to be of the same order of magnitude as the sampling uncertainty. 
Importantly, this normalization forces asymptotically valid inference procedures to account for \emph{both} sampling and approximation uncertainty. The theorem, however, also covers settings with negligible approximation uncertainty, i.e., $\sigma^2=0$, and hence nests the conventional limiting experiment obtained under exact parallel trends. As we remark following the proof of Theorem~\ref{thm:limitexp}, the distributional result similarly applies if $\mathrm{Var}(\sqrt{n}R(1;\omega))\xrightarrow{}\infty$. The key implication in this case is that approximation uncertainty dominates sampling uncertainty, yielding a limiting covariance matrix that does not depend on $V_t$.\looseness=-1

Theorem~\ref{thm:limitexp} naturally generalizes to a weighted combination of ATTs, estimated by $\sum_{t\ge1} v_t\hat\beta_t$. The corresponding weighted combination of approximation errors has variance $a^2\,\mathrm{Var}(R(1;\omega))$, with $a^2=\sum_{k\ge1}(\sum\nolimits_{t\ge k}v_t)^2$, and remains independent of the pre-treatment approximation errors.
The limiting distribution in Theorem~\ref{thm:limitexp} then applies with the lower-right entry $t$ of the approximation error covariance matrix replaced by $a^2$,
provided that Assumption~\ref{ass:uasymp} remains satisfied for the sampling error of $(\hat \beta_{-\bunderline{T}},\dots,\hat \beta_{-1}, \sum_{t\ge1} v_t\hat{\beta}_t)'$.

Theorem~\ref{thm:limitexp} shows that the scaled DiD estimation error has a mean-zero Gaussian limit. Approximation uncertainty contributes to its limiting variance but is not captured by the sampling variance estimator $\hat V_t$. Specifically, the estimation error for the ATT in period $t$ is approximately distributed as
$\hat\beta_t-\tau_t\overset{a}{\sim}N(0, (t\sigma^2 + \bm e' V_{t} \bm e)/n)$, where $\bm e' V_{t} \bm e$ is the last diagonal element of $V_t$. Conventional standard errors, scaled by $\sqrt{n}$, converge to $(\bm e' V_{t} \bm e)^{1/2}$ rather than to the limiting standard deviation $(t\sigma^2 + \bm e' V_{t} \bm e)^{1/2}$ and are therefore too small. If the variance of the approximation error $\sigma^2$ were known, the problem could be solved simply by increasing the standard errors to $(t\sigma^2 + \bm e' \hat V_{t} \bm e)^{1/2}/\sqrt{n}$. In our framework, $\sigma^2$ is unknown and cannot be consistently estimated. Still, the pre-treatment estimates carry information about $\sigma^2$. We exploit this information in Section~\ref{sec:inference} to propose an inference method for $\tau_t$ that is uniformly valid over $\sigma^2$.

\subsection{An example: the interactive fixed effects model}
\label{sec:factor}

To give an example of a concrete data-generating process that satisfies Assumptions~\ref{ass:stationarity}--\ref{ass:consV}, we translate our framework to the special case of an interactive fixed effects model, commonly used to introduce parallel trends deviations~\citep[e.g.,][]{callaway2023treatment,brown2025dynamic}. 
For an observed outcome $Y_{it}$ following no anticipation as in Equation~\eqref{eq: noanti}, the model specifies the untreated potential outcome as
\begin{align}
    Y_{it}^{0} = \mu_i + \gamma_t + \bm\lambda_i'\bm f_t + \varepsilon_{it}
\end{align}
where $\mu_i$, $\gamma_t$, and $\varepsilon_{it}$ are a unit fixed effect, a time fixed effect, and an idiosyncratic error, respectively. The treated potential outcome $Y_{it}^1 = \tau_{it} + Y_{it}^0$ is left unrestricted, aside from regularity conditions on the individual treatment effects $\tau_{it}$. The latent factors $\bm f_t$ (e.g., economic conditions or returns to ability) affect the outcome through the unobserved loading vector $\bm\lambda_i$. Letting $\omega$ be the (continuous) history of latent factors, $(\bm f_t : t \in [-\bunderline{T},\bar T])$, we interpret the factors as the source of approximation uncertainty. As noted in~\cite{chan2022pcdid}, among others, the factors induce violations of parallel trends when they differentially affect treated and control units, i.e., when $\bm\xi = \E[\bm\lambda_i|D_i=1] - \E[\bm\lambda_i|D_i=0]$ is not zero.

As in Section~\ref{sec: DiD}, $\hat \beta_t = \frac{1}{n_1}\sum_{i : D_i =1} (Y_{it} - Y_{i0}) - \frac{1}{n_0}\sum_{i : D_i = 0} (Y_{it} - Y_{i0})$ denotes the $\bunderline{T}+ \bar T$ DiD estimators. To decompose these estimators into approximation and sampling error, we denote the in-sample ATT as $\bar\tau_t=\frac{1}{n_1}\sum_{i: D_i=1}\tau_{it}$ for $t \ge 1$ with $\bar \tau_t = 0$ for $t\leq 0$. Similarly, considering the sample averages within groups $\bar{\bm\lambda}_d =  \frac{1}{n_d}\sum_{i:D_i=d} \bm \lambda_{i}$ and $\bar\varepsilon_{d,t} = \frac{1}{n_d}\sum_{i:D_i=d} \varepsilon_{it}$ for $d=0,1$, we can decompose this estimator into
\begin{align}
    \hat \beta_t \!&=\! \bar \tau_t  \!+\! (\bar{\bm\lambda}_1 - \bar{\bm\lambda}_0)'(\bm f_t - \bm f_0) + \bar\varepsilon_{1,t} - \bar\varepsilon_{1,0}  - ( \bar\varepsilon_{0,t} - \bar\varepsilon_{0,0}) \\
    & \!=\! \tau_t \!+\! \underbrace{\bm \xi'(\bm f_t - \bm f_0)}_{=R(t;\omega)} \!+\! \underbrace{(\bar{\bm\lambda}_1 - \bar{\bm\lambda}_0 - \bm\xi)'(\bm f_t - \bm f_0) + \left[(\bar \tau_t - \tau_t) + (\bar\varepsilon_{1,t} - \bar\varepsilon_{1,0})  - ( \bar\varepsilon_{0,t} - \bar\varepsilon_{0,0}) \right] }_{=u_t}
\end{align}
This decomposition highlights $R(t;\omega) = \bm \xi'(\bm f_t - \bm f_0)$ as the source of approximation uncertainty. Under the conditions stated in the next lemma, this approximation error satisfies Assumptions~\ref{ass:stationarity}--\ref{ass:approxpar}. The same conditions imply that the first part of $u_t$, which is an interaction between sampling and approximation error, is negligible. The relevant sampling error then becomes the second part of $u_t$, $\tilde u_t = (\bar \tau_t - \tau_t) + (\bar\varepsilon_{1,t} - \bar\varepsilon_{1,0})  - ( \bar\varepsilon_{0,t} - \bar\varepsilon_{0,0})$, which consists of treatment effect heterogeneity and the idiosyncratic errors. Finally, standard regularity conditions imply asymptotic normality of this sampling error and that the conventional cluster-robust covariance matrix estimator recovers the sampling uncertainty only.

\begin{lemma}[Factor model]\label{lem:factormodel}
    Suppose the following three conditions on the interactive fixed effects model hold.
    \begin{enumerate}
     
        \item \emph{Weak Gaussian factors.} The scaled and centered factor process $( \sqrt{n} (\bm f_{t-\bunderline{T}}- \bm f_{-\bunderline{T}}) : t \in [0,\bunderline{T}+\bar T] )$ is distributed as a standard Brownian motion.\footnote{The standard Brownian motion, $(
        B(t): t \ge 0)$, is a stochastic process with independent and stationary increments, continuous sample paths, and $B(t)\sim N(0,tI)$ for all $t \ge 0$~\citep[see, e.g.,][chp. 1]{applebaum2009levy}.}

        \item \emph{Random sampling and overlap.} Conditional on $\omega = \bar \omega$, ${\{D_i,\bm\lambda_i,{\{\tau_{it},\varepsilon_{it}\}}_{t=-\bunderline{T}}^{\bar T}\}}_{i=1}^n$ is an independent and identically distributed sample from a distribution that does not depend on the value of $\bar \omega$ and satisfies $\Pr(D_i=1) \in (0,1)$.
        
        \item \emph{Strict exogeneity and regularity.} $\E[\varepsilon_{it} \mid D_i = d] = 0$, and $\E[\norm{\bm\lambda_i}^2 + \sum_{t = - \bunderline{T}}^{\bar T} \tau_{it}^4 + \varepsilon_{it}^4 \mid D_i = d] < \infty$ for $d \in \{0,1\}$, while $\E[ (\varepsilon_{i,-\bunderline{T}},\dots,\varepsilon_{i,\bar{T}})(\varepsilon_{i,-\bunderline{T}},\dots,\varepsilon_{i,\bar{T}})' \mid D_i = 0]$  has full rank.
    
    \end{enumerate}
    Then, Assumptions~\ref{ass:stationarity}--\ref{ass:consV} hold for any $t \ge 1$ where $\hat\Upsilon_t$ is the conventional cluster-robust covariance matrix estimator (see the proof for a definition of $\hat\Upsilon_t$) and $\sigma^2 = \norm{\bm\xi}^2 = \mathrm{Var}(\sqrt n R(1;\omega))$.
\end{lemma}

\subsection{Aggregated event studies: staggered adoption and covariates}
\label{sec: staggeredEx}

The exposition above focuses on DiD estimators in a canonical event study design. By construction however, Theorem~\ref{thm:limitexp} applies to \emph{any} estimator $\hat{\bm{\beta}}_t$ that obeys a decomposition of the form in~\eqref{eq: decomp}, with  $R(\cdot;\omega)$ and  $\bm u_t$ satisfying Assumptions~\ref{ass:stationarity}--\ref{ass:consV}. This can be used to extend the distributional results to other settings and estimators.

A particularly useful extension is to consider research designs that can be viewed as aggregating multiple canonical event studies. Leading examples include stacked event studies where treated units may start treatment at different points in time (each treatment cohort defines an event study) and event studies that match treatment and control groups based on discrete, time-invariant covariates (each value of the covariates defines an event study). Below, we extend our setup and consider these cases, while delegating the technical details to Appendix~\ref{app: aggregate}. In particular, we show that the distributional results in Section~\ref{sec: normality} apply in these settings if the aggregation weights are time-invariant and multivariate versions of our assumptions hold for the sampling and approximation uncertainty.

To extend the setup, let $\tau_{g\ell}$ denote the ATT that is specific to the $g$-th event study and may vary with the number of periods into treatment. The causal parameter of interest is some weighted average of these event study--specific ATTs,
\begin{align}
    \tau_{\ell} = \sum\nolimits_g w_g \tau_{g\ell},
\end{align}
where the (time-invariant) weights, $w_g$, are nonnegative and sum to one across event studies. With deviations from parallel trends, the estimand targeted by analogously aggregated event-study estimators becomes
\begin{align} 
    \beta_\ell(\omega) = \sum\nolimits_g  w_g \beta_{g\ell}(\omega) = \tau_\ell + \sum\nolimits_g w_g R_g(\ell;\omega),
\end{align}
with $\beta_{g\ell}(\omega)$ the event study--specific estimands and $R_g(\ell;\omega)$ their approximation errors. This setup nests the two cases discussed above:
 
\begin{case}[Staggered adoption]
    \label{ex: staggered}
    In many empirical settings, various groups start treatment at different times. Then, each treatment cohort corresponds to a treatment group in a canonical event study indexed by $g$. The event study--specific causal parameters, $\tau_{g\ell}$, are the cohort-specific ATTs at $\ell$ periods into treatment. As discussed by~\cite{callaway_difference--differences_2020}, a common choice for the aggregate target $\tau_\ell = \sum_g w_g\tau_{g\ell}$ uses the share of the treated population belonging to each cohort, implying time-invariant weights. The relevant DiD estimand $\beta_{g\ell}(\omega)$ compares the treatment cohort $g$ to some comparison group that is untreated at least $\ell$ periods after group $g$ starts treatment. Importantly, we require a balanced panel in event time to rule out compositional changes in the comparison group over time. As in the canonical setup, a stable comparison group makes the stationarity assumption on $R_g(\ell;\omega)$ most plausible, since $R_g(\ell;\omega)$ measures deviations from parallel trends with respect to the chosen comparison group.
\end{case}

\begin{case}[Discrete covariates]
    \label{ex: discrete}
    Researchers often find parallel trends to be more plausible after conditioning on some set of (discretized) covariates $X$. Then, each value $x_g$ in the support of $X$ corresponds to a canonical event study indexed by $g$. The event study--specific causal parameters, $\tau_{g\ell}$, are the ATTs conditional on $X_i = x_g$. When targeting the unconditional ATT, these are aggregated to $\tau_\ell = \sum_g w_g\tau_{g\ell}$, where the time-invariance of the covariates implies time-invariant weights $w_g = \Pr(X_i=x_g \mid D_i=1)$. The event study--specific DiD estimand $\beta_{g\ell}(\omega)$ compares treated and untreated units with the same value of the covariates $x_g$. The event study--specific approximation error $R_g(\ell;\omega)$ quantifies the deviation from parallel trends among those units, i.e., conditional on $X_i=x_g$.
\end{case}

In the presence of the usual sampling error $u_\ell = \hat\beta_\ell - \beta_\ell(\omega)$, the aggregated event-study estimator $\hat\beta_\ell$ targeting $\beta_\ell(\omega) = \sum\nolimits_g  w_g \beta_{g\ell}(\omega)$ can be decomposed into
\begin{align} 
    \hat \beta_\ell = 
    \tau_\ell + \underbrace{\sum\nolimits_g w_g R_g(\ell;\omega)}_{= R(\ell;\omega)} + u_\ell.
\end{align}
Our result in Theorem~\ref{thm:limitexp} covers estimators aggregating multiple event studies under appropriate extensions of our assumptions introduced in the previous sections. While high-level conditions on the aggregate sampling error $u_\ell$ imply Assumptions~\ref{ass:uasymp} and~\ref{ass:consV}, we provide more primitive conditions guaranteeing that the aggregate approximation error $R(\ell;\omega) = \sum\nolimits_g w_g R_g(\ell;\omega)$ satisfies Assumptions~\ref{ass:stationarity}--\ref{ass:approxpar}. First, we assume that the approximation errors $R_g(\ell;\omega)$ satisfy the relevant assumptions in each event study separately. Second, we extend the stationarity and independence requirements to multivariate versions across event studies. Time-invariant weights are essential for this step, as they allow us to map the multivariate stationarity assumption on the event study--specific approximation errors to the aggregate analog. The formal result is stated as Lemma~\ref{lem:aggregate_assumptions} in Appendix~\ref{app: aggregate}.

\section{Inference under approximately parallel trends}
\label{sec:inference}

We now turn to inference on the ATT under both approximation and sampling uncertainty. We introduce a generalized likelihood ratio (GLR) test based on the limiting distribution derived in Theorem~\ref{thm:limitexp} and establish uniform asymptotic size control alongside other desirable properties. We further illustrate the behavior of the test in cases where an analytical representation is available, in an empirical application, and in a Monte Carlo study.

\subsection{A uniformly valid generalized likelihood ratio test}
\label{subsec:glr} 

Our goal is to conduct uniformly valid inference on a particular ATT over the possible values of the nuisance parameter $\sigma^2\geq0$. Although $\sigma^2$ cannot be consistently estimated when the number of pre-treatment periods is fixed, the pre-treatment estimates remain informative about its magnitude. We use this information to assess whether the evidence in favor of a treatment effect outweighs the evidence against parallel trends and the sampling uncertainty. Formally, we propose a GLR test based on the limiting experiment in Theorem~\ref{thm:limitexp}, which implicitly estimates $\sigma^2$ under both the null and the alternative. Its critical values account for the uncertainty in these estimates, ensuring asymptotic size control uniformly over $\sigma^2$ despite the limited pre-treatment information. Corresponding confidence intervals for the ATT are obtained by inverting the test, collecting all hypothesized values that are not rejected.\looseness=-1

To construct the test statistic, we first define the random vector $\bm{\beta}^*_t = (\beta^*_{-\bunderline{T}},\dots,\beta^*_{-1},{\beta}^*_t)'$, whose short differences, $\Delta\bm\beta^*_t$, follow the limiting distribution of $\Delta\hat{\bm \beta}_t$ derived in Theorem~\ref{thm:limitexp}. Specifically,
\begin{align}\label{eq: limiting_experiment}
   \Delta\bm\beta^*_t - \bm e \tau_t \sim  N\!\left( 0, \left(A_t \sigma^2 + V_t\right)/n \right) \quad \text{with} \quad A_t = \begin{bmatrix} I_{\bunderline{T}}  & 0 \\ 0 & t \end{bmatrix}.
\end{align}
Considering the null hypothesis $H_0\colon \tau_t = 0$ against the alternative $H_a\colon \tau_t \neq 0$ for a given post-period of interest $t$, the corresponding GLR statistic is
\begin{align}\label{eq: glr_map}
    \GLR \big(\Delta\bm\beta^*_t,  V_t) = -2 \left(\sup_{\sigma^2 \ge 0}\ell(0,\sigma^2;\Delta\bm\beta^*_t,  V_t) - \sup_{\sigma^2 \ge 0, \tau_t \in \mathbb{R}} \ell(\tau_t,\sigma^2;\Delta\bm\beta^*_t, V_t)\right) \quad
\end{align}
where $\ell(\tau_t ,\sigma^2; \Delta\bm\beta^*_t, V_t)$ is the log-likelihood function of $\Delta\bm\beta^*_t$.
\footnote{\label{fn:loglik}
    This function is $\ell(\tau_t ,\sigma^2;\Delta\bm\beta_t^*, V_t) =-\frac{n}{2}(\Delta\bm\beta_t^*-\bm e \tau_t)' (A_t\sigma^2 + V_t)^{-1}(\Delta\bm\beta_t^*-\bm e \tau_t) - \frac{1}{2}\log| A_t\sigma^2 + V_t |$.
}
In practice, the GLR statistic is computed based on sample analogs, and one rejects the null hypothesis for large values of $\GLR(\Delta\hat{\bm \beta}_t, \hat V_t)$. 

The critical value is constructed in two steps. First, holding $\sigma^2$ fixed, let $\hat c_\alpha(\sigma^2) = c_\alpha(\sigma^2;\hat V_t)$ where the critical value function, $c_\alpha(\sigma^2; V_t)$, ensures asymptotic size control for a fixed $\sigma^2$:
\begin{align}
    \Pr\!\left( \GLR( \Delta\bm \beta^*_t-\bm e \tau_t, V_t) > c_\alpha(\sigma^2; V_t) \right) = \alpha.    
\end{align}
Second, to obtain uniform size control, the test uses the worst-case critical value $\hat c_\alpha = \sup_{\sigma^2 \ge 0} \hat c_\alpha(\sigma^2)$ and rejects the null when $\GLR(\Delta\hat{\bm \beta}_t, \hat V_t) > \hat c_\alpha$.

The following theorem shows that the maintained assumptions of Section~\ref{sec:distributional_result} suffice for uniform asymptotic size control.
\begin{thm}[Uniform size control]
    \label{thm:size}
    Suppose Assumptions~\ref{ass:stationarity}--\ref{ass:consV} hold. Under $H_0$ and for $\sigma^2=\mathrm{Var}(\sqrt{n}R(1;\omega))$,
    \begin{align}
        \lim_{n \rightarrow \infty} \sup_{\sigma^2 \ge 0} \Pr\!\left( \GLR(\Delta\hat{\bm \beta}_t, \hat V_t) > \hat c_\alpha \right) = \alpha.   
    \end{align}
\end{thm}

This result rests on three ingredients. First, a uniform self-normalized version of Theorem~\ref{thm:limitexp} gives the limiting distribution of $(\Delta\hat{\bm\beta}_t,\hat V_t)$ under the null, uniformly over $\sigma^2$. Second, this uniform convergence must pass through the GLR map, which profiles over the nonnegative variance parameter under both the null and the alternative. This requires continuity of the profiled likelihood criterion, obtained from continuity and coercivity of the Gaussian likelihood together with the maximum theorem. Third, the least-favorable critical value is bounded and consistently estimated, yielding an asymptotically exact worst-case size. This step uses the consistency of $\hat V_t$ and three properties of the critical value function: continuity in $\sigma^2$ and $V_t$, boundedness at $\sigma^2=0$, and a finite limit as $\sigma^2\rightarrow\infty$. The latter property crucially relies on the fact that pre-treatment estimates carry the necessary information about $\sigma^2$ to prevent the GLR statistic from diverging as $\sigma^2\to\infty$. This underscores the key role played by the pre-treatment estimates in our test procedure; forming an analogous GLR statistic using only post-treatment estimates would result in a test that never rejects.

\begin{remark}[Confidence intervals]
    \label{rem:confint}
    We construct confidence intervals associated with our approach as
    \begin{align}\label{eq:confint}
        \mathrm{CI}_\alpha = \Bigl[ \min_{s^2\in S_\alpha}\bigl\{\hat\tau_t(s^2) - \hat h_t(s^2)\bigr\},\ \max_{s^2\in S_\alpha}\bigl\{\hat\tau_t(s^2) + \hat h_t(s^2)\bigr\}\Bigr].
    \end{align}
    Here, $\hat \tau_t(s^2) = \left(\bm{e}'(A_t s^2 + \hat V_t)^{-1}\bm{e}\right)^{-1}\bm{e}'(A_t s^2 + \hat V_t)^{-1}\Delta\hat{\bm{\beta}}_t$ is the efficiently weighted ATT estimator at $\sigma^2=s^2$.\footnote{When the parallel-trends assumption holds exactly across all periods, pre-treatment estimates can be used to reduce sampling uncertainty in treatment-effect estimation \citep{marcus2021role,dube2025local,borusyak2024revisiting,chen2025efficientdifferenceindifferenceseventstudy}. This efficiency channel remains present in our framework, in which pre-treatment estimates are additionally used to inform about approximation uncertainty.} Its standard deviation is $\mathrm{sd}(\hat\tau_t(s^2)) = (n\bm{e}'(A_t s^2 + \hat V_t)^{-1}\bm{e})^{-1/2}$. The half-length of a Wald-type interval centered at $\hat \tau_t(s^2)$ is $\hat h_t(s^2) = (\hat c_\alpha - \dot\ell(s^2))^{1/2}\mathrm{sd}(\hat\tau_t(s^2))$.
    The boundaries are determined by the set $S_\alpha = \{s^2\geq 0 \colon \dot\ell(s^2)\leq \hat c_\alpha\}$, which contains candidate values of the nuisance parameter for which the profile likelihood gap $\dot\ell(s^2) = 2\bigl[\sup_{\tau \in \R,\sigma^2\geq 0}\ell(\tau,\sigma^2) - \sup_{\tau \in \R}\ell(\tau,s^2)\bigr]$ stays below $\hat c_\alpha$, with $\ell$ evaluated at $(\Delta\hat{\bm\beta}_t,\hat V_t)$.
    Our confidence interval is bounded and contains all values of $\tau_0$ that cannot be rejected at level $\alpha$, i.e., for which $\GLR(\Delta\hat{\bm\beta}_t - \bm e\tau_0, \hat V_t)\leq \hat c_\alpha$. In particular, it contains the Wald-type confidence interval around the maximum-likelihood estimator $\hat\tau_t(\hat\sigma^2)$, where $\hat\sigma^2$ maximizes the unrestricted likelihood. It is always longer than the confidence interval centered at $\hat\tau_t(0)$, which is valid and efficient only under exact parallel trends. This follows because $\mathrm{sd}(\hat\tau_t(\hat\sigma^2)) \geq \mathrm{sd}(\hat\tau_t(0))$ and, as we show in the next subsection, $\hat c_\alpha^{1/2}> q_{1-\alpha/2}(N(0,1))$. In rare cases where inverting the GLR statistic yields a disconnected set, the min-max construction of $\mathrm{CI}_\alpha$ takes its convex hull (see Appendix~\ref{app: proofs}).
\end{remark}

\subsection{Properties of the generalized likelihood ratio test}
\label{subsec:theorylemmas_glr}

Having established size control, we now formally characterize how the GLR test uses pre-treatment information with two relevant asymptotic results. 
First, we characterize the finite limit of the critical value function as approximation uncertainty dominates ($\sigma^2\to\infty$), which is a crucial ingredient of our validity result. Second, we show that our test recovers the power of an oracle with known $\sigma^2$ when the number of pre-treatment periods grows.
We complement these asymptotic results with further intuition from a special case in which analytical expressions are available.

\paragraph{Asymptotic behavior of the GLR test.}
The next lemma describes the behavior of the GLR statistic and the critical value function in the limiting experiment of Theorem~\ref{thm:limitexp} as approximation uncertainty dominates sampling uncertainty. 
As $\sigma^2\rightarrow\infty$, the matrix $V_t$ no longer affects either the GLR statistic or the critical value function. In this limit, the GLR statistic approaches a monotone transformation of a \emph{post-to-pre ratio} that discards sampling variation and divides the post-treatment estimator, $\beta^*_t$, by a standard error built from the magnitude of the pre-treatment estimators, $\sqrt{\frac{t}{\bunderline{T}}\sum_{s = 1 }^{\bunderline{T}} (\beta^*_{-s}-\beta^*_{-s+1})^2}$, where $\beta^*_0=0$. The lemma therefore highlights that the GLR statistic uses the data in an intuitive way when approximation uncertainty dominates. The critical value function converges to the corresponding transformation of the $(1-\alpha/2)$-th quantile of a $t$-distribution with $\bunderline{T}$ degrees of freedom, $q_{1-\alpha/2}(\mathrm{t}_{\bunderline{T}})$. This limiting critical value exceeds the corresponding quantile of the $\chi^2_1$ distribution, $q_{1-\alpha/2}(N(0,1))^2$. The GLR test may use an even larger critical value if the worst case is attained at a finite value of $\sigma^2$.

\begin{lemma}[Large $\sigma^2$ limit]\label{lem: largesigma}
   Let $\bm{\beta}^*_t$ be such that~\eqref{eq: limiting_experiment} holds. If $V_t >0$ is fixed, then, as $\sigma^2 \rightarrow \infty$,
    \begin{align}
        \GLR(\Delta\bm{\beta}^*_t,V_t) - m\left( \abs{\beta^*_t}/
        \sqrt{\tfrac{t}{\bunderline{T}}\sum\nolimits_{s = 1 }^{\bunderline{T}} (\beta^*_{-s}-\beta^*_{-s+1})^2} 
        \right)  
        \xrightarrow{p} 0 
        \quad \text{and} \\
        c_\alpha(\sigma^2; V_t)  - m\left( q_{1-\alpha/2}(\mathrm{t}_{\bunderline{T}}) \right) \xrightarrow{} 0
    \end{align}
    where $m(x) = (\bunderline{T}+1)\log(1+x^2/\bunderline{T})$ is a monotone transformation satisfying $m\left( q_{1-\alpha/2}(\mathrm{t}_{\bunderline{T}}) \right) > q_{1-\alpha/2}(N(0,1))^2$.
\end{lemma}

The next lemma considers the limiting experiment of Theorem~\ref{thm:limitexp} as the number of pre-treatment periods grows large. It shows that the GLR test becomes asymptotically equivalent to the Wald test that knows $\sigma^2$ and uses the efficiently weighted ATT estimator $\hat \tau_t(\sigma^2)$.

\begin{lemma}[Large $\bunderline{T}$ limit]
    \label{lem: largeT}
     Let $\bm{\beta}^*_t$ be such that~\eqref{eq: limiting_experiment} holds. If, as $\bunderline{T} \rightarrow \infty$, the eigenvalues of $V_t$ are bounded and bounded away from zero, then
    \begin{align}
        1\bigg\{ \GLR(\Delta\bm{\beta}^*_t,V_t) > \sup\nolimits_{\sigma^2 \ge 0} c_\alpha(\sigma^2; V_t) \bigg\} - 1\bigg\{ \frac{\abs{\hat \tau_t(\sigma^2)}}{\mathrm{sd}(\hat \tau_t(\sigma^2))} > q_{1-\alpha/2}(N(0,1)) \bigg\} \xrightarrow{p} 0.
    \end{align}
\end{lemma}

Lemma~\ref{lem: largeT} highlights that our construction aligns with the broader objective of tests that remain valid in nonstandard settings while recovering optimality as the relevant uncertainty diminishes \citep{elliott_nearly_2015,andrews2016conditional}. Here, additional pre-treatment information makes the test asymptotically equivalent to the Wald test with known $\sigma^2$. It therefore attains the power of the uniformly most powerful unbiased test in the limiting Gaussian experiment \citep{lehmanTestingStatisisticalHypotheses2022}, eliminating the asymptotic power cost of not knowing $\sigma^2$.

\paragraph{Analytical results under aligned uncertainty.} 
We now focus on inference about the ATT in a given post-treatment period $t\geq1$ in a special case that we refer to as aligned uncertainty, where $\hat V_t = (v^2/t)A_t$.\footnote{Approximation uncertainty and sampling uncertainty align when $V_t$ is proportional to $A_t$. This occurs, for example, with homogeneous treatment effects and random-walk errors at the unit level \citep{harmon2024}.} Here $v^2=\bm e'\hat V_t\bm e$ is the post-period entry of the sampling covariance matrix, so the corresponding standard error is $v/\sqrt{n}$. Considering this case is useful because it delivers analytical expressions for the GLR statistic, the critical value, and the implied rejection region. Using these, we show that the GLR test transitions between two benchmarks smoothly. When there is little evidence against parallel trends, it behaves like a conventional $t$-test with a slightly inflated rejection threshold. When there is strong evidence against parallel trends, it compares the post-to-pre ratio to a $t$-quantile and ignores sampling uncertainty, similar to Lemma~\ref{lem: largesigma}.

An analytical expression of the GLR statistic can be given in terms of the conventional $t$-statistic of the DiD estimator $z_t=\sqrt{n}\hat\beta_t/v$ and the sum of squared pre-treatment differences normalized by the post-period sampling variance, $J^2_t = t\frac{n}{\bunderline{T}+1}\sum_{s=1}^{\bunderline{T}}(\hat\beta_{-s}- \hat\beta_{-s+1})^2/v^2$. The factor $t$ accounts for approximation errors accumulating over $t$ periods. In particular, we solve for the GLR statistic in each of three cases defined by whether or not the non-negativity constraint on $\sigma^2$ binds under the null and the alternative:
\begin{align}
    \mathrm{GLR}(\Delta\hat{\bm \beta}_t,(v^2/t)A_t) 
    &= \begin{cases}
        z_t^2, & \text{if } J_t^2 \in [0, 1-\frac{z_t^2}{\bunderline{T}+1}), \\
        (\bunderline{T} + 1)\!\left(1 + \log\!\left(J_t^2 + \tfrac{1}{\bunderline{T}+1}z_t^2\right)-J_t^2\right)\!,  & \text{if } J_t^2 \in [1-\frac{z_t^2}{\bunderline{T}+1},1), \\
        m\bigl( \frac{\abs{z_t}}{J_t\sqrt{(\bunderline{T}+1)/\bunderline{T}}}\bigr), & \text{if } J_t^2 \in [1,\infty).
    \end{cases}
\end{align}
This expression shows how the GLR statistic uses the data. When the horizon-adjusted pre-trend diagnostic $J_t$ is small, it rejects for large values of the conventional DiD $t$-statistic. When $J_t$ exceeds one, it rejects for large values of the post-to-pre ratio, $\frac{\abs{z_t}}{J_t\sqrt{(\bunderline{T}+1)/\bunderline{T}}}$. In the intermediate case, the GLR statistic transitions smoothly between these extremes.

The GLR test boils down to comparing the conventional DiD $t$-statistic to a new rejection threshold that increases with the pre-trend diagnostic $J_t$. Hence, the evidence in favor of a treatment effect must outweigh the evidence against parallel trends; a similar trade-off appears in the context of potentially weak instruments, where the rejection threshold decreases with the first-stage $F$-statistic \citep[see, e.g.,][]{lee2022valid}. Using the analytical expression for the GLR statistic, we show that the GLR statistic exceeds $\hat c_\alpha$ whenever $\abs{z_t}$ is larger than the threshold $\hat b_\alpha(J_t)$ given by
\begin{align}
    \hat b_\alpha(J_t) = \begin{cases}
        \hat c_\alpha^{1/2}, & \text{if } J_t^2 \in [0, 1-\frac{\hat c_\alpha}{\bunderline{T}+1}), \\
        (\bunderline{T}+1)^{1/2}\!\left[\exp\!\left(J_t^2-1+\frac{\hat c_\alpha}{\bunderline{T}+1}\right)-J_t^2\right]^{1/2}\!, & \text{if } J_t^2 \in [1-\frac{\hat c_\alpha}{\bunderline{T}+1},1), \\
        J_t \sqrt{\frac{\bunderline{T}+1}{\bunderline{T}}}m\inverse(\hat c_\alpha), & \text{if } J_t^2 \in [1,\infty).
    \end{cases}
\end{align}

\begin{figure}[hbt]
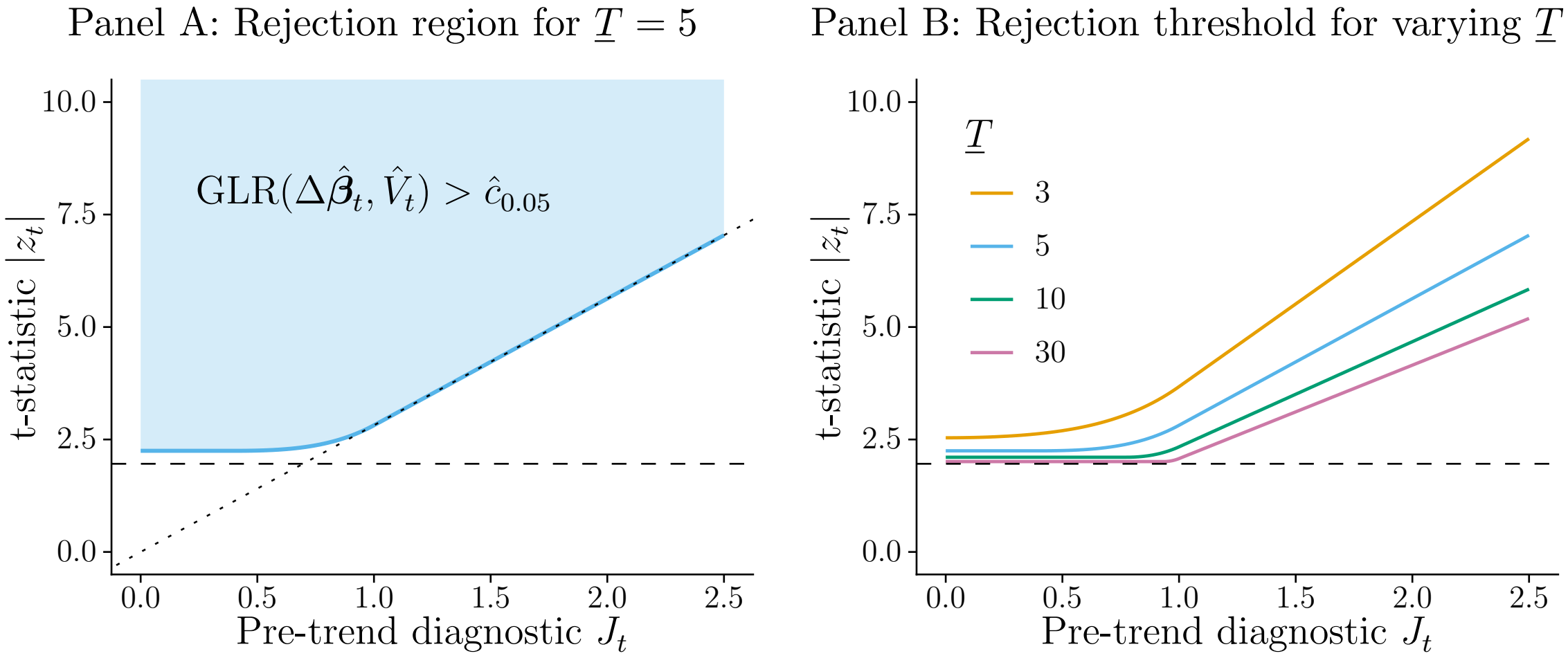

    \centering
    \begin{tikzpicture}
    \node[anchor=north west, inner sep=0pt] (panelA) at (0,0) {%
        \input{figures/plt_rejregion_T5_general_t}%
    };
    \node[anchor=south, font=\small] at (panelA.north) {Panel A: Rejection region for $\bunderline{T} = 5$};

    \node[anchor=north west, inner sep=0pt] (panelB)
        at ([xshift=6pt]panelA.north east) {%
        \input{figures/plt_rejregion_all_general_t}%
    };
    \node[anchor=south, font=\small] at (panelB.north) {Panel B: Rejection threshold for varying $\bunderline{T}$};
\end{tikzpicture}
    \caption{Rejection regions of the GLR test under aligned uncertainty for different $\bunderline T$ and $\alpha=0.05$}
    \label{fig:rejreg-GLR-aligned}
\end{figure}

Panel A of Figure~\ref{fig:rejreg-GLR-aligned} visualizes the rejection threshold $\hat b_{0.05}(J_t)$ as a function of $J_t$ for $\bunderline{T}=5$. The shape mirrors the cases derived above. For small values of $J_t$, which suggest that sampling uncertainty is dominant, the threshold is fixed. For large values of $J_t$, where $J_tv/\sqrt{n}$ reflects both sampling and approximation uncertainty, the threshold grows linearly with $J_t$. Both the level of the fixed threshold and the slope of the linear threshold are determined by the critical value $\hat c_\alpha$. Under aligned uncertainty, the critical value corresponds to the large-$\sigma^2$ limit derived in Lemma~\ref{lem: largesigma}, i.e., $m(q_{1-\alpha/2}(\mathrm{t}_{\bunderline{T}}))$. 

A desirable feature of the GLR test is that it rejects the null only when the conventional $t$-test also rejects.
As we visualize in Figure~\ref{fig:rejreg-GLR-aligned}, the rejection boundary for $\alpha = 0.05$ is always above the conventional Gaussian rejection threshold of $q_{0.975}(N(0,1))\approx1.96$ (dashed line). This behavior reflects that the GLR test, which allows for approximation uncertainty, relies on weaker assumptions than the conventional $t$-test. Naturally, this comes at the cost of a larger rejection threshold even when there is no evidence of approximation uncertainty, i.e., when $J_t$ is small. In particular, for $\bunderline{T}=5$ the new rejection threshold starts at $\hat c_{0.05}^{1/2}\approx2.25$, inflating the conventional threshold by about 15\%.

Panel B of Figure~\ref{fig:rejreg-GLR-aligned} illustrates these costs for varying $\bunderline{T}$ at the level $\alpha=0.05$. As is visible from the figure, this cost vanishes quickly as $\bunderline{T}\rightarrow\infty$. Lemma~\ref{lem: largeT} shows that this behavior continues to hold for general forms of $V_t$.

\begin{remark}[A biased test]
    Expanding the large-$J_t$ case to values of $J_t$ below one leads to a uniformly most powerful unbiased test under aligned uncertainty. This test compares the post-to-pre ratio to a $t$-quantile for all values of $J_t$, and therefore rejects the null for arbitrarily small values of $\abs{\hat\beta_t}$ when $J_t$ is small enough. In contrast, the GLR test abandons unbiasedness and smoothly transitions to comparing the conventional $t$-statistic to a fixed threshold. The GLR test therefore only rejects the null if one would do so under the strict assumption of exact parallel trends. Not only does this approach feel natural, but it also provides a test that controls size outside of the aligned uncertainty case.
\end{remark}

\subsection{Empirical and numerical illustrations}\label{subsec:illustration}
 
We further illustrate the behavior of our test in an empirical application, and demonstrate in a Monte Carlo study that our test has desirable power properties with a small number of pre-treatment periods. 

\begin{figure}[htbp]
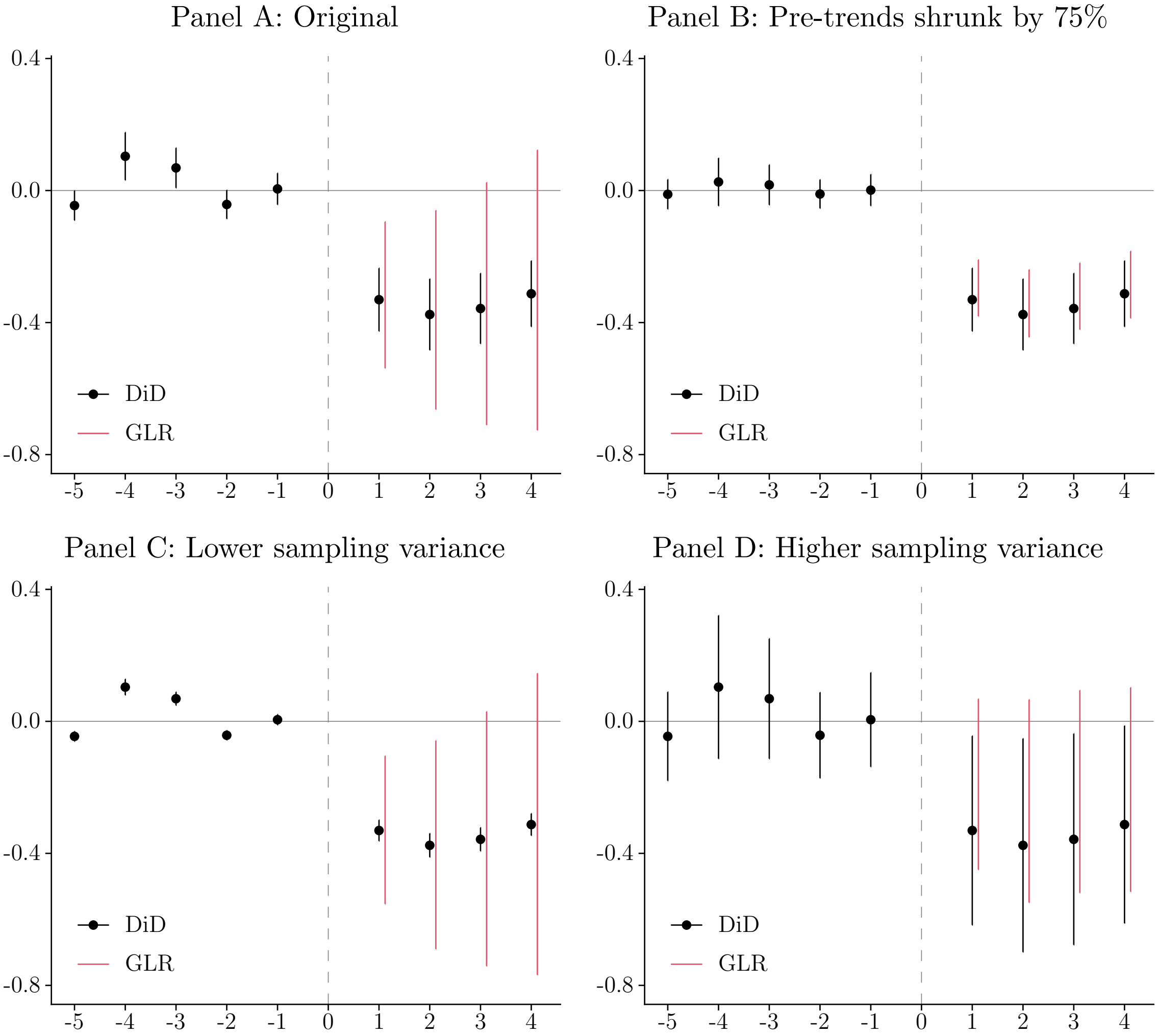

    \centering
    \providecommand{\nbpTitleA}{Panel A: Original}
\providecommand{\nbpTitleB}{Panel B: Pre-trends shrunk by 75\%}
\providecommand{\nbpTitleC}{Panel C: Lower sampling variance}
\providecommand{\nbpTitleD}{Panel D: Higher sampling variance}
\begin{tikzpicture}
    \node[anchor=north west, inner sep=0pt] (panelA) at (0,0) {%
        \input{figures/plt_nbpevtsdy_package_A}%
    };
    \node[anchor=south, font=\small] at (panelA.north) {\nbpTitleA};

    \node[anchor=north west, inner sep=0pt] (panelB)
        at ([xshift=6pt]panelA.north east) {%
        \input{figures/plt_nbpevtsdy_package_B}%
    };
    \node[anchor=south, font=\small] at (panelB.north) {\nbpTitleB};

    \node[anchor=north west, inner sep=0pt] (panelC)
        at ([yshift=-22pt]panelA.south west) {%
        \input{figures/plt_nbpevtsdy_package_C}%
    };
    \node[anchor=south, font=\small] at (panelC.north) {\nbpTitleC};

    \node[anchor=north west, inner sep=0pt] (panelD)
        at ([xshift=6pt]panelC.north east) {%
        \input{figures/plt_nbpevtsdy_package_D}%
    };
    \node[anchor=south, font=\small] at (panelD.north) {\nbpTitleD};
\end{tikzpicture}
    \caption{95\% confidence intervals implied by GLR using (modified) estimates of \cite{deschenes2017defensive}}
    \label{fig:nbp-eventstudy-modified}
\end{figure}

\paragraph{GLR behavior in an empirical application.} 
We revisit the application of \cite{deschenes2017defensive}, which studies the effect of a cap-and-trade program on nitrogen emissions. Panel A of Figure~\ref{fig:nbp-eventstudy-modified} plots the corresponding event-study estimates with standard errors clustered at the county level. Based on these estimates, we compute the confidence intervals defined in \eqref{eq:confint} for each post-treatment period. Our confidence intervals expand upon those implied by DiD, because the pre-treatment data suggest moderate violations of parallel trends. Moreover, our confidence intervals are longer for periods further away from baseline, reflecting that approximation errors accumulate over time. The corresponding values of the GLR statistic are presented in Table~\ref{tab: nbp_glrstatsandcritval} together with the critical value.

To illustrate the mechanics of the GLR test, Panels B--D of Figure~\ref{fig:nbp-eventstudy-modified} perform comparative statics by repeating the exercise under different modifications of the realized estimates. Panel B shrinks the pre-treatment coefficients by a factor of 4, resulting in larger GLR statistics and considerably tighter confidence intervals. Panel C lowers the overall estimated sampling variance by shrinking $\hat V_t$ by a factor of 10. Despite the post-treatment estimates having a lower estimated sampling variance here, the GLR confidence intervals remain essentially the same as in Panel A. This reflects that with the added precision in the pre-period, the pre-treatment estimates signal a worse approximation (larger $\sigma^2$).
Finally, Panel D increases the overall estimated sampling variance by inflating $\hat V_t$ by a factor of 10. With this estimated variance, the pre-treatment estimates are consistent with a very good approximation (small $\sigma^2$), and the GLR confidence intervals become comparable in length to those around the DiD estimates. However, the GLR confidence intervals are shifted upwards and contain zero. This is because they are centered around the efficiently weighted ATT estimators, which differ here from the DiD estimator $\hat\beta_t$. Panels C-D hold the realized estimates fixed, so these comparisons do not imply that less precise pre-trend estimates increase the GLR test's relative power.

\begin{table}[htb]
    \centering
    \caption{GLR statistics and critical values}
    \label{tab: nbp_glrstatsandcritval}
    \begin{threeparttable}
\begin{tabular*}{.98\textwidth}{@{\extracolsep{\fill}}lcccc@{}}
\toprule
 & \multicolumn{4}{c}{Post-treatment period} \\
\cmidrule(lr){2-5}
 & 1 & 2 & 3 & 4 \\
\midrule
Panel A: Original & 8.098 & 6.463 & 4.726 & 3.259 \\
Panel B: Pre-trends shrunk by 75\% & 24.444 & 22.326 & 19.943 & 17.272 \\
Panel C: Lower sampling variance & 8.121 & 6.306 & 4.525 & 2.999 \\
Panel D: Higher sampling variance & 2.468 & 2.808 & 2.224 & 2.133 \\
\midrule
5\% critical value & 5.053 & 5.053 & 5.208 & 5.333 \\
\bottomrule
\end{tabular*}
\begin{tablenotes}[flushleft]
\footnotesize
\item[]\textit{Note:} GLR statistics and 5\% critical values for each post-treatment period underlying Panels A--D of Figure~\ref{fig:nbp-eventstudy-modified}. We obtain critical values by numerically maximizing the critical value function $c_{0.05}(\sigma^2;\hat V_t)$ over $\sigma^2\geq 0$. We compute the critical value function as the 95th percentile of the GLR statistic across 5{,}000 samples from the limiting null distribution. They are scale-invariant in $V$ and hence the same across panels.\looseness=-1
\end{tablenotes}
\end{threeparttable}

\end{table}

\paragraph{Power of the GLR test.} 
We next conduct a numerical power analysis to understand the cost of the GLR test's agnosticism about the magnitude of deviations from parallel trends, $\sigma^2$. We do so under varying data-generating processes (DGP) by comparing our test with an infeasible Wald test that knows $\sigma^2$. We find moderate power losses relative to this oracle test. The losses decrease as pre-treatment estimators become more precise, and even more quickly as the number of pre-treatment periods increases.

The baseline DGP draws event-study estimates $\Delta\bm\beta^*_1\sim N(\bm e\tau_1, (I_6 \sigma^2  + V_1)/n)$ directly from the limiting experiment of Theorem~\ref{thm:limitexp}, with $V_1$ set equal to the estimated limiting covariance matrix from \cite{deschenes2017defensive} for five pre-treatment periods and the first post-treatment period. We draw $\sigma^2$ uniformly from an equally spaced grid $\{\sigma^2_k\}_{k=1}^K$ spanning one-half to four times the last diagonal element of $V_1$. In doing so, we focus on average power across settings where approximation uncertainty is smaller than sampling uncertainty, as well as settings where it is substantially larger. We report the power curve for values of $\tau_1$ in $[-0.5,0.5]$ using $50{,}000$ Monte Carlo replications and $K=8$. We compare our GLR test with an infeasible Wald test that uses the true value of $\sigma^2$. As introduced in Lemma~\ref{lem: largeT}, it compares the (studentized) efficient ATT estimator, $|\hat\tau_1(\sigma^2)|/\mathrm{sd}(\hat\tau_1(\sigma^2))$, to a standard Gaussian quantile. This infeasible benchmark has the largest power at all values of $\tau_1$ among all unbiased tests~\cite[][Section 4.1]{lehmanTestingStatisisticalHypotheses2022}. We also compare to standard DiD inference, using a t-test that ignores approximation uncertainty.

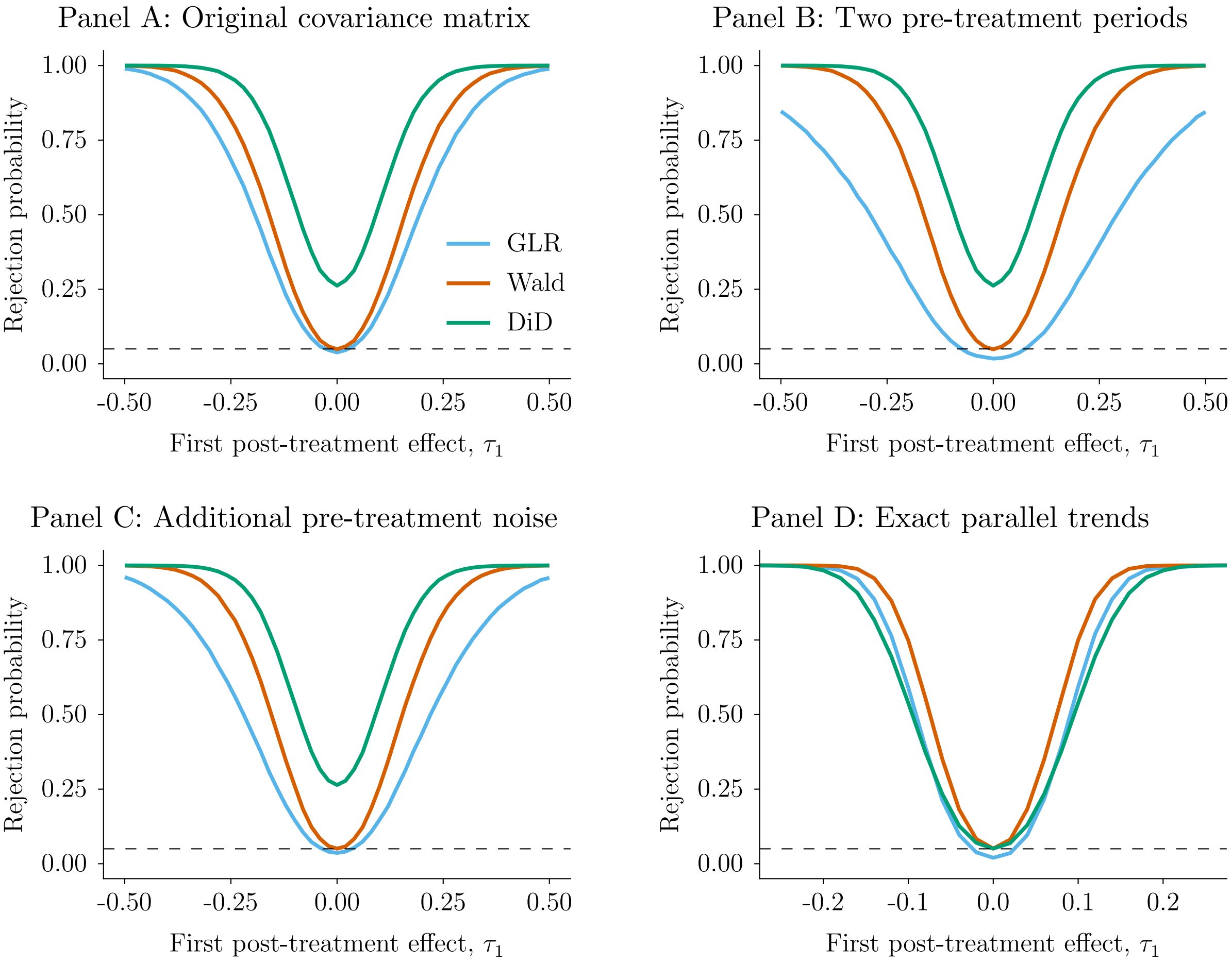
\begin{figure}[htb]
  \centering

  \begin{subfigure}[t]{0.49\textwidth}
    \centering
    \caption{Original covariance matrix}
    \vspace{-7pt}
    \begin{tikzpicture}[x=1pt,y=1pt]
\definecolor{fillColor}{RGB}{255,255,255}
\path[use as bounding box,fill=fillColor,fill opacity=0.00] (0,0) rectangle (216.81,158.99);
\begin{scope}
\path[clip] (  0.00,  0.00) rectangle (216.81,158.99);
\definecolor{drawColor}{RGB}{255,255,255}
\definecolor{fillColor}{RGB}{255,255,255}

\path[draw=drawColor,line width= 0.4pt,line join=round,line cap=round,fill=fillColor] (  0.00,  0.00) rectangle (216.81,158.99);
\end{scope}
\begin{scope}
\path[clip] ( 40.78, 33.63) rectangle (211.31,153.49);
\definecolor{fillColor}{RGB}{255,255,255}

\path[fill=fillColor] ( 40.78, 33.63) rectangle (211.31,153.49);
\definecolor{drawColor}{RGB}{86,180,233}

\path[draw=drawColor,line width= 1.4pt,line join=round] ( 48.53,146.91) --
	( 51.64,146.47) --
	( 54.74,145.87) --
	( 57.84,144.99) --
	( 60.94,143.69) --
	( 64.04,142.46) --
	( 67.14,140.43) --
	( 70.24,138.08) --
	( 73.34,135.12) --
	( 76.44,131.88) --
	( 79.54,127.50) --
	( 82.64,122.40) --
	( 85.74,116.77) --
	( 88.84,110.41) --
	( 91.94,104.03) --
	( 95.04, 96.08) --
	( 98.14, 88.31) --
	(101.24, 79.59) --
	(104.34, 71.93) --
	(107.44, 64.09) --
	(110.54, 57.80) --
	(113.64, 52.53) --
	(116.75, 48.44) --
	(119.85, 45.46) --
	(122.95, 44.12) --
	(126.05, 43.26) --
	(129.15, 44.12) --
	(132.25, 45.70) --
	(135.35, 48.50) --
	(138.45, 52.40) --
	(141.55, 58.04) --
	(144.65, 64.30) --
	(147.75, 71.88) --
	(150.85, 79.87) --
	(153.95, 88.18) --
	(157.05, 96.11) --
	(160.15,103.34) --
	(163.25,110.82) --
	(166.35,116.73) --
	(169.45,122.91) --
	(172.55,127.23) --
	(175.65,131.69) --
	(178.75,135.10) --
	(181.86,137.82) --
	(184.96,140.24) --
	(188.06,142.31) --
	(191.16,143.61) --
	(194.26,144.82) --
	(197.36,145.59) --
	(200.46,146.44) --
	(203.56,146.81);
\definecolor{drawColor}{RGB}{213,94,0}

\path[draw=drawColor,line width= 1.4pt,line join=round] ( 48.53,147.96) --
	( 51.64,147.89) --
	( 54.74,147.76) --
	( 57.84,147.61) --
	( 60.94,147.25) --
	( 64.04,146.74) --
	( 67.14,146.17) --
	( 70.24,144.98) --
	( 73.34,143.55) --
	( 76.44,141.70) --
	( 79.54,138.99) --
	( 82.64,135.48) --
	( 85.74,130.89) --
	( 88.84,125.53) --
	( 91.94,119.22) --
	( 95.04,111.48) --
	( 98.14,103.23) --
	(101.24, 93.71) --
	(104.34, 83.89) --
	(107.44, 73.99) --
	(110.54, 65.24) --
	(113.64, 57.86) --
	(116.75, 52.09) --
	(119.85, 47.65) --
	(122.95, 45.47) --
	(126.05, 44.42) --
	(129.15, 45.45) --
	(132.25, 47.52) --
	(135.35, 52.03) --
	(138.45, 57.85) --
	(141.55, 65.48) --
	(144.65, 74.01) --
	(147.75, 83.68) --
	(150.85, 93.70) --
	(153.95,103.13) --
	(157.05,111.59) --
	(160.15,119.20) --
	(163.25,126.09) --
	(166.35,130.87) --
	(169.45,135.39) --
	(172.55,138.96) --
	(175.65,141.47) --
	(178.75,143.60) --
	(181.86,145.15) --
	(184.96,145.98) --
	(188.06,146.79) --
	(191.16,147.20) --
	(194.26,147.55) --
	(197.36,147.71) --
	(200.46,147.86) --
	(203.56,147.93);
\definecolor{drawColor}{RGB}{0,158,115}

\path[draw=drawColor,line width= 1.4pt,line join=round] ( 48.53,148.04) --
	( 51.64,148.04) --
	( 54.74,148.03) --
	( 57.84,148.02) --
	( 60.94,148.01) --
	( 64.04,147.97) --
	( 67.14,147.90) --
	( 70.24,147.78) --
	( 73.34,147.52) --
	( 76.44,147.23) --
	( 79.54,146.67) --
	( 82.64,145.95) --
	( 85.74,144.39) --
	( 88.84,142.63) --
	( 91.94,139.96) --
	( 95.04,136.02) --
	( 98.14,130.65) --
	(101.24,124.34) --
	(104.34,116.08) --
	(107.44,106.85) --
	(110.54, 97.71) --
	(113.64, 88.21) --
	(116.75, 79.98) --
	(119.85, 73.27) --
	(122.95, 69.73) --
	(126.05, 67.64) --
	(129.15, 69.58) --
	(132.25, 73.13) --
	(135.35, 79.81) --
	(138.45, 88.07) --
	(141.55, 97.50) --
	(144.65,106.77) --
	(147.75,115.83) --
	(150.85,124.04) --
	(153.95,130.89) --
	(157.05,135.99) --
	(160.15,139.69) --
	(163.25,142.67) --
	(166.35,144.60) --
	(169.45,145.93) --
	(172.55,146.67) --
	(175.65,147.25) --
	(178.75,147.61) --
	(181.86,147.79) --
	(184.96,147.91) --
	(188.06,147.97) --
	(191.16,148.02) --
	(194.26,148.02) --
	(197.36,148.03) --
	(200.46,148.03) --
	(203.56,148.04);
\definecolor{drawColor}{RGB}{0,0,0}

\path[draw=drawColor,line width= 0.4pt,dash pattern=on 4pt off 4pt ,line join=round] ( 40.78, 44.53) -- (211.31, 44.53);
\end{scope}
\begin{scope}
\path[clip] (  0.00,  0.00) rectangle (216.81,158.99);
\definecolor{drawColor}{RGB}{0,0,0}

\path[draw=drawColor,line width= 0.4pt,line join=round,line cap=rect] ( 40.78, 33.63) --
	( 40.78,153.49);
\end{scope}
\begin{scope}
\path[clip] (  0.00,  0.00) rectangle (216.81,158.99);
\definecolor{drawColor}{RGB}{0,0,0}

\node[text=drawColor,anchor=base east,inner sep=0pt, outer sep=0pt, scale=  0.80] at ( 34.78, 36.32) {0.00};

\node[text=drawColor,anchor=base east,inner sep=0pt, outer sep=0pt, scale=  0.80] at ( 34.78, 63.57) {0.25};

\node[text=drawColor,anchor=base east,inner sep=0pt, outer sep=0pt, scale=  0.80] at ( 34.78, 90.81) {0.50};

\node[text=drawColor,anchor=base east,inner sep=0pt, outer sep=0pt, scale=  0.80] at ( 34.78,118.05) {0.75};

\node[text=drawColor,anchor=base east,inner sep=0pt, outer sep=0pt, scale=  0.80] at ( 34.78,145.29) {1.00};
\end{scope}
\begin{scope}
\path[clip] (  0.00,  0.00) rectangle (216.81,158.99);
\definecolor{drawColor}{RGB}{0,0,0}

\path[draw=drawColor,line width= 0.4pt,line join=round] ( 38.78, 39.08) --
	( 40.78, 39.08);

\path[draw=drawColor,line width= 0.4pt,line join=round] ( 38.78, 66.32) --
	( 40.78, 66.32);

\path[draw=drawColor,line width= 0.4pt,line join=round] ( 38.78, 93.56) --
	( 40.78, 93.56);

\path[draw=drawColor,line width= 0.4pt,line join=round] ( 38.78,120.80) --
	( 40.78,120.80);

\path[draw=drawColor,line width= 0.4pt,line join=round] ( 38.78,148.05) --
	( 40.78,148.05);
\end{scope}
\begin{scope}
\path[clip] (  0.00,  0.00) rectangle (216.81,158.99);
\definecolor{drawColor}{RGB}{0,0,0}

\path[draw=drawColor,line width= 0.4pt,line join=round,line cap=rect] ( 40.78, 33.63) --
	(211.31, 33.63);
\end{scope}
\begin{scope}
\path[clip] (  0.00,  0.00) rectangle (216.81,158.99);
\definecolor{drawColor}{RGB}{0,0,0}

\path[draw=drawColor,line width= 0.4pt,line join=round] ( 48.53, 31.63) --
	( 48.53, 33.63);

\path[draw=drawColor,line width= 0.4pt,line join=round] ( 87.29, 31.63) --
	( 87.29, 33.63);

\path[draw=drawColor,line width= 0.4pt,line join=round] (126.05, 31.63) --
	(126.05, 33.63);

\path[draw=drawColor,line width= 0.4pt,line join=round] (164.80, 31.63) --
	(164.80, 33.63);

\path[draw=drawColor,line width= 0.4pt,line join=round] (203.56, 31.63) --
	(203.56, 33.63);
\end{scope}
\begin{scope}
\path[clip] (  0.00,  0.00) rectangle (216.81,158.99);
\definecolor{drawColor}{RGB}{0,0,0}

\node[text=drawColor,anchor=base,inner sep=0pt, outer sep=0pt, scale=  0.80] at ( 48.53, 22.12) {-0.50};

\node[text=drawColor,anchor=base,inner sep=0pt, outer sep=0pt, scale=  0.80] at ( 87.29, 22.12) {-0.25};

\node[text=drawColor,anchor=base,inner sep=0pt, outer sep=0pt, scale=  0.80] at (126.05, 22.12) {0.00};

\node[text=drawColor,anchor=base,inner sep=0pt, outer sep=0pt, scale=  0.80] at (164.80, 22.12) {0.25};

\node[text=drawColor,anchor=base,inner sep=0pt, outer sep=0pt, scale=  0.80] at (203.56, 22.12) {0.50};
\end{scope}
\begin{scope}
\path[clip] (  0.00,  0.00) rectangle (216.81,158.99);
\definecolor{drawColor}{RGB}{0,0,0}

\node[text=drawColor,anchor=base,inner sep=0pt, outer sep=0pt, scale=  0.80] at (126.05,  7.06) {First post-treatment effect, $\tau_1$};
\end{scope}
\begin{scope}
\path[clip] (  0.00,  0.00) rectangle (216.81,158.99);
\definecolor{drawColor}{RGB}{0,0,0}

\node[text=drawColor,rotate= 90.00,anchor=base,inner sep=0pt, outer sep=0pt, scale=  0.80] at ( 11.01, 93.56) {Rejection probability};
\end{scope}
\begin{scope}
\path[clip] (  0.00,  0.00) rectangle (216.81,158.99);
\definecolor{drawColor}{RGB}{86,180,233}

\path[draw=drawColor,line width= 1.4pt,line join=round] (166.05, 82.95) -- (181.98, 82.95);
\end{scope}
\begin{scope}
\path[clip] (  0.00,  0.00) rectangle (216.81,158.99);
\definecolor{drawColor}{RGB}{213,94,0}

\path[draw=drawColor,line width= 1.4pt,line join=round] (166.05, 68.50) -- (181.98, 68.50);
\end{scope}
\begin{scope}
\path[clip] (  0.00,  0.00) rectangle (216.81,158.99);
\definecolor{drawColor}{RGB}{0,158,115}

\path[draw=drawColor,line width= 1.4pt,line join=round] (166.05, 54.04) -- (181.98, 54.04);
\end{scope}
\begin{scope}
\path[clip] (  0.00,  0.00) rectangle (216.81,158.99);
\definecolor{drawColor}{RGB}{0,0,0}

\node[text=drawColor,anchor=base west,inner sep=0pt, outer sep=0pt, scale=  0.80] at (187.98, 80.20) {GLR};
\end{scope}
\begin{scope}
\path[clip] (  0.00,  0.00) rectangle (216.81,158.99);
\definecolor{drawColor}{RGB}{0,0,0}

\node[text=drawColor,anchor=base west,inner sep=0pt, outer sep=0pt, scale=  0.80] at (187.98, 65.74) {Wald};
\end{scope}
\begin{scope}
\path[clip] (  0.00,  0.00) rectangle (216.81,158.99);
\definecolor{drawColor}{RGB}{0,0,0}

\node[text=drawColor,anchor=base west,inner sep=0pt, outer sep=0pt, scale=  0.80] at (187.98, 51.29) {DiD};
\end{scope}
\end{tikzpicture}
  \end{subfigure}
  \hfill   \vspace{10pt}  
  \begin{subfigure}[t]{0.49\textwidth}
    \centering
    \caption{Two pre-treatment periods}
    \vspace{-7pt}
    \begin{tikzpicture}[x=1pt,y=1pt]
\definecolor{fillColor}{RGB}{255,255,255}
\path[use as bounding box,fill=fillColor,fill opacity=0.00] (0,0) rectangle (216.81,158.99);
\begin{scope}
\path[clip] (  0.00,  0.00) rectangle (216.81,158.99);
\definecolor{drawColor}{RGB}{255,255,255}
\definecolor{fillColor}{RGB}{255,255,255}

\path[draw=drawColor,line width= 0.4pt,line join=round,line cap=round,fill=fillColor] (  0.00,  0.00) rectangle (216.81,158.99);
\end{scope}
\begin{scope}
\path[clip] ( 40.78, 33.63) rectangle (211.31,153.49);
\definecolor{fillColor}{RGB}{255,255,255}

\path[fill=fillColor] ( 40.78, 33.63) rectangle (211.31,153.49);
\definecolor{drawColor}{RGB}{86,180,233}

\path[draw=drawColor,line width= 1.4pt,line join=round] ( 48.53,131.35) --
	( 51.64,129.12) --
	( 54.74,126.50) --
	( 57.84,123.85) --
	( 60.94,120.20) --
	( 64.04,117.14) --
	( 67.14,113.43) --
	( 70.24,109.20) --
	( 73.34,105.52) --
	( 76.44,100.37) --
	( 79.54, 96.21) --
	( 82.64, 90.99) --
	( 85.74, 85.58) --
	( 88.84, 79.98) --
	( 91.94, 75.26) --
	( 95.04, 69.29) --
	( 98.14, 64.32) --
	(101.24, 59.18) --
	(104.34, 54.56) --
	(107.44, 50.83) --
	(110.54, 47.54) --
	(113.64, 45.13) --
	(116.75, 43.16) --
	(119.85, 42.03) --
	(122.95, 41.51) --
	(126.05, 41.01) --
	(129.15, 41.21) --
	(132.25, 41.93) --
	(135.35, 43.08) --
	(138.45, 45.04) --
	(141.55, 47.76) --
	(144.65, 50.58) --
	(147.75, 54.62) --
	(150.85, 59.27) --
	(153.95, 63.99) --
	(157.05, 69.59) --
	(160.15, 74.61) --
	(163.25, 80.03) --
	(166.35, 85.31) --
	(169.45, 90.88) --
	(172.55, 95.81) --
	(175.65,100.76) --
	(178.75,105.53) --
	(181.86,109.66) --
	(184.96,113.24) --
	(188.06,117.16) --
	(191.16,120.67) --
	(194.26,123.61) --
	(197.36,126.28) --
	(200.46,129.28) --
	(203.56,131.12);
\definecolor{drawColor}{RGB}{213,94,0}

\path[draw=drawColor,line width= 1.4pt,line join=round] ( 48.53,147.95) --
	( 51.64,147.88) --
	( 54.74,147.74) --
	( 57.84,147.56) --
	( 60.94,147.21) --
	( 64.04,146.70) --
	( 67.14,146.10) --
	( 70.24,144.78) --
	( 73.34,143.31) --
	( 76.44,141.45) --
	( 79.54,138.60) --
	( 82.64,134.93) --
	( 85.74,130.14) --
	( 88.84,124.61) --
	( 91.94,118.32) --
	( 95.04,110.11) --
	( 98.14,101.72) --
	(101.24, 92.02) --
	(104.34, 82.39) --
	(107.44, 72.44) --
	(110.54, 64.16) --
	(113.64, 57.18) --
	(116.75, 51.71) --
	(119.85, 47.61) --
	(122.95, 45.32) --
	(126.05, 44.40) --
	(129.15, 45.37) --
	(132.25, 47.45) --
	(135.35, 51.62) --
	(138.45, 57.08) --
	(141.55, 64.44) --
	(144.65, 72.61) --
	(147.75, 82.00) --
	(150.85, 92.00) --
	(153.95,101.56) --
	(157.05,110.16) --
	(160.15,117.94) --
	(163.25,125.11) --
	(166.35,130.16) --
	(169.45,134.88) --
	(172.55,138.56) --
	(175.65,141.22) --
	(178.75,143.32) --
	(181.86,145.00) --
	(184.96,145.86) --
	(188.06,146.72) --
	(191.16,147.17) --
	(194.26,147.53) --
	(197.36,147.67) --
	(200.46,147.86) --
	(203.56,147.92);
\definecolor{drawColor}{RGB}{0,158,115}

\path[draw=drawColor,line width= 1.4pt,line join=round] ( 48.53,148.04) --
	( 51.64,148.04) --
	( 54.74,148.03) --
	( 57.84,148.02) --
	( 60.94,148.01) --
	( 64.04,147.97) --
	( 67.14,147.90) --
	( 70.24,147.78) --
	( 73.34,147.52) --
	( 76.44,147.23) --
	( 79.54,146.67) --
	( 82.64,145.95) --
	( 85.74,144.39) --
	( 88.84,142.63) --
	( 91.94,139.96) --
	( 95.04,136.02) --
	( 98.14,130.65) --
	(101.24,124.34) --
	(104.34,116.08) --
	(107.44,106.85) --
	(110.54, 97.71) --
	(113.64, 88.21) --
	(116.75, 79.98) --
	(119.85, 73.27) --
	(122.95, 69.73) --
	(126.05, 67.64) --
	(129.15, 69.58) --
	(132.25, 73.13) --
	(135.35, 79.81) --
	(138.45, 88.07) --
	(141.55, 97.50) --
	(144.65,106.77) --
	(147.75,115.83) --
	(150.85,124.04) --
	(153.95,130.89) --
	(157.05,135.99) --
	(160.15,139.69) --
	(163.25,142.67) --
	(166.35,144.60) --
	(169.45,145.93) --
	(172.55,146.67) --
	(175.65,147.25) --
	(178.75,147.61) --
	(181.86,147.79) --
	(184.96,147.91) --
	(188.06,147.97) --
	(191.16,148.02) --
	(194.26,148.02) --
	(197.36,148.03) --
	(200.46,148.03) --
	(203.56,148.04);
\definecolor{drawColor}{RGB}{0,0,0}

\path[draw=drawColor,line width= 0.4pt,dash pattern=on 4pt off 4pt ,line join=round] ( 40.78, 44.53) -- (211.31, 44.53);
\end{scope}
\begin{scope}
\path[clip] (  0.00,  0.00) rectangle (216.81,158.99);
\definecolor{drawColor}{RGB}{0,0,0}

\path[draw=drawColor,line width= 0.4pt,line join=round,line cap=rect] ( 40.78, 33.63) --
	( 40.78,153.49);
\end{scope}
\begin{scope}
\path[clip] (  0.00,  0.00) rectangle (216.81,158.99);
\definecolor{drawColor}{RGB}{0,0,0}

\node[text=drawColor,anchor=base east,inner sep=0pt, outer sep=0pt, scale=  0.80] at ( 34.78, 36.32) {0.00};

\node[text=drawColor,anchor=base east,inner sep=0pt, outer sep=0pt, scale=  0.80] at ( 34.78, 63.57) {0.25};

\node[text=drawColor,anchor=base east,inner sep=0pt, outer sep=0pt, scale=  0.80] at ( 34.78, 90.81) {0.50};

\node[text=drawColor,anchor=base east,inner sep=0pt, outer sep=0pt, scale=  0.80] at ( 34.78,118.05) {0.75};

\node[text=drawColor,anchor=base east,inner sep=0pt, outer sep=0pt, scale=  0.80] at ( 34.78,145.29) {1.00};
\end{scope}
\begin{scope}
\path[clip] (  0.00,  0.00) rectangle (216.81,158.99);
\definecolor{drawColor}{RGB}{0,0,0}

\path[draw=drawColor,line width= 0.4pt,line join=round] ( 38.78, 39.08) --
	( 40.78, 39.08);

\path[draw=drawColor,line width= 0.4pt,line join=round] ( 38.78, 66.32) --
	( 40.78, 66.32);

\path[draw=drawColor,line width= 0.4pt,line join=round] ( 38.78, 93.56) --
	( 40.78, 93.56);

\path[draw=drawColor,line width= 0.4pt,line join=round] ( 38.78,120.80) --
	( 40.78,120.80);

\path[draw=drawColor,line width= 0.4pt,line join=round] ( 38.78,148.05) --
	( 40.78,148.05);
\end{scope}
\begin{scope}
\path[clip] (  0.00,  0.00) rectangle (216.81,158.99);
\definecolor{drawColor}{RGB}{0,0,0}

\path[draw=drawColor,line width= 0.4pt,line join=round,line cap=rect] ( 40.78, 33.63) --
	(211.31, 33.63);
\end{scope}
\begin{scope}
\path[clip] (  0.00,  0.00) rectangle (216.81,158.99);
\definecolor{drawColor}{RGB}{0,0,0}

\path[draw=drawColor,line width= 0.4pt,line join=round] ( 48.53, 31.63) --
	( 48.53, 33.63);

\path[draw=drawColor,line width= 0.4pt,line join=round] ( 87.29, 31.63) --
	( 87.29, 33.63);

\path[draw=drawColor,line width= 0.4pt,line join=round] (126.05, 31.63) --
	(126.05, 33.63);

\path[draw=drawColor,line width= 0.4pt,line join=round] (164.80, 31.63) --
	(164.80, 33.63);

\path[draw=drawColor,line width= 0.4pt,line join=round] (203.56, 31.63) --
	(203.56, 33.63);
\end{scope}
\begin{scope}
\path[clip] (  0.00,  0.00) rectangle (216.81,158.99);
\definecolor{drawColor}{RGB}{0,0,0}

\node[text=drawColor,anchor=base,inner sep=0pt, outer sep=0pt, scale=  0.80] at ( 48.53, 22.12) {-0.50};

\node[text=drawColor,anchor=base,inner sep=0pt, outer sep=0pt, scale=  0.80] at ( 87.29, 22.12) {-0.25};

\node[text=drawColor,anchor=base,inner sep=0pt, outer sep=0pt, scale=  0.80] at (126.05, 22.12) {0.00};

\node[text=drawColor,anchor=base,inner sep=0pt, outer sep=0pt, scale=  0.80] at (164.80, 22.12) {0.25};

\node[text=drawColor,anchor=base,inner sep=0pt, outer sep=0pt, scale=  0.80] at (203.56, 22.12) {0.50};
\end{scope}
\begin{scope}
\path[clip] (  0.00,  0.00) rectangle (216.81,158.99);
\definecolor{drawColor}{RGB}{0,0,0}

\node[text=drawColor,anchor=base,inner sep=0pt, outer sep=0pt, scale=  0.80] at (126.05,  7.06) {First post-treatment effect, $\tau_1$};
\end{scope}
\begin{scope}
\path[clip] (  0.00,  0.00) rectangle (216.81,158.99);
\definecolor{drawColor}{RGB}{0,0,0}

\node[text=drawColor,rotate= 90.00,anchor=base,inner sep=0pt, outer sep=0pt, scale=  0.80] at ( 11.01, 93.56) {Rejection probability};
\end{scope}
\end{tikzpicture}
  \end{subfigure}
  \begin{subfigure}[t]{0.49\textwidth}
    \centering
    \caption{Additional pre-treatment noise}
    \vspace{-7pt}
    \begin{tikzpicture}[x=1pt,y=1pt]
\definecolor{fillColor}{RGB}{255,255,255}
\path[use as bounding box,fill=fillColor,fill opacity=0.00] (0,0) rectangle (216.81,158.99);
\begin{scope}
\path[clip] (  0.00,  0.00) rectangle (216.81,158.99);
\definecolor{drawColor}{RGB}{255,255,255}
\definecolor{fillColor}{RGB}{255,255,255}

\path[draw=drawColor,line width= 0.4pt,line join=round,line cap=round,fill=fillColor] (  0.00,  0.00) rectangle (216.81,158.99);
\end{scope}
\begin{scope}
\path[clip] ( 40.78, 33.63) rectangle (211.31,153.49);
\definecolor{fillColor}{RGB}{255,255,255}

\path[fill=fillColor] ( 40.78, 33.63) rectangle (211.31,153.49);
\definecolor{drawColor}{RGB}{86,180,233}

\path[draw=drawColor,line width= 1.4pt,line join=round] ( 48.53,143.76) --
	( 51.64,142.69) --
	( 54.74,141.26) --
	( 57.84,139.52) --
	( 60.94,137.31) --
	( 64.04,135.13) --
	( 67.14,132.35) --
	( 70.24,129.23) --
	( 73.34,125.63) --
	( 76.44,121.31) --
	( 79.54,116.89) --
	( 82.64,111.26) --
	( 85.74,105.94) --
	( 88.84,100.02) --
	( 91.94, 93.63) --
	( 95.04, 86.87) --
	( 98.14, 80.15) --
	(101.24, 72.65) --
	(104.34, 66.24) --
	(107.44, 60.22) --
	(110.54, 55.09) --
	(113.64, 50.56) --
	(116.75, 47.00) --
	(119.85, 44.93) --
	(122.95, 43.47) --
	(126.05, 43.03) --
	(129.15, 43.52) --
	(132.25, 44.89) --
	(135.35, 47.13) --
	(138.45, 50.62) --
	(141.55, 55.12) --
	(144.65, 60.02) --
	(147.75, 66.52) --
	(150.85, 72.88) --
	(153.95, 80.13) --
	(157.05, 86.53) --
	(160.15, 93.52) --
	(163.25, 99.80) --
	(166.35,105.64) --
	(169.45,111.66) --
	(172.55,116.60) --
	(175.65,121.24) --
	(178.75,125.25) --
	(181.86,129.07) --
	(184.96,132.43) --
	(188.06,134.98) --
	(191.16,137.40) --
	(194.26,139.62) --
	(197.36,141.05) --
	(200.46,142.71) --
	(203.56,143.52);
\definecolor{drawColor}{RGB}{213,94,0}

\path[draw=drawColor,line width= 1.4pt,line join=round] ( 48.53,147.97) --
	( 51.64,147.91) --
	( 54.74,147.81) --
	( 57.84,147.70) --
	( 60.94,147.44) --
	( 64.04,146.99) --
	( 67.14,146.42) --
	( 70.24,145.44) --
	( 73.34,144.22) --
	( 76.44,142.53) --
	( 79.54,139.92) --
	( 82.64,136.94) --
	( 85.74,132.34) --
	( 88.84,127.89) --
	( 91.94,121.48) --
	( 95.04,114.22) --
	( 98.14,105.79) --
	(101.24, 96.21) --
	(104.34, 86.37) --
	(107.44, 76.55) --
	(110.54, 67.63) --
	(113.64, 58.94) --
	(116.75, 52.44) --
	(119.85, 48.20) --
	(122.95, 45.52) --
	(126.05, 44.59) --
	(129.15, 45.40) --
	(132.25, 48.13) --
	(135.35, 52.37) --
	(138.45, 59.13) --
	(141.55, 67.25) --
	(144.65, 76.51) --
	(147.75, 86.63) --
	(150.85, 96.61) --
	(153.95,105.54) --
	(157.05,113.91) --
	(160.15,121.41) --
	(163.25,127.79) --
	(166.35,132.97) --
	(169.45,136.92) --
	(172.55,140.04) --
	(175.65,142.51) --
	(178.75,144.25) --
	(181.86,145.49) --
	(184.96,146.38) --
	(188.06,147.04) --
	(191.16,147.42) --
	(194.26,147.69) --
	(197.36,147.85) --
	(200.46,147.93) --
	(203.56,147.97);
\definecolor{drawColor}{RGB}{0,158,115}

\path[draw=drawColor,line width= 1.4pt,line join=round] ( 48.53,148.04) --
	( 51.64,148.04) --
	( 54.74,148.03) --
	( 57.84,148.01) --
	( 60.94,147.99) --
	( 64.04,147.97) --
	( 67.14,147.89) --
	( 70.24,147.77) --
	( 73.34,147.59) --
	( 76.44,147.26) --
	( 79.54,146.71) --
	( 82.64,145.84) --
	( 85.74,144.50) --
	( 88.84,142.71) --
	( 91.94,139.95) --
	( 95.04,136.18) --
	( 98.14,131.06) --
	(101.24,123.94) --
	(104.34,116.15) --
	(107.44,106.89) --
	(110.54, 97.71) --
	(113.64, 88.41) --
	(116.75, 79.89) --
	(119.85, 73.48) --
	(122.95, 69.45) --
	(126.05, 67.86) --
	(129.15, 69.36) --
	(132.25, 73.54) --
	(135.35, 79.62) --
	(138.45, 88.55) --
	(141.55, 97.91) --
	(144.65,107.12) --
	(147.75,116.14) --
	(150.85,124.21) --
	(153.95,130.60) --
	(157.05,135.78) --
	(160.15,139.74) --
	(163.25,142.72) --
	(166.35,144.51) --
	(169.45,145.87) --
	(172.55,146.69) --
	(175.65,147.24) --
	(178.75,147.58) --
	(181.86,147.74) --
	(184.96,147.90) --
	(188.06,147.97) --
	(191.16,148.00) --
	(194.26,148.02) --
	(197.36,148.04) --
	(200.46,148.04) --
	(203.56,148.05);
\definecolor{drawColor}{RGB}{0,0,0}

\path[draw=drawColor,line width= 0.4pt,dash pattern=on 4pt off 4pt ,line join=round] ( 40.78, 44.53) -- (211.31, 44.53);
\end{scope}
\begin{scope}
\path[clip] (  0.00,  0.00) rectangle (216.81,158.99);
\definecolor{drawColor}{RGB}{0,0,0}

\path[draw=drawColor,line width= 0.4pt,line join=round,line cap=rect] ( 40.78, 33.63) --
	( 40.78,153.49);
\end{scope}
\begin{scope}
\path[clip] (  0.00,  0.00) rectangle (216.81,158.99);
\definecolor{drawColor}{RGB}{0,0,0}

\node[text=drawColor,anchor=base east,inner sep=0pt, outer sep=0pt, scale=  0.80] at ( 34.78, 36.32) {0.00};

\node[text=drawColor,anchor=base east,inner sep=0pt, outer sep=0pt, scale=  0.80] at ( 34.78, 63.57) {0.25};

\node[text=drawColor,anchor=base east,inner sep=0pt, outer sep=0pt, scale=  0.80] at ( 34.78, 90.81) {0.50};

\node[text=drawColor,anchor=base east,inner sep=0pt, outer sep=0pt, scale=  0.80] at ( 34.78,118.05) {0.75};

\node[text=drawColor,anchor=base east,inner sep=0pt, outer sep=0pt, scale=  0.80] at ( 34.78,145.29) {1.00};
\end{scope}
\begin{scope}
\path[clip] (  0.00,  0.00) rectangle (216.81,158.99);
\definecolor{drawColor}{RGB}{0,0,0}

\path[draw=drawColor,line width= 0.4pt,line join=round] ( 38.78, 39.08) --
	( 40.78, 39.08);

\path[draw=drawColor,line width= 0.4pt,line join=round] ( 38.78, 66.32) --
	( 40.78, 66.32);

\path[draw=drawColor,line width= 0.4pt,line join=round] ( 38.78, 93.56) --
	( 40.78, 93.56);

\path[draw=drawColor,line width= 0.4pt,line join=round] ( 38.78,120.80) --
	( 40.78,120.80);

\path[draw=drawColor,line width= 0.4pt,line join=round] ( 38.78,148.05) --
	( 40.78,148.05);
\end{scope}
\begin{scope}
\path[clip] (  0.00,  0.00) rectangle (216.81,158.99);
\definecolor{drawColor}{RGB}{0,0,0}

\path[draw=drawColor,line width= 0.4pt,line join=round,line cap=rect] ( 40.78, 33.63) --
	(211.31, 33.63);
\end{scope}
\begin{scope}
\path[clip] (  0.00,  0.00) rectangle (216.81,158.99);
\definecolor{drawColor}{RGB}{0,0,0}

\path[draw=drawColor,line width= 0.4pt,line join=round] ( 48.53, 31.63) --
	( 48.53, 33.63);

\path[draw=drawColor,line width= 0.4pt,line join=round] ( 87.29, 31.63) --
	( 87.29, 33.63);

\path[draw=drawColor,line width= 0.4pt,line join=round] (126.05, 31.63) --
	(126.05, 33.63);

\path[draw=drawColor,line width= 0.4pt,line join=round] (164.80, 31.63) --
	(164.80, 33.63);

\path[draw=drawColor,line width= 0.4pt,line join=round] (203.56, 31.63) --
	(203.56, 33.63);
\end{scope}
\begin{scope}
\path[clip] (  0.00,  0.00) rectangle (216.81,158.99);
\definecolor{drawColor}{RGB}{0,0,0}

\node[text=drawColor,anchor=base,inner sep=0pt, outer sep=0pt, scale=  0.80] at ( 48.53, 22.12) {-0.50};

\node[text=drawColor,anchor=base,inner sep=0pt, outer sep=0pt, scale=  0.80] at ( 87.29, 22.12) {-0.25};

\node[text=drawColor,anchor=base,inner sep=0pt, outer sep=0pt, scale=  0.80] at (126.05, 22.12) {0.00};

\node[text=drawColor,anchor=base,inner sep=0pt, outer sep=0pt, scale=  0.80] at (164.80, 22.12) {0.25};

\node[text=drawColor,anchor=base,inner sep=0pt, outer sep=0pt, scale=  0.80] at (203.56, 22.12) {0.50};
\end{scope}
\begin{scope}
\path[clip] (  0.00,  0.00) rectangle (216.81,158.99);
\definecolor{drawColor}{RGB}{0,0,0}

\node[text=drawColor,anchor=base,inner sep=0pt, outer sep=0pt, scale=  0.80] at (126.05,  7.06) {First post-treatment effect, $\tau_1$};
\end{scope}
\begin{scope}
\path[clip] (  0.00,  0.00) rectangle (216.81,158.99);
\definecolor{drawColor}{RGB}{0,0,0}

\node[text=drawColor,rotate= 90.00,anchor=base,inner sep=0pt, outer sep=0pt, scale=  0.80] at ( 11.01, 93.56) {Rejection probability};
\end{scope}
\end{tikzpicture}
  \end{subfigure}
  \hfill
  \begin{subfigure}[t]{0.49\textwidth}
    \centering
    \caption{Exact parallel trends}
    \vspace{-7pt}
    \begin{tikzpicture}[x=1pt,y=1pt]
\definecolor{fillColor}{RGB}{255,255,255}
\path[use as bounding box,fill=fillColor,fill opacity=0.00] (0,0) rectangle (216.81,158.99);
\begin{scope}
\path[clip] (  0.00,  0.00) rectangle (216.81,158.99);
\definecolor{drawColor}{RGB}{255,255,255}
\definecolor{fillColor}{RGB}{255,255,255}

\path[draw=drawColor,line width= 0.4pt,line join=round,line cap=round,fill=fillColor] (  0.00,  0.00) rectangle (216.81,158.99);
\end{scope}
\begin{scope}
\path[clip] ( 40.78, 33.63) rectangle (211.31,153.49);
\definecolor{fillColor}{RGB}{255,255,255}

\path[fill=fillColor] ( 40.78, 33.63) rectangle (211.31,153.49);
\definecolor{drawColor}{RGB}{86,180,233}

\path[draw=drawColor,line width= 1.4pt,line join=round] (-28.98,148.05) --
	(-22.78,148.05) --
	(-16.58,148.05) --
	(-10.37,148.05) --
	( -4.17,148.05) --
	(  2.03,148.05) --
	(  8.23,148.05) --
	( 14.43,148.05) --
	( 20.63,148.05) --
	( 26.83,148.04) --
	( 33.03,148.04) --
	( 39.23,148.03) --
	( 45.43,148.02) --
	( 51.64,147.93) --
	( 57.84,147.80) --
	( 64.04,147.42) --
	( 70.24,146.23) --
	( 76.44,143.18) --
	( 82.64,135.70) --
	( 88.84,122.36) --
	( 95.04,103.41) --
	(101.24, 81.82) --
	(107.44, 62.31) --
	(113.64, 49.60) --
	(119.85, 43.25) --
	(126.05, 41.25) --
	(132.25, 42.96) --
	(138.45, 49.52) --
	(144.65, 62.67) --
	(150.85, 81.71) --
	(157.05,103.72) --
	(163.25,123.07) --
	(169.45,135.71) --
	(175.65,143.22) --
	(181.86,146.33) --
	(188.06,147.36) --
	(194.26,147.83) --
	(200.46,147.96) --
	(206.66,148.01) --
	(212.86,148.03) --
	(219.06,148.04) --
	(225.26,148.04) --
	(231.46,148.04) --
	(237.66,148.05) --
	(243.87,148.05) --
	(250.07,148.05) --
	(256.27,148.05) --
	(262.47,148.05) --
	(268.67,148.05) --
	(274.87,148.05) --
	(281.07,148.05);
\definecolor{drawColor}{RGB}{213,94,0}

\path[draw=drawColor,line width= 1.4pt,line join=round] (-28.98,148.05) --
	(-22.78,148.05) --
	(-16.58,148.05) --
	(-10.37,148.05) --
	( -4.17,148.05) --
	(  2.03,148.05) --
	(  8.23,148.05) --
	( 14.43,148.05) --
	( 20.63,148.05) --
	( 26.83,148.05) --
	( 33.03,148.05) --
	( 39.23,148.05) --
	( 45.43,148.05) --
	( 51.64,148.05) --
	( 57.84,148.04) --
	( 64.04,147.97) --
	( 70.24,147.74) --
	( 76.44,146.76) --
	( 82.64,143.33) --
	( 88.84,135.14) --
	( 95.04,120.65) --
	(101.24, 99.78) --
	(107.44, 77.37) --
	(113.64, 58.81) --
	(119.85, 48.12) --
	(126.05, 44.62) --
	(132.25, 47.91) --
	(138.45, 58.99) --
	(144.65, 77.19) --
	(150.85, 99.27) --
	(157.05,120.78) --
	(163.25,135.75) --
	(169.45,143.35) --
	(175.65,146.79) --
	(181.86,147.78) --
	(188.06,147.99) --
	(194.26,148.04) --
	(200.46,148.04) --
	(206.66,148.05) --
	(212.86,148.05) --
	(219.06,148.05) --
	(225.26,148.05) --
	(231.46,148.05) --
	(237.66,148.05) --
	(243.87,148.05) --
	(250.07,148.05) --
	(256.27,148.05) --
	(262.47,148.05) --
	(268.67,148.05) --
	(274.87,148.05) --
	(281.07,148.05);
\definecolor{drawColor}{RGB}{0,158,115}

\path[draw=drawColor,line width= 1.4pt,line join=round] (-28.98,148.05) --
	(-22.78,148.05) --
	(-16.58,148.05) --
	(-10.37,148.05) --
	( -4.17,148.05) --
	(  2.03,148.05) --
	(  8.23,148.05) --
	( 14.43,148.05) --
	( 20.63,148.05) --
	( 26.83,148.05) --
	( 33.03,148.05) --
	( 39.23,148.03) --
	( 45.43,148.00) --
	( 51.64,147.90) --
	( 57.84,147.48) --
	( 64.04,146.22) --
	( 70.24,143.47) --
	( 76.44,138.01) --
	( 82.64,128.10) --
	( 88.84,114.80) --
	( 95.04, 97.79) --
	(101.24, 79.96) --
	(107.44, 64.58) --
	(113.64, 52.89) --
	(119.85, 46.73) --
	(126.05, 44.61) --
	(132.25, 46.63) --
	(138.45, 53.15) --
	(144.65, 64.55) --
	(150.85, 79.97) --
	(157.05, 97.76) --
	(163.25,114.77) --
	(169.45,128.31) --
	(175.65,137.95) --
	(181.86,143.61) --
	(188.06,146.20) --
	(194.26,147.47) --
	(200.46,147.89) --
	(206.66,148.00) --
	(212.86,148.04) --
	(219.06,148.05) --
	(225.26,148.05) --
	(231.46,148.05) --
	(237.66,148.05) --
	(243.87,148.05) --
	(250.07,148.05) --
	(256.27,148.05) --
	(262.47,148.05) --
	(268.67,148.05) --
	(274.87,148.05) --
	(281.07,148.05);
\definecolor{drawColor}{RGB}{0,0,0}

\path[draw=drawColor,line width= 0.4pt,dash pattern=on 4pt off 4pt ,line join=round] ( 40.78, 44.53) -- (211.31, 44.53);
\end{scope}
\begin{scope}
\path[clip] (  0.00,  0.00) rectangle (216.81,158.99);
\definecolor{drawColor}{RGB}{0,0,0}

\path[draw=drawColor,line width= 0.4pt,line join=round,line cap=rect] ( 40.78, 33.63) --
	( 40.78,153.49);
\end{scope}
\begin{scope}
\path[clip] (  0.00,  0.00) rectangle (216.81,158.99);
\definecolor{drawColor}{RGB}{0,0,0}

\node[text=drawColor,anchor=base east,inner sep=0pt, outer sep=0pt, scale=  0.80] at ( 34.78, 36.32) {0.00};

\node[text=drawColor,anchor=base east,inner sep=0pt, outer sep=0pt, scale=  0.80] at ( 34.78, 63.57) {0.25};

\node[text=drawColor,anchor=base east,inner sep=0pt, outer sep=0pt, scale=  0.80] at ( 34.78, 90.81) {0.50};

\node[text=drawColor,anchor=base east,inner sep=0pt, outer sep=0pt, scale=  0.80] at ( 34.78,118.05) {0.75};

\node[text=drawColor,anchor=base east,inner sep=0pt, outer sep=0pt, scale=  0.80] at ( 34.78,145.29) {1.00};
\end{scope}
\begin{scope}
\path[clip] (  0.00,  0.00) rectangle (216.81,158.99);
\definecolor{drawColor}{RGB}{0,0,0}

\path[draw=drawColor,line width= 0.4pt,line join=round] ( 38.78, 39.08) --
	( 40.78, 39.08);

\path[draw=drawColor,line width= 0.4pt,line join=round] ( 38.78, 66.32) --
	( 40.78, 66.32);

\path[draw=drawColor,line width= 0.4pt,line join=round] ( 38.78, 93.56) --
	( 40.78, 93.56);

\path[draw=drawColor,line width= 0.4pt,line join=round] ( 38.78,120.80) --
	( 40.78,120.80);

\path[draw=drawColor,line width= 0.4pt,line join=round] ( 38.78,148.05) --
	( 40.78,148.05);
\end{scope}
\begin{scope}
\path[clip] (  0.00,  0.00) rectangle (216.81,158.99);
\definecolor{drawColor}{RGB}{0,0,0}

\path[draw=drawColor,line width= 0.4pt,line join=round,line cap=rect] ( 40.78, 33.63) --
	(211.31, 33.63);
\end{scope}
\begin{scope}
\path[clip] (  0.00,  0.00) rectangle (216.81,158.99);
\definecolor{drawColor}{RGB}{0,0,0}

\path[draw=drawColor,line width= 0.4pt,line join=round] ( 64.04, 31.63) --
	( 64.04, 33.63);

\path[draw=drawColor,line width= 0.4pt,line join=round] ( 95.04, 31.63) --
	( 95.04, 33.63);

\path[draw=drawColor,line width= 0.4pt,line join=round] (126.05, 31.63) --
	(126.05, 33.63);

\path[draw=drawColor,line width= 0.4pt,line join=round] (157.05, 31.63) --
	(157.05, 33.63);

\path[draw=drawColor,line width= 0.4pt,line join=round] (188.06, 31.63) --
	(188.06, 33.63);
\end{scope}
\begin{scope}
\path[clip] (  0.00,  0.00) rectangle (216.81,158.99);
\definecolor{drawColor}{RGB}{0,0,0}

\node[text=drawColor,anchor=base,inner sep=0pt, outer sep=0pt, scale=  0.80] at ( 64.04, 22.12) {-0.2};

\node[text=drawColor,anchor=base,inner sep=0pt, outer sep=0pt, scale=  0.80] at ( 95.04, 22.12) {-0.1};

\node[text=drawColor,anchor=base,inner sep=0pt, outer sep=0pt, scale=  0.80] at (126.05, 22.12) {0.0};

\node[text=drawColor,anchor=base,inner sep=0pt, outer sep=0pt, scale=  0.80] at (157.05, 22.12) {0.1};

\node[text=drawColor,anchor=base,inner sep=0pt, outer sep=0pt, scale=  0.80] at (188.06, 22.12) {0.2};
\end{scope}
\begin{scope}
\path[clip] (  0.00,  0.00) rectangle (216.81,158.99);
\definecolor{drawColor}{RGB}{0,0,0}

\node[text=drawColor,anchor=base,inner sep=0pt, outer sep=0pt, scale=  0.80] at (126.05,  7.06) {First post-treatment effect, $\tau_1$};
\end{scope}
\begin{scope}
\path[clip] (  0.00,  0.00) rectangle (216.81,158.99);
\definecolor{drawColor}{RGB}{0,0,0}

\node[text=drawColor,rotate= 90.00,anchor=base,inner sep=0pt, outer sep=0pt, scale=  0.80] at ( 11.01, 93.56) {Rejection probability};
\end{scope}
\end{tikzpicture}
  \end{subfigure}

  \caption{Power of the GLR test, the infeasible Wald test, and the conventional DiD $t$-test}
  \label{fig:power}
\end{figure}

Panel A of Figure~\ref{fig:power} shows that the GLR test's power stays close to the infeasible Wald benchmark in the baseline setting. Size remains just below 5 percent, the power curves differ by no more than 15 percentage points for intermediate effects, and both power curves approach one for large effects. Standard DiD inference, however, exhibits substantial size distortions.

Panels B--C each vary one component of the baseline setting that reduces the information available about $\sigma^2$. Panel B uses only the two most recent pre-treatment periods, while Panel C uses ten times the pre-treatment variance. Comparing Panels A and B shows that additional pre-treatment periods substantially reduce the GLR test's power loss relative to the oracle. This provides a finite-$\bunderline T$ illustration of the result in Lemma~\ref{lem: largeT}. In contrast, comparing Panels C and A shows that while more precise pre-treatment estimates do improve power for the GLR test, the power gains are much smaller. The Wald power curve changes little in either panel, reflecting its heavy reliance on its knowledge of $\sigma^2$ rather than on information from the pre-treatment estimates. 

Finally, Panel D imposes exact parallel trends by setting $\sigma^2=0$. This restores the theoretical size control guarantee for the standard DiD t-test, and renders the Oracle Wald test equivalent to an efficient version of standard DiD inference which also leverages the pre-treatment estimates. As expected, using the GLR test in this setting implies a uniform power loss relative to the efficient Wald test, although in this simulation, the power loss never exceeds 16.5 percentage points. Relative to standard DiD inference that ignores the information in the pre-treatment coefficients, however, the GLR shows comparable power, with standard DiD inference being more powerful at small values of the ATT but the GLR test being more powerful at large values.\looseness=-1

Overall, the analysis shows that the GLR test effectively exploits pre-treatment information, highlighting the value of retaining all available pre-treatment estimates. Appendix~\ref{app: addsim} complements these results by examining size when the assumptions of locally vanishing approximation bias and continuity fail. The GLR test remains close to nominal size under heavy-tailed or bounded approximation errors and under a linear drift for post-treatment periods close to the baseline. The drift increases the approximation variance inferred from pre-treatment differences, widening our confidence intervals. Under aligned uncertainty, however, their width grows only as $\sqrt{t}$ while the bias grows linearly in $t$, eventually causing size distortions.

\section{Recommendations for practitioners}
\label{sec: recommend}

This paper formalizes \textit{approximately parallel trends} through a local function approximation interpretation of event-study designs, connecting restrictions on approximation errors to current applied best practices. This framework makes pre-treatment estimates informative about the magnitude of approximation uncertainty while allowing realized deviations from exact parallel trends. We propose a GLR-based inference procedure that accounts jointly for approximation and sampling uncertainty and establish its uniform asymptotic validity. Our simulations show moderate power losses relative to an infeasible oracle benchmark. Our results motivate the following practical recommendations.

\paragraph{Use cases.}
If parallel trends hold only as an approximation, standard inference can be misleading. When researchers are uncertain about the extent of deviations from parallel trends, we thus recommend that they always adopt an inference procedure that accounts for this uncertainty, such as the one presented here, or one of the complementary approaches proposed by \citet{manski2018right}, \cite{rambachan_more_2023} and \citet{kwon_empirical_2024}. A simple rule of thumb is to consider the role of pre-treatment estimates in the empirical analysis: if pre-treatment estimates are important to establish credibility of the design, this suggests substantial uncertainty about parallel trends which must be accounted for in inference.

Importantly, while our approximately parallel trends assumption is weaker than standard parallel trends, we note that it remains a strong assumption. To apply the inference procedure proposed here, researchers should continue to follow current best practices at the design stage, and explain carefully why the comparison group provides a close local approximation around the baseline period.

\paragraph{Implementation under approximately parallel trends.}
Approximately parallel trends requires that the approximation error accumulates with stationary increments for comparisons further away from the baseline. We view this as most likely to hold if the composition of the treatment and control groups is stable over time. When invoking approximately parallel trends, we thus recommend that researchers work with a balanced panel in event time. With staggered adoption, this requires a control group that stays fixed over the whole event-time horizon, such as the never-treated units.

Second, at the estimation stage, we recommend that researchers aim to include a large number of pre-treatment periods, because each one is informative about approximation uncertainty. Our power analysis shows that each additional pre-treatment period noticeably increases the power of the GLR test, especially when only a few are available. Naturally, this requires the approximately parallel trends assumption to hold in all included periods.

Third, at the reporting stage, a convenient approach is simply to augment traditional event-study plots with the GLR confidence intervals for post-treatment effects. Conventional confidence intervals around pre- and post-treatment estimates can continue to be included for transparency.

\paragraph{Comparison with other approaches.}

As noted, \citet{manski2018right}, \cite{rambachan_more_2023} and \citet{kwon_empirical_2024} have proposed complementary inference procedures that can be viewed as handling approximation errors in the absence of exact parallel trends. We close with a brief comparison to these approaches. 

\citet{manski2018right} and \cite{rambachan_more_2023} exploit deterministic restrictions on the time path of the approximation error and deliver valid inference for every realized path that satisfies them. We impose distributional restrictions and deliver coverage on average over the realizations of the approximation errors, uniformly over their unknown magnitude. Researchers whose institutional knowledge supplies tight restrictions therefore benefit from the strong guarantees in \citet{manski2018right} and \citet{rambachan_more_2023}. Formulating such restrictions may be especially useful for learning about effects far from the baseline, where approximation uncertainty under our assumptions grows fast. 

Our approach does not rely on deterministic restrictions, and thus offers a way forward when such restrictions are difficult to formulate. For example, translated to the notation of the present paper, the relative-magnitudes restriction of \citet{rambachan_more_2023} imposes that the (absolute) post-treatment approximation error is at most $\bar M$ times the largest pre-treatment error, $R_{\mathrm{max}} = \max_{s<0}\abs{R(s+1;\omega)-R(s;\omega)}$. Because the value of $\bar M$ must be chosen to guarantee this condition, an appropriate value may be hard to determine. Under our distributional restrictions, $\Pr\bigl(\abs{R(1;\omega)} > R_{\mathrm{max}}\bigr) = 1/(\bunderline{T}+1)$, so that with $\bunderline{T}=5$ we allow the restriction with $\bar M = 1$ to be violated with a probability of about $16.7\%$. 

\citet{kwon_empirical_2024} instead develop Bayesian inference procedures which relate to our distributional result. They place a Gaussian random-walk prior on the approximation error, which in its driftless form is $\Delta\bm R_t \sim N(0, \sigma^2 A_t/n)$. Combined with $\Delta\hat{\bm\beta}_t \mid \Delta\bm R_t \sim N(\bm e\tau_t + \Delta\bm R_t, V_t/n)$, this prior implies the same distribution for $\Delta\hat{\bm\beta}_t$ as our limiting experiment in~\eqref{eq: limiting_experiment}. In their empirical Bayes procedure, \citet[p.~608]{kwon_empirical_2024} plug in the pre-treatment maximum-likelihood estimate of $\sigma^2$, noting that an accurate posterior for $\tau_t$ requires many pre-treatment periods. We instead derive the structure from restrictions on the design and show that our GLR delivers frequentist size control uniformly for any fixed number of pre-treatment periods.
    
\small{
\bibliography{biblio}
}

\clearpage

\appendix

\section{Proofs}\label{app: proofs}

The following lemma isolates the key part of the argument that establishes Theorem~\ref{thm:limitexp}.
\begin{lemma}\label{lem: levy}
    Suppose Assumptions~\ref{ass:stationarity}--\ref{ass:approxpar} hold. Then, $\Delta \bm{R}_t \sim N\!\left( 0, A_t \mathrm{Var}(R(1;\omega)) \right)$.
\end{lemma}

\begin{proof}[Proof of Lemma~\ref{lem: levy}]
    From the L\'evy--It\^o decomposition~\citep[see, e.g.,][Theorem 2.4.16]{applebaum2009levy}, a stochastic process $X = (X(t): t \in [0,\bunderline{T}+\bar T])$ is a Brownian motion with drift if (i) $X(0) = 0$ almost surely, (ii) $X$ has stationary and independent increments, and (iii) $X$ has continuous sample paths.
    
    Letting $X(t) = R(t-\bunderline{T};\omega) - R(-\bunderline{T};\omega)$, we immediately have (i) $X(0) = 0$ and (iii) that $X$ has continuous sample paths by Assumption~\ref{ass:continuity}. Furthermore, stationary increments are that for $h > 0$, $X(t+h) - X(t) \overset{d}{=} X(h) - X(0)$ which follows from Assumption~\ref{ass:stationarity}, since $X(t+h) - X(t) = R(s+h;\omega) - R(s;\omega)$ where $s=t-\bunderline{T}$. Finally, independent increments are that for any $K \in \N$ and $0 \le t_1 \le t_2 \le \dots \le t_K \le t_{K+1} \le \bar T + \bunderline{T}$, the random variables ${\{ X(t_{k+1})-X(t_{k}) \}}_{k=1}^K$ are independent. Using Assumption~\ref{ass:independent}, we have that ${\{ X(t_{K})-X(t_{k}) \}}_{k=1}^{K-1}$ is independent of $X(t_{K+1}) - X(t_{K})$ by considering the potential onset of treatment at time $s=t_K - \bunderline{T}$ and noting that $R_{t_K - \bunderline{T}}(t - \bunderline{T};\omega) = X(t) - X(t_K)$. However, the collection of long differences ${\{ X(t_{K})-X(t_{k}) \}}_{k=1}^{K-1}$ is a bijective transformation of ${\{ X(t_{k+1})-X(t_{k}) \}}_{k=1}^{K-1}$ (the collection of short differences), which is therefore also independent of $X(t_{K+1}) - X(t_{K})$. The same argument (using $s=t_{K-1} - \bunderline{T}$ in Assumption~\ref{ass:independent}), shows that ${\{ X(t_{k+1})-X(t_{k}) \}}_{k=1}^{K-2}$ is independent of $X(t_{K}) - X(t_{K-1})$. Iterating this argument leads to independent increments in $X$ since we have shown that
    \begin{align}
        \Pr\left( X(t_{k+1})-X(t_{k}) \in \mathcal A_k, k = 1,\dots,K \right) 
        &= \Pr( X(t_{K+1})-X(t_{K}) \in \mathcal A_K ) \\
        &\times \Pr\left( X(t_{k+1})-X(t_{k}) \in \mathcal A_k, k = 1,\dots,K-1 \right) \\
        &= \prod_{k=1}^K \Pr( X(t_{k+1})-X(t_{k}) \in \mathcal{A}_k )
    \end{align}
    for any collection of Borel-measurable sets $\mathcal{A}_1,\dots,\mathcal{A}_K$. It also follows easily that independent increments imply Assumption~\ref{ass:independent}, thereby establishing the equivalence between these conditions.

    Hence we have shown that $X$ is a Brownian motion with drift, so that $X(t)$ has the representation $b \cdot t + {\mathrm{Var}(X(1))}^{1/2} B(t)$, where $B(t)$ is a standard Brownian motion, for which we have $\E[B(t)]=0$. Since Assumption~\ref{ass:approxpar} says that $\E[R(t;\omega)] = o(t)$ as $t \rightarrow 0$ and $bt = \E[X(t+\bunderline{T})-X(\bunderline{T})] = \E[R(t;\omega)]$, we must have that $b=0$. The lemma, in particular the normality, now follows from standard properties of a Brownian motion.
\end{proof}

\begin{proof}[Proof of Theorem~\ref{thm:limitexp}]
    Letting $\bm a_t = (\sqrt{n}\Delta\tilde{\bm{u}}_t',\sqrt{n}\Delta \bm{R}_t')'$, Assumption~\ref{ass:uasymp}(i) imply that $\sqrt{n} (\Delta \hat{\bm{\beta}}_t - \bm e \tau_t) = B \bm a_t + o_p(1)$ where $B = [I_{\bunderline T+1}, I_{\bunderline T+1} ]$. 
    From Assumption~\ref{ass:uasymp}(ii) and continuous mapping, $\sqrt{n}\Delta\tilde{\bm{u}}_t \xrightarrow{d}  N(0,\Delta\Upsilon_t\Delta') = N(0,V_t)$. From Lemma~\ref{lem: levy}, the rate condition of Theorem~\ref{thm:limitexp}, and continuous mapping,
    \begin{align}
        \sqrt{n}\Delta \bm{R}_t \xrightarrow{d} N\left(0,\begin{bmatrix} I_{\bunderline{T}}  & 0 \\ 0 & t \end{bmatrix}\sigma^2 \right).
    \end{align} 
    Assumption~\ref{ass:uasymp}(iii) yields independence of $\sqrt{n}\Delta\tilde{\bm{u}}_t$ and $\sqrt{n}\Delta \bm{R}_t$ in finite samples, so the marginal convergence above implies joint convergence in distribution. Hence, 
    \begin{align}
        B \bm a_t \xrightarrow{d} N\!\left( 0, \begin{bmatrix} I_{\bunderline{T}}  & 0 \\ 0 & t \end{bmatrix} \sigma^2 + V_t \right).
    \end{align}
    From Assumption~\ref{ass:consV} and the continuous mapping theorem, we have $\hat V_t \xrightarrow{p} V_t$.
\end{proof}

\begin{remark}[Weighted combinations of post-treatment ATTs]\label{rem:weighted}
    Consider the estimator $\sum_{t=1}^{\bar T}v_t\hat\beta_t$ of $\sum_{t=1}^{\bar T}v_t\tau_t$ for known weights $v_1,\dots,v_{\bar T}$ not all zero. Its approximation error is $\sum_{t=1}^{\bar T}v_tR(t;\omega)$. Let $\Delta R_k = R(k;\omega)-R(k-1;\omega)$ for $k=1,\dots,\bar T$ denote the post-treatment increments of the approximation error. Since the approximation is exact at the baseline, $R(0;\omega)=0$, $R(t;\omega)=\sum_{k=1}^{t}\Delta R_k$ for $t\ge1$, and thus $\sum_{t=1}^{\bar T}v_tR(t;\omega) = \sum_{k=1}^{\bar T}\Big(\sum\nolimits_{t=k}^{\bar T}v_t\Big)\Delta R_k$.
    
    The proof of Lemma~\ref{lem: levy} shows that $R(\cdot;\omega)$ is a driftless Brownian motion. Since $\Delta R_1,\dots,\Delta R_{\bar T}$ are increments of $R(\cdot;\omega)$ over disjoint unit intervals, they are independent and identically distributed as $N(0,\mathrm{Var}(R(1;\omega)))$. Therefore, the variance of the combined approximation error is
    \begin{align}
        \mathrm{Var}\Big(\sum_{t=1}^{\bar T}v_tR(t;\omega)\Big)
        = \sum_{k=1}^{\bar T}\Big(\sum\nolimits_{t=k}^{\bar T}v_t\Big)^2\mathrm{Var}(\Delta R_k)
        = a^2\,\mathrm{Var}(R(1;\omega)),
        \qquad a^2=\sum_{k=1}^{\bar T}\Big(\sum\nolimits_{t=k}^{\bar T}v_t\Big)^2 .
    \end{align}
    Second, the pre-treatment entries of $\Delta\bm R_t$ are increments over $[-\bunderline{T},0]$ and therefore independent of $\Delta R_1,\dots,\Delta R_{\bar T}$ and $\sum_{t=1}^{\bar T}v_tR(t;\omega)$. Replacing the last entry of $\Delta\bm R_t$ by $\sum_{t=1}^{\bar T}v_tR(t;\omega)$ thus yields a vector distributed as
    \begin{align}
        N\!\left(0,\begin{bmatrix} I_{\bunderline{T}} & 0 \\ 0 & a^2\end{bmatrix}\mathrm{Var}(R(1;\omega))\right),
    \end{align}
    which is the conclusion of Lemma~\ref{lem: levy} with $t$ replaced by $a^2$. The proof of Theorem~\ref{thm:limitexp} then applies with $\hat\beta_t$, $u_t$, and $R(t;\omega)$ replaced by their weighted combinations. 
\end{remark}

\begin{remark}[Self-normalized version of Theorem~\ref{thm:limitexp}]
    As alluded to in Section~\ref{sec:distributional_result}, the self-normalizing version of Theorem~\ref{thm:limitexp}'s convergence result holds uniformly over $\sigma^2=\mathrm{Var}(\sqrt{n}R(1;\omega))$.
    By the Cram\'er--Wold device, such uniform convergence can be stated as
    \begin{align}
        \lim_{n \to \infty} \sup_{\sigma^2\geq 0}|\Pr( \bm v'{\Omega_t(\sigma^2;V_t)}^{-1/2}\sqrt{n}(\Delta\hat{\bm\beta}_t - \bm e \tau_t) \leq x) - \Phi( x)| = 0
     \end{align}
     for every $x \in \R$ and for every $\bm v \in \mathbb R^{\bunderline T + 1}$ with $\norm{\bm v} = 1$. Here, $\Omega_t(\sigma^2;V) = A_t \sigma^2 + V$ is the limiting variance in Theorem~\ref{thm:limitexp}, and $\Phi(\cdot)$ is the Gaussian cumulative distribution function. 

     Formally, we require the convergence in Assumption~\ref{ass:uasymp} to hold uniformly over $\sigma^2$.
     Then, as $\norm{\bm v'{\Omega_t(\sigma^2;V_t)}^{-1/2}}$ is bounded, Assumption~\ref{ass:uasymp}(i) implies that  $\sqrt{n}(\Delta\hat{\bm\beta}_t - \bm e \tau_t) - B\bm a_t \xrightarrow{p} 0$  uniformly in $\sigma^2$, hence it again suffices to consider the limiting distribution of $B\bm a_t$. Moreover,  Assumption~\ref{ass:uasymp}(ii)+(iii), continuous mapping, and Lemma~\ref{lem: levy} imply the self-normalized convergence in distribution $\bm v'{\Omega_t(\sigma^2;V_t)}^{-1/2}B \bm a_t \xrightarrow{d} N(0,1)$ uniformly in $\sigma^2$ for every $\bm v$ with $\norm{\bm v}=1$. Thus, the convergence in distribution holds uniformly.
\end{remark}

\begin{proof}[Proof of Lemma~\ref{lem:factormodel}]
    Consider first the Assumptions involving the approximation error. Condition 1 implies that the approximation error $R(t;\omega) = \bm \xi'(\bm f_t - \bm f_0)$ has stationary increments (Assumption~\ref{ass:stationarity}), independent increments (implying Assumption~\ref{ass:independent}), and continuous sample paths (Assumption~\ref{ass:continuity}). Moreover, $\E[\bm f_t-\bm f_0]=0$ for all $t$ and $n\mathrm{Var}(\bm f_1-\bm f_0) = I$. Therefore, $\E[R(t;\omega)] = 0$ (Assumption~\ref{ass:approxpar}), $n \mathrm{Var}(R(1;\omega)) = \bm \xi'I\bm\xi = \sigma^2$, and hence $\norm{\bm f_t - \bm f_0} = O_p(n^{-1/2})$.

    In the remainder of the proof, we condition on the event that $0 < n_1 < n$. As the probability of this event occurring converges to one, our results on convergence in probability and in distribution (established conditionally) also hold unconditionally. We do not make the conditioning explicit in our notation.

    Consider now the interaction between sampling and approximation uncertainty, $\bm u_\lambda'(\bm f_t - \bm f_0)$ for $\bm u_\lambda = \bar{\bm\lambda}_1 - \bar{\bm\lambda}_0 - \bm\xi$. First, $\E[\bm u_\lambda] = 0$ as $\E[\bar{\bm \lambda}_d] = \E[\frac{1}{n_d}\sum_{i:D_i=d} \bm \lambda_{i}] = \E[ \frac{1}{n_d}\sum_{i:D_i=d} \E[ \bm\lambda_{i} \mid D_i = d] ]= \E[ \bm \lambda_{i} \mid D_i = d]$. Now, for any $x_i$, we have $\bar x_1 - \bar x_0 = n^{-1} \sum_{i=1}^n x_i[D_i/p_n-(1-D_i)/(1-p_n)]$, so that Condition 2 and 3 yields $\E[ \norm{\bm u_\lambda}^2 ] \le n^{-2} \sum_{i=1}^n \E[ \E[\norm{\bm \lambda_i}^2 \mid D_i] {[D_i/p_n-(1-D_i)/(1-p_n)]}^2 ] = O(n\inverse)$ where $p_n = n_1/n$. Hence $\norm{\bm u_\lambda} = O_p(n^{-1/2})$. Thus, we have from the preceding argument, that $\abs{\bm u_\lambda'(\bm f_t - \bm f_0)} \le \norm{\bm u_\lambda}\norm{\bm f_t - \bm f_0} = O_p(n\inverse) = o_p(n^{-1/2})$ for $t \in \{-\bunderline{T},\dots,\bar T\}$ and hence $\bm u_t = \tilde{\bm u}_t + o_p(n^{-1/2})$ (Assumption~\ref{ass:uasymp}(i)). Since $\sqrt{n}\bm u_t = \sqrt{n}\tilde{\bm u}_t + o_p(1)$, the interaction between sampling and approximation uncertainty is asymptotically negligible.
    
    Consider now the Assumptions involving only the sampling error. We have
    \begin{align}
        \sqrt{n}\tilde{\bm u}_t = n^{-1/2} \sum_{i=1}^n 
        \left[ \frac{D_i}{p_n}  - \frac{1-D_i}{1-p_n}\right] \tilde{\bm u}_{it}
    \end{align}
    where $\tilde{\bm u}_{it} = (\varepsilon_{i,-\bunderline{T}}-\varepsilon_{i0},\dots,\varepsilon_{i,-1}-\varepsilon_{i0},\varepsilon_{it}-\varepsilon_{i0} + D_i(\tau_{it}-\tau_t))'$. Conditions 2 and 3, and the usual central limit theorem now imply Assumption~\ref{ass:uasymp}(ii) (since $\E[\tilde{\bm u}_{it} \mid D_i] = 0$), where the limiting covariance matrix is given by
    \begin{align}
        \Upsilon_t &= \lim_{n \rightarrow \infty} \mathrm{Var}(\sqrt{n}\tilde{\bm u}_t) = \lim_{n \rightarrow \infty} \E\left[ \frac{1}{n} \sum_{i=1}^n \left(\frac{D_i}{p_n^2} + \frac{1-D_i}{{(1-p_n)}^2}\right)\E\left[\tilde{\bm u}_{it}\tilde{\bm u}_{it}' \mid D_i\right] \right]\\
        &= \frac{\E[\tilde{\bm u}_{it}\tilde{\bm u}_{it}' \mid D_i=1]}{p} + \frac{\E[\tilde{\bm u}_{it}\tilde{\bm u}_{it}' \mid D_i=0]}{1-p},
    \end{align}
    where $p = \Pr(D_i=1)$. Note that $\Upsilon_t >0$ as the last part of Condition 3 implies that $\E[\tilde{\bm u}_{it}\tilde{\bm u}_{it}' \mid D_i = 0] > 0$. Assumption \ref{ass:uasymp}(iii) holds because Condition 3 holds conditional on $\omega = \bar \omega$.
    
    Finally, for Assumption~\ref{ass:consV} we consider the standard cluster-robust covariance matrix estimator
    \begin{align}
        \hat \Upsilon_t = \frac{1}{n}\sum_{i=1}^n {\left[ \frac{D_i}{p_n}  - \frac{1-D_i}{1-p_n}\right]}^2 \hat{\bm u}_{it} \hat{\bm u}_{it}'
    \end{align}
    where $\hat{u}_{it} = Y_{it} - Y_{i0} - \hat \beta_t D_i - \frac{1}{n_0}\sum_{j : D_j = 0} (Y_{jt}-Y_{j0})$ and $\hat{\bm u}_{it} = (\hat{u}_{i,-\bunderline{T}},\dots,\hat{u}_{i,-1},\hat{u}_{it})'$. First, we note that $\hat{\bm u}_{it} = \tilde{\bm u}_{it} + \bm r_{it}$ where $\sup_{it} \E[\norm{\bm r_{it}}^2] < C/n$ for some $C < \infty$. This follows from omitted moment calculations and substituting $\hat\beta_t$ into $\hat u_{it}$, yielding the following expression for the entries in $\bm r_{it}$:
    \begin{align}
        r_{is} =
        \begin{cases}
            (\bm \lambda_i - \bar{\bm \lambda}_0)'(\bm f_s - \bm f_0) - (\bar \varepsilon_{0,s} - \bar \varepsilon_{0,0}), &\text{if } D_i=0, \\
            (\bm \lambda_i - \bar{\bm \lambda}_1)'(\bm f_s - \bm f_0) - (\bar \varepsilon_{1,s} - \bar \varepsilon_{1,0}), &\text{if } D_i = 1.
        \end{cases}
    \end{align}
    From a standard law of large numbers, we have $\tilde \Upsilon_t = \frac{1}{n}\sum_{i=1}^n {\left[ \frac{D_i}{p_n}  - \frac{1-D_i}{1-p_n}\right]}^2 \tilde{\bm u}_{it} \tilde{\bm u}_{it}'\xrightarrow{p} \Upsilon_t$. Hence, Assumption~\ref{ass:consV} follows since 
    \begin{align}
        \norm{\hat \Upsilon_t - \tilde \Upsilon_t}_F
        &\le \tfrac{2}{p_n(1-p_n)} \!\left(\tfrac{1}{n}\sum_{i=1}^n \norm{\bm r_{it}}^2 + \sqrt{\tfrac{1}{n}\sum_{i=1}^n \norm{\bm r_{it}}^2 } \sqrt{\tfrac{1}{n}\sum_{i=1}^n \norm{\tilde{\bm u}_{it}}^2 } \right) = o_p(1). \qedhere
    \end{align}
\end{proof}

\paragraph{Notational convention.} 
    For now, make the dependence on $n$ explicit in the feasible test statistic of Section~\ref{subsec:glr} and the likelihood used to define it. Letting $\widehat{\GLR} = \GLR(\Delta\hat{\bm\beta}_t, \hat V_t,n)$, the log-likelihood as given in footnote~\ref{fn:loglik} satisfies $\ell(\tau_t,\sigma^2;\Delta\hat{\bm\beta}_t,V_t,n) = \ell(\sqrt{n}\tau_t,\sigma^2;\sqrt{n}\Delta\hat{\bm\beta}_t,V_t,1)$. We then have $\widehat{\GLR} = \GLR(\sqrt{n}\Delta\hat{\bm\beta}_t, \hat V_t,1)$. Throughout the appendix, $\ell$ and $\GLR$ denote the normalized versions with $n=1$, and we drop the $n$-dependence.

\begin{proof}[Proof of Theorem~\ref{thm:size}]
    We outline the three main steps of the proof, then complete the details. First, we show that under $H_0$ the test statistic satisfies $\widehat{\GLR}\xrightarrow{d}_u \GLR(\bm z, V_t)$, where $\bm z = \sqrt{n}(\Delta \bm \beta^*_t - \bm e \tau_t)$ and $\xrightarrow{d}_u$ denotes convergence in distribution uniformly over $\sigma^2\geq 0$ as $n\to\infty$ in the sense that 
    \begin{align}
        \lim_{n \to \infty} \sup_{\sigma^2\geq 0}|\Pr(\widehat{\GLR}\leq x) - \Pr(\GLR(\bm z, V_t)\leq x)| = 0 \quad \text{for every } x \in \R.
    \end{align}

    Second, we show that the estimated critical value $\hat c_\alpha$ is consistent for the least-favorable quantile $c_\alpha = \sup_{\sigma^2\geq 0}   c_\alpha(\sigma^2; V_t)$, which we establish to be finite. The first two steps imply that
    \begin{align}
        \lim_{n\to\infty}\sup_{\sigma^2\geq 0} \Pr(\widehat{\GLR}>\hat c_\alpha) = \sup_{\sigma^2\geq 0}\Pr(\GLR(\bm z, V_t)> c_\alpha) \leq \alpha
    \end{align}
    The third and final step sharpens the inequality in the previous equation to an equality. 

    For the first step, the starting point is a uniform, self-normalizing version of Theorem~\ref{thm:limitexp}: under Assumptions~\ref{ass:stationarity}--\ref{ass:uasymp}, it holds that $\sqrt{n}(\Delta\hat{\bm\beta}_t - \bm e \tau_t)\xrightarrow{d}_u  \bm z\sim N(0,\Omega_t(\sigma^2;V_t))$. The continuous mapping theorem and consistency of $\hat V_t$ (Assumption~\ref{ass:consV}) then imply the desired uniform convergence of the GLR statistic, provided the mapping $(\bm z, V) \mapsto \GLR(\bm z, V)$ is continuous. Since $\ell(\tau,s^2;\bm z, V_t)$ is continuous and coercive in $\tau$ and $s^2$, the Maximum theorem~\citep{berge1963topological} ensures continuity of $\sup_{\tau,s^2\geq 0}\ell(\tau,s^2;\bm z,V_t)$ and $\sup_{s^2}\ell(0,s^2;\bm z,V_t)$.

    To prove the second step, we establish that $c_\alpha(V)=\sup_{\sigma^2\geq0}c_\alpha(\sigma^2;V)$ is finite and continuous in $V$. Then, consistency of $\hat c_\alpha$ follows from consistency of $\hat V_t$ (Assumption~\ref{ass:consV}) by the continuous mapping theorem. To establish continuity of $c_\alpha(V)$, it suffices to show that the critical value function $c_\alpha(\sigma^2; V)$ is continuous, $c_\alpha(0; V)$ is bounded for each $V>0$, and  $\lim_{\sigma^2\to\infty}c_\alpha(\sigma^2; V) = \bar c <\infty$ (Lemma~\ref{lem: largesigma}). To verify continuity of $c_\alpha(\sigma^2; V)$, observe that $\GLR(\Omega_t(\sigma^2;V)^{1/2}\bm x,V)$ is continuous in $\sigma^2$ and $V$, and $\bm x\sim N(0,I_{\bunderline T+1})$ has a continuous density function. Boundedness of $c_\alpha(0;V)$ follows immediately from tightness of ${\Omega_t(0;V)}^{1/2}\bm x$.

    Finally, finiteness of $c_\alpha$ implies $\sup_{\sigma^2\geq 0}\Pr(\GLR(\bm z, V_t)> c_\alpha) =\alpha$.
\end{proof}

\begin{customrem}{\ref{rem:confint}}[continued]
    Throughout, $\ell$ is evaluated at $(\Delta\hat{\bm\beta}_t,\hat V_t)$. For fixed $s^2\geq 0$, the log-likelihood is quadratic in $\tau$ and maximized at $\hat\tau_t(s^2)$. Completing the square gives
    \begin{align}
        2\ell(\tau,s^2) = 2\sup_{\tau}\ell(\tau,s^2) - \frac{(\tau-\hat\tau_t(s^2))^2}{\mathrm{sd}(\hat\tau_t(s^2))^2}.
    \end{align}
    The unrestricted maximum does not depend on $\tau_0$. Profiling over $s^2$ under the null therefore gives
    \begin{align}\label{eq:glr_profile}
        \GLR(\Delta\hat{\bm\beta}_t-\bm e\tau_0,\hat V_t) = \min_{s^2\geq 0}\left\{\dot\ell(s^2) + \frac{(\tau_0-\hat\tau_t(s^2))^2}{\mathrm{sd}(\hat\tau_t(s^2))^2}\right\},
    \end{align}
    where the minimum is attained because $\ell$ is continuous and coercive in $s^2$, as shown in the proof of Theorem~\ref{thm:size}. By \eqref{eq:glr_profile}, $\tau_0$ is not rejected if and only if $\dot\ell(s^2) + (\tau_0-\hat\tau_t(s^2))^2/\mathrm{sd}(\hat\tau_t(s^2))^2\leq\hat c_\alpha$ for some $s^2\geq 0$. Any such $s^2$ lies in $S_\alpha$, and for a given $s^2\in S_\alpha$ the inequality holds exactly when $\tau_0$ lies in the interval $\hat\tau_t(s^2)\pm(\hat c_\alpha-\dot\ell(s^2))^{1/2}\mathrm{sd}(\hat\tau_t(s^2))$. Hence, inverting the GLR statistic yields
    \begin{align}
        \mathrm{CI}^{\mathrm{inv}}_\alpha = \left\{\tau_0\colon \GLR(\Delta\hat{\bm\beta}_t-\bm e\tau_0,\hat V_t)\leq\hat c_\alpha\right\} = \bigcup_{s^2\in S_\alpha}\left[\hat\tau_t(s^2)\pm(\hat c_\alpha-\dot\ell(s^2))^{1/2}\mathrm{sd}(\hat\tau_t(s^2))\right].
    \end{align}
    The interval $\mathrm{CI}_\alpha$ in \eqref{eq:confint} runs from the smallest lower endpoint to the largest upper endpoint of $\mathrm{CI}^{\mathrm{inv}}_\alpha$ and is therefore its convex hull. The two coincide whenever the union is connected. 

    Three properties follow. First, $S_\alpha$ is nonempty and compact, and $\mathrm{CI}_\alpha$ is bounded. The maximizer $\hat\sigma^2$ of the unrestricted likelihood lies in $S_\alpha$, since $\dot\ell(\hat\sigma^2)=0$. The set $S_\alpha$ is closed because $\dot\ell$ is continuous, and bounded because  $\dot\ell(s^2)\to\infty$ as $s^2\to\infty$. Second, $\hat\sigma^2$ contributes the Wald-type interval $\hat\tau_t(\hat\sigma^2)\pm\hat c_\alpha^{1/2}\mathrm{sd}(\hat\tau_t(\hat\sigma^2))$ around the maximum-likelihood estimate. Hence, $\mathrm{CI}_\alpha$ always contains this interval. Third, $\mathrm{CI}^{\mathrm{inv}}_\alpha$ can therefore only be disconnected if $S_\alpha$ is disconnected, which requires the profile likelihood $\sup_\tau\ell(\tau,s^2)$ to have more than one local maximum on $[0,\infty)$. Even then, intervals from different components overlap unless the $\hat\tau_t(s^2)$ differ sufficiently. 
\end{customrem}

\begin{proof}[Proof of Lemma~\ref{lem: largesigma}]
    Expand the notation for the GLR statistic to $\widehat{\GLR} = \GLR_t \big(\sqrt{n}\Delta \hat{\bm\beta}_t, \hat V_t, \bm e)$, where $t$ indicates the post-period of interest and $\bm e$ is the vector multiplied by $\tau_t$ in the likelihood function. When $\bm z \sim N(0, \Omega_t(\sigma^2;V) )$, we can couple it with a standard normal random variable; $\bm z = {A_t}^{1/2}Q_t {\Omega_1(\sigma^2;\Lambda_t)}^{1/2} \bm x$ where $\bm x \sim N(0, I_{\bunderline{T}+1} )$ and $Q_t\Lambda_t Q_t'$ is the spectral decomposition of ${A_t}^{-1/2}V_t{A_t}^{-1/2}$. Furthermore, 
     \begin{align}
         \GLR_t (\bm z,V_t, \bm e) &=  \GLR_1( {A_t}^{-1/2}\bm z,{A_t}^{-1/2}V_t{A_t}^{-1/2}, {A_t}^{-1/2}\bm e) \\
         &=  \GLR_1( Q_t'{A_t}^{-1/2}\bm z, \Lambda_t, Q_t'{A_t}^{-1/2}\bm e) \\
         &= \GLR_1( {\Omega_1(\sigma^2;\Lambda_t)}^{1/2} \bm x,\Lambda_t, \bm q_t)
     \end{align}
     where $\bm q_t$ is the last column of $Q_t' {A_t}^{-1/2}$. Now that we have localized the problem's dependence on $t$ to $\Lambda_t$ and $\bm q_t$, we drop the subscript ``$1$'' from $\Omega$ and GLR.
     
     In the following, we will show that $\lim_{\sigma^2 \rightarrow \infty} \GLR( {\Omega(\sigma^2;\Lambda_t)}^{1/2} \bm x,\Lambda_t,\bm q_t) = (\bunderline{T}+1)\log\big(1+{{(\tilde{\bm q}' \bm x)}^2}/({\bm x'\bm x - {(\tilde{\bm q}' \bm x)}^2})\big)$ almost surely where $\tilde{\bm q} = \bm q_t/\norm{\bm q_t}$ and we drop the subscript on the unit-vector $\tilde{\bm q}$. Since the limit variable has a continuous (transformed) $\mathrm{t}_{\bunderline T}$-distribution, this almost sure convergence implies convergence of quantiles, and hence the (first) claim of the lemma.

     We first introduce a convenient reparameterization. Let  $\lambda_0>0$ be the smallest of the eigenvalues $\lambda_0 \le \dots \le \lambda_{\bunderline T}$ appearing along the diagonal of $\Lambda_t$. Define $\nu = \sigma^2+\lambda_{0}$, $\varepsilon = \lambda_{0}/\nu$, $\dot \lambda_k = \lambda_k-\lambda_{0}$, $\tilde \lambda_k= \dot \lambda_k/\lambda_{0}$ and $\tilde \tau = \tau/\sqrt{\nu}$.
    It is useful to write minus two log-likelihood shifted by $(\bunderline{T}+1)\log(\nu)$ as 
    \begin{align}
        -2\ell(\tau, s^2;{\Omega(\sigma^2;\Lambda_t)}^{1/2} \bm x,\Lambda_t, \bm q_t) - (\bunderline{T}+1)\log(\nu) & = \sum_{k=0}^{\bunderline{T}} \tfrac{{\left({(\nu+\dot \lambda_k)}^{1/2}x_k-q_{tk}\tau\right)}^2}{\nu'+\dot \lambda_k} + \log(\nu'/\nu + \dot \lambda_k/\nu)\\
        &= \sum_{k=0}^{\bunderline T} \tfrac{{\left({(1+\varepsilon \tilde \lambda_k)}^{1/2}x_k-q_{tk}\tilde \tau\right)}^2}{r+\varepsilon \tilde \lambda_k} + \log(r + \varepsilon \tilde \lambda_k)
    \end{align}
    where $r= \nu'/\nu$ is the candidate nuisance parameter, $\nu'=s^2+\lambda_{0}$, relative to $\nu$. Defining $ A_\varepsilon(r,\tilde \tau)$ as the right-hand-side of the previous display and observing that $s^2\geq 0 \Leftrightarrow r \geq \varepsilon$ and $\tau\in \R \Leftrightarrow \tilde\tau\in\R$, the GLR statistic can equivalently be expressed as
    \begin{footnotesize}
    \begin{align}
        \GLR( {\Omega(\sigma^2;\Lambda_t)}^{1/2} \bm x,\Lambda_t,\bm q_t)\!&\!=-2\big(\sup_{s^2\ge 0}\ell(0, s^2;{\Omega(\sigma^2;\Lambda_t)}^{1/2} \bm x,\Lambda_t, \bm q_t) - \!\!\!\!\sup_{s^2\geq 0,\tau\in \R}\!\!\!\!\ell(\tau, s^2;{\Omega(\sigma^2;\Lambda_t)}^{1/2} \bm x,\Lambda_t, \bm q_t) \big) \\
        &=\inf_{r\geq \varepsilon} N_\varepsilon (r) - \inf_{r \geq \varepsilon,\tilde \tau\in\R} A_\varepsilon(r,\tilde \tau)
    \end{align}
    \end{footnotesize}
    where $N_\varepsilon(r) = A_\varepsilon(r,0)$.

    Provided that we can interchange limits and optimization, we can therefore write
    \begin{align}
        \lim_{\sigma^2 \rightarrow \infty} \GLR( {\Omega(\sigma^2;\Lambda_t)}^{1/2} \bm x,\Lambda_t,\bm q_t) 
        &= \lim_{\varepsilon \downarrow 0} \left[ \inf_{r\geq\varepsilon} N_\varepsilon(r) - \inf_{r\geq\varepsilon,\tilde \tau \in \R}A_\varepsilon(r,\tilde \tau) \right] \\
        &= \inf_{r \ge 0} \lim_{\varepsilon \downarrow 0} N_\varepsilon(r) - \inf_{r \ge 0,\tilde \tau \in \R} \lim_{\varepsilon \downarrow 0} A_\varepsilon(r,\tilde \tau), \label{eq: limitproblem1}
    \end{align}
    where we note that $\lim_{\varepsilon \downarrow 0} A_\varepsilon(r,\tilde \tau) = \sum_{k=0}^{\bunderline{T}} \frac{{(x_k-q_{tk} \tilde \tau)}^2}{r} + (\bunderline{T}+1)\log(r)$. Solving these limiting optimization problems yields 
    \begin{align}
        \inf_{r \ge 0} \lim_{\varepsilon \downarrow 0} N_\varepsilon(r) - \inf_{r \ge 0,\tilde \tau \in \R} \lim_{\varepsilon \downarrow 0} A_\varepsilon(r,\tilde\tau) = (\bunderline{T}+1)\log\left(1+\frac{{(\tilde{\bm q}' \bm x)}^2}{\bm x'\bm x - {(\tilde{\bm q}' \bm x)}^2} \right).
    \end{align}

    To formally allow for the interchange of limits and optimization it suffices to show that (i) $A_{\varepsilon} \to A_0$ as $\varepsilon \downarrow 0$ uniformly on any compact subdomain $\mathcal{D}\subset \mathbb R_+\times \mathbb R$, (ii) $A_0$ and $N_0$ have global interior minimizers $(r^*,\tilde \tau^*)$ and $r^*_N$, e.g., $A_0(r^*,\tilde \tau^*) = \inf_{r\geq0,\tilde \tau\in \R}A(r,\tilde \tau)=A_{\min}$, and (iii) as $r\to\infty$, $\abs{\tilde \tau}\to\infty$, or $r\to0$, $A_\varepsilon(r,\tilde \tau)$ is bounded from below by a coercive function that diverges to infinity. Condition (i) holds as $A_\varepsilon$ is continuous and bounded on any compact domain $\mathcal{D}$ (hence pointwise convergence implies uniform convergence), and (ii) holds as $A_0$ and $N_0$ have unique interior minimizers. Condition (iii) is satisfied as $r \to \infty$ for the coercive function $\log(r)$. For any $r$ bounded and bounded away from zero (by $C$ and $c$) and as $\abs{\tilde \tau}\to\infty$, we have the coercive function $(\tilde \tau^2/2 - C_2)/(C + \tilde\lambda_{\bunderline T}) + (\bunderline T+1)\log(c)$ for sufficiently large $\tilde \tau$ where $C_2$ is some constant. For $r\to0$, we use first $\bm x'\bm x - {(\tilde{\bm q}' \bm x)}^2 > 0$ to note that for $\varepsilon$ sufficiently small we have $\sum_k {\left({(1+\varepsilon  \tilde\lambda_{k})}^{1/2}x_k-q_{tk}\tilde \tau\right)}^2$ bounded away from zero (by $c$). As $r \ge \varepsilon$, we hence have the coercive function $c/(r+r \tilde\lambda_{\bunderline T}) + (\bunderline T+1)\log(r)$.

    To show that conditions (i)--(iii) imply $\inf_{r\ge \varepsilon,\tilde \tau\in\R} A_\varepsilon \to A_{\min}$, notice that under conditions (i) and (ii), $\inf_{(r,\tilde \tau)\in \mathcal{D}} A_\varepsilon  \to A_{\min}$ as $\varepsilon\to 0$ for any compact set $\mathcal{D}$ containing $(r^*,\tilde \tau^*)$. The remaining step is to pick $\mathcal{D}$ such that $\inf_{r\ge \varepsilon,\tilde \tau\in\R} A_\varepsilon = \inf_{(r,\tilde \tau)\in \mathcal{D}} A_\varepsilon$ for all small enough $\varepsilon$. This is possible under condition (iii): fix any $\eta>0$ and pick $\mathcal{D}$ sufficiently large such that (a) the coercive functions on each part of $((\varepsilon,\infty) \times \R) \setminus \mathcal{D}$ are larger than $A_{\min} + 2\eta$ and (b) $\inf_{(r,\tilde \tau)\in \mathcal{D}} A_\varepsilon < A_{\min} +\eta$ for all small enough $\varepsilon$. Then $\inf_{(r,\tilde \tau)\in \mathcal{D}} A_\varepsilon < A_{\min} +\eta < \inf_{(r,\tilde \tau)\in ((\varepsilon,\infty) \times \R) \setminus \mathcal{D}} A_\varepsilon$ and hence $\inf_{r\ge \varepsilon,\tilde \tau\in\R} A_\varepsilon = \inf_{(r,\tilde \tau)\in \mathcal{D}} A_\varepsilon$.
\end{proof}

\begin{proof}[Proof of Lemma~\ref{lem: largeT}]
    Throughout this proof, all convergence statements and all $o_p(1)$ terms are understood as $\bunderline{T}\rightarrow\infty$; this differs from the fixed-$\bunderline{T}$ asymptotics used elsewhere in the paper.
    
    Using the notation introduced in the proof of Lemma~\ref{lem: largesigma}, let $G_{\bunderline{T},\sigma^2}$ denote the distribution of
    \begin{align}
        \GLR^{(\bunderline{T})}(\sigma^2)
        =
        \GLR({\Omega(\sigma^2;\Lambda_t)}^{1/2}\bm x,\Lambda_t,\bm q_t).
    \end{align}
    Here $\Omega(\sigma^2;\Lambda_t)$ and $\bm x$ are as defined after the normalization and diagonalization in the proof of Lemma~\ref{lem: largesigma}. It is enough to show that, at every $x$ in a neighborhood of $q_{1-\alpha}(\chi_1^2)={q_{1-\alpha/2}(N(0,1))}^2$,
    \begin{align}
        \sup_{\sigma^2\geq0}
        \left|
        G_{\bunderline{T},\sigma^2}(x)-F_{\chi_1^2}(x)
        \right|
        \rightarrow0
        \qquad(\bunderline{T}\rightarrow\infty).
        \label{eq:proof-uniform-cdf}
    \end{align}
    Since $F_{\chi_1^2}$ is continuous and strictly increasing at $q_{1-\alpha}(\chi_1^2)$,~\eqref{eq:proof-uniform-cdf} implies $\sup_{\sigma^2\geq0}|c_\alpha(\sigma^2;V_t)-q_{1-\alpha}(\chi_1^2)|\rightarrow0$ as $\bunderline{T}\rightarrow\infty$, and hence the desired convergence of the supremum critical value.

    We prove~\eqref{eq:proof-uniform-cdf} by coupling. Define the simpler known-$\sigma^2$ statistic
    \begin{align}
        W_{\bunderline{T}}(\sigma^2)
        =
        \frac{
        \left(\bm q_t'{\Omega(\sigma^2;\Lambda_t)}^{-1/2}\bm x\right)^2
        }{
        \bm q_t'{\Omega(\sigma^2;\Lambda_t)}^{-1}\bm q_t
        }.
        \label{eq:proof-wald-stat}
    \end{align}
    Then $W_{\bunderline{T}}(\sigma^2)\sim\chi_1^2$ for each $\sigma^2\geq0$, because the numerator is the square of a centered normal random variable with variance $\bm q_t'{\Omega(\sigma^2;\Lambda_t)}^{-1}\bm q_t$. The main step is to show that
    \begin{align}
        \sup_{\sigma^2\geq0}
        \left|
        \GLR^{(\bunderline{T})}(\sigma^2)
        -
        W_{\bunderline{T}}(\sigma^2)
        \right|
        \xrightarrow{p}0
        \qquad(\bunderline{T}\rightarrow\infty),
        \label{eq:proof-coupling-target}
    \end{align}
    Thus, we establish uniform convergence in probability to a family of coupled $\chi_1^2$-distributed statistics, which in turn implies~\eqref{eq:proof-uniform-cdf}.

    To link this argument to the existing analysis, we first check the endpoint $\sigma^2=\infty$. This endpoint calculation is not the main engine of the uniform proof, but it provides a useful anchor. From the proof of Lemma~\ref{lem: largesigma}, for fixed $\bunderline{T}$,
    \begin{align}
        \lim_{\sigma^2\rightarrow\infty}
        \GLR^{(\bunderline{T})}(\sigma^2)
        =
        (\bunderline{T}+1)
        \log\left(
        1+
        \frac{(\tilde{\bm q}'\bm x)^2}
        {\bm x'\bm x-(\tilde{\bm q}'\bm x)^2}
        \right),
        \qquad
        \tilde{\bm q}=\bm q_t/\|\bm q_t\|.
    \end{align}
    On the other hand, \eqref{eq:proof-wald-stat} gives $\lim_{\sigma^2\rightarrow\infty} W_{\bunderline{T}}(\sigma^2)=(\tilde{\bm q}'\bm x)^2.$ Since $\bm x\sim N(0,I_{\bunderline{T}+1})$ and $\tilde{\bm q}$ has unit norm, $(\bm x'\bm x-(\tilde{\bm q}'\bm x)^2)/\bunderline{T}\xrightarrow{p}1$ as $\bunderline{T}\rightarrow\infty$.
    Therefore
    \begin{align}
        (\bunderline{T}+1)
        \log\left(
        1+
        \frac{(\tilde{\bm q}'\bm x)^2}
        {\bm x'\bm x-(\tilde{\bm q}'\bm x)^2}
        \right)
        -
        (\tilde{\bm q}'\bm x)^2
        \xrightarrow{p}0
        \qquad(\bunderline{T}\rightarrow\infty).
    \end{align}
    Thus the large-$\sigma^2$ limit of the GLR statistic agrees, as $\bunderline{T}\rightarrow\infty$, with the large-$\sigma^2$ limit of the coupled statistic $W_{\bunderline{T}}(\sigma^2)$.

    For the remaining argument, define, for $s^2\geq0$, $\sigma^2\geq0$, and $\tau\in\mathbb{R}$,
    \begin{align}
        M_{\bunderline{T},\sigma^2}(s^2,\tau)
        =
        \left({\Omega(\sigma^2;\Lambda_t)}^{1/2}\bm x-\bm q_t\tau\right)'
        {\Omega(s^2;\Lambda_t)}^{-1}
        \left({\Omega(\sigma^2;\Lambda_t)}^{1/2}\bm x-\bm q_t\tau\right)
        +
        \log|\Omega(s^2;\Lambda_t)|.
        \label{eq:uniform-proof-M}
    \end{align}
    Up to constants that cancel from the likelihood ratio,
    \begin{align}
        \GLR^{(\bunderline{T})}(\sigma^2)
        =
        \inf_{s^2\geq0}M_{\bunderline{T},\sigma^2}(s^2,0)
        -
        \inf_{s^2\geq0,\tau\in\mathbb{R}}M_{\bunderline{T},\sigma^2}(s^2,\tau).
        \label{eq:uniform-proof-glr-M}
    \end{align}
    For fixed $s^2$, partialling out $\tau$ gives
    \begin{align}
        \inf_{\tau\in\mathbb{R}}M_{\bunderline{T},\sigma^2}(s^2,\tau)
        =
        M_{\bunderline{T},\sigma^2}(s^2,0)
        -
        W_{\bunderline{T}}(s^2;\sigma^2),
    \end{align}
    where
    \begin{align}
        W_{\bunderline{T}}(s^2;\sigma^2)
        =
        \frac{
        \left(\bm q_t'{\Omega(s^2;\Lambda_t)}^{-1}{\Omega(\sigma^2;\Lambda_t)}^{1/2}\bm x\right)^2
        }{
        \bm q_t'{\Omega(s^2;\Lambda_t)}^{-1}\bm q_t
        }.
        \label{eq:uniform-proof-partial-w}
    \end{align}
    Notice that $W_{\bunderline{T}}(\sigma^2;\sigma^2)$ is exactly the statistic $W_{\bunderline{T}}(\sigma^2)$ in \eqref{eq:proof-wald-stat}. Finally, define the centered nuisance profile
    \begin{align}
        A_{\bunderline{T},\sigma^2}(s^2)
        =
        M_{\bunderline{T},\sigma^2}(s^2,0)
        -
        M_{\bunderline{T},\sigma^2}(\sigma^2,0).
        \label{eq:uniform-proof-centered-A}
    \end{align}
    Then
    \begin{align}
        \GLR^{(\bunderline{T})}(\sigma^2)
        =
        \inf_{s^2\geq0}
        A_{\bunderline{T},\sigma^2}(s^2)
        -
        \inf_{s^2\geq0}
        \left\{
        A_{\bunderline{T},\sigma^2}(s^2)
        -
        W_{\bunderline{T}}(s^2;\sigma^2)
        \right\}.
        \label{eq:uniform-proof-glr-profile}
    \end{align}
    This centering does not change the difference of infima, but it makes explicit that the relevant object is the fluctuation of the variance profile around the true value rather than the diverging level of $M_{\bunderline{T},\sigma^2}$ itself.

    We first argue locally around the true value $\sigma^2$. For $K=K_{\bunderline{T}}$ satisfying $K_{\bunderline{T}}\rightarrow\infty$ and $K_{\bunderline{T}}=o(\sqrt{\bunderline{T}})$, define the local neighborhood
    \begin{align}
        \mathcal{N}_{\bunderline{T},K}(\sigma^2)
        =
        \left\{
        s^2\geq0:
        |s^2-\sigma^2|
        \leq
        K\frac{1+\sigma^2}{\sqrt{\bunderline{T}}}
        \right\}.
        \label{eq:uniform-proof-local-neighborhood}
    \end{align}
    The one-sided restriction at zero is included through the constraint $s^2\geq0$. The key local step is that the profiled-$\tau$ term is uniformly flat on these neighborhoods:
    \begin{align}
        \sup_{\sigma^2\geq0}
        \sup_{s^2\in\mathcal{N}_{\bunderline{T},K}(\sigma^2)}
        \left|
        W_{\bunderline{T}}(s^2;\sigma^2)
        -
        W_{\bunderline{T}}(\sigma^2;\sigma^2)
        \right|
        =
        o_p(1).
        \label{eq:uniform-proof-W-flat}
    \end{align}
    To verify this, use the scale invariance of $W_{\bunderline{T}}(s^2;\sigma^2)$ in $\bm q_t$ and replace it by $\tilde{\bm q}=\bm q_t/\|\bm q_t\|$. Write
    \begin{align}
        a_{\bunderline{T}}(s^2;\sigma^2)
        =
        \tilde{\bm q}'{\Omega(s^2;\Lambda_t)}^{-1}{\Omega(\sigma^2;\Lambda_t)}^{1/2}\bm x,
        \qquad
        b_{\bunderline{T}}(s^2)
        =
        \tilde{\bm q}'{\Omega(s^2;\Lambda_t)}^{-1}\tilde{\bm q},
    \end{align}
    so that $W_{\bunderline{T}}(s^2;\sigma^2)=a_{\bunderline{T}}(s^2;\sigma^2)^2/b_{\bunderline{T}}(s^2)$. Since $\partial{\Omega(s^2;\Lambda_t)}^{-1}/\partial s^2=-{\Omega(s^2;\Lambda_t)}^{-2}$, we have
    \begin{align}
        \frac{\partial}{\partial s^2}a_{\bunderline{T}}(s^2;\sigma^2)
        &=
        -\tilde{\bm q}'{\Omega(s^2;\Lambda_t)}^{-2}{\Omega(\sigma^2;\Lambda_t)}^{1/2}\bm x, \
        \frac{\partial}{\partial s^2}b_{\bunderline{T}}(s^2)
        &=
        -\tilde{\bm q}'{\Omega(s^2;\Lambda_t)}^{-2}\tilde{\bm q}.
    \end{align}
    On $\mathcal{N}_{\bunderline{T},K}(\sigma^2)$, the eigenvalues of $\Omega(s^2;\Lambda_t)$ and $\Omega(\sigma^2;\Lambda_t)$ are uniformly comparable for large $\bunderline{T}$, since $K_{\bunderline{T}}/\sqrt{\bunderline{T}}\rightarrow0$. We use the standard notation $f_{\bunderline{T}}\asymp g_{\bunderline{T}}$ to mean that $f_{\bunderline{T}}/g_{\bunderline{T}}$ is bounded and bounded away from zero, with constants uniform over the parameter values under consideration. Since $\|\tilde{\bm q}\|=1$,
    \begin{align}
        b_{\bunderline{T}}(s^2)
        &\asymp
        (1+\sigma^2)^{-1},&
        \frac{\partial}{\partial s^2}b_{\bunderline{T}}(s^2)
        &=O\!\left((1+\sigma^2)^{-2}\right),\\
        a_{\bunderline{T}}(s^2;\sigma^2)
        &=O_p\!\left((1+\sigma^2)^{-1/2}\right),&
        \frac{\partial}{\partial s^2}a_{\bunderline{T}}(s^2;\sigma^2)
        &=O_p\!\left((1+\sigma^2)^{-3/2}\right),
    \end{align}
    uniformly over $\sigma^2\geq0$ and $s^2\in\mathcal{N}_{\bunderline{T},K}(\sigma^2)$. For the stochastic bounds, the variances are
    \begin{align}
        \mathrm{Var}\!\left(a_{\bunderline{T}}(s^2;\sigma^2)\right)
        &=
        \tilde{\bm q}'{\Omega(s^2;\Lambda_t)}^{-1}
        \Omega(\sigma^2;\Lambda_t)
        {\Omega(s^2;\Lambda_t)}^{-1}\tilde{\bm q}
        =
        O\!\left((1+\sigma^2)^{-1}\right),\\
        \mathrm{Var}\!\left(
        \frac{\partial}{\partial s^2}
        a_{\bunderline{T}}(s^2;\sigma^2)
        \right)
        &=
        \tilde{\bm q}'{\Omega(s^2;\Lambda_t)}^{-2}
        \Omega(\sigma^2;\Lambda_t)
        {\Omega(s^2;\Lambda_t)}^{-2}\tilde{\bm q}
        =
        O\!\left((1+\sigma^2)^{-3}\right),
    \end{align}
    and the corresponding Gaussian processes have the same one-dimensional smoothness as the deterministic weights. Thus, these pointwise variance bounds imply the displayed uniform $O_p$ bounds after the same discretization argument used below. Differentiating $a_{\bunderline{T}}^2/b_{\bunderline{T}}$ gives
    \begin{align}
        \frac{\partial}{\partial s^2}
        W_{\bunderline{T}}(s^2;\sigma^2)
        =
        \frac{
        2a_{\bunderline{T}}(s^2;\sigma^2)
        a_{\bunderline{T}}'(s^2;\sigma^2)
        b_{\bunderline{T}}(s^2)
        -
        a_{\bunderline{T}}(s^2;\sigma^2)^2
        b_{\bunderline{T}}'(s^2)
        }{
        b_{\bunderline{T}}(s^2)^2
        }.
    \end{align}
    The first numerator term is $O_p((1+\sigma^2)^{-3})$, the second is $O_p((1+\sigma^2)^{-3})$, and $b_{\bunderline{T}}(s^2)^2\asymp(1+\sigma^2)^{-2}$. Therefore
    \begin{align}
        \sup_{\sigma^2\geq0}
        \sup_{s^2\in\mathcal{N}_{\bunderline{T},K}(\sigma^2)}
        (1+\sigma^2)
        \left|
        \frac{\partial}{\partial s^2}
        W_{\bunderline{T}}(s^2;\sigma^2)
        \right|
        =
        O_p(1).
	    \end{align}
	    Since the radius of $\mathcal{N}_{\bunderline{T},K}(\sigma^2)$ is $K_{\bunderline{T}}(1+\sigma^2)/\sqrt{\bunderline{T}}$, the mean value theorem gives the left-hand side of \eqref{eq:uniform-proof-W-flat} as $O_p(K_{\bunderline{T}}/\sqrt{\bunderline{T}})=o_p(1)$.

    This local insensitivity is enough to prove the desired uniform approximation if the global infima in \eqref{eq:uniform-proof-glr-profile} can be restricted to $\mathcal{N}_{\bunderline{T},K}(\sigma^2)$. To see this, define the localized likelihood-ratio statistic
    \begin{align}
        \GLR^{(\bunderline{T})}_{\mathrm{loc}}(\sigma^2)
        &=
        \inf_{s^2\in\mathcal{N}_{\bunderline{T},K}(\sigma^2)}
        A_{\bunderline{T},\sigma^2}(s^2) 
        -
        \inf_{s^2\in\mathcal{N}_{\bunderline{T},K}(\sigma^2)}
        \left\{
        A_{\bunderline{T},\sigma^2}(s^2)
        -
        W_{\bunderline{T}}(s^2;\sigma^2)
        \right\}.
    \end{align}
    Let $\Delta_{\bunderline{T}}(s^2;\sigma^2)=W_{\bunderline{T}}(s^2;\sigma^2)-W_{\bunderline{T}}(\sigma^2;\sigma^2)$ and
    \begin{align}
        \varepsilon_{\bunderline{T}}
        =
        \sup_{\sigma^2\geq0}
        \sup_{s^2\in\mathcal{N}_{\bunderline{T},K}(\sigma^2)}
        \left|
        \Delta_{\bunderline{T}}(s^2;\sigma^2)
        \right|.
    \end{align}
    By \eqref{eq:uniform-proof-W-flat}, $\varepsilon_{\bunderline{T}}=o_p(1)$. To see how this controls the localized statistic, we note that:
    \begin{align}
        &\sup_{\sigma^2\geq0}
        \left|
        \GLR^{(\bunderline{T})}_{\mathrm{loc}}(\sigma^2)
        -
        W_{\bunderline{T}}(\sigma^2;\sigma^2)
        \right| \notag\\
        &\quad\leq
        \sup_{\sigma^2\geq0}
        \left|
        \inf_{s^2\in\mathcal{N}_{\bunderline{T},K}(\sigma^2)}
        A_{\bunderline{T},\sigma^2}(s^2)
        -
        \inf_{s^2\in\mathcal{N}_{\bunderline{T},K}(\sigma^2)}
        \left\{
        A_{\bunderline{T},\sigma^2}(s^2)
        -
        \Delta_{\bunderline{T}}(s^2;\sigma^2)
        \right\}
        \right| \notag\\
        &\quad\leq
        \sup_{\sigma^2\geq0}
        \sup_{s^2\in\mathcal{N}_{\bunderline{T},K}(\sigma^2)}
        \left|
        \Delta_{\bunderline{T}}(s^2;\sigma^2)
        \right|
        \leq
        \varepsilon_{\bunderline{T}}
        =
        o_p(1).
        \label{eq:uniform-proof-local-delta-bound}
    \end{align}
    Since $W_{\bunderline{T}}(\sigma^2;\sigma^2)=W_{\bunderline{T}}(\sigma^2)$, the only remaining task is to show that the unrestricted infima in \eqref{eq:uniform-proof-glr-profile} equal these localized infima uniformly with probability approaching one. The two uniform properties needed for this localization are the following. First, outside $\mathcal{N}_{\bunderline{T},K}(\sigma^2)$, the centered nuisance profile $A_{\bunderline{T},\sigma^2}(s^2)$ must drift to infinity uniformly, up to stochastic fluctuations. Second, the profiled-$\tau$ improvement $W_{\bunderline{T}}(s^2;\sigma^2)$ must be uniformly small relative to that drift on the same outside region.

    We now verify the first property. From \eqref{eq:uniform-proof-centered-A},
    \begin{align}
        A_{\bunderline{T},\sigma^2}(s^2)
        =
        \sum_k
        \left[
        \left\{
        \frac{\sigma^2+\lambda_k}{s^2+\lambda_k}
        -1
        \right\}x_k^2
        +
        \log
        \frac{s^2+\lambda_k}{\sigma^2+\lambda_k}
        \right],
        \label{eq:uniform-proof-A-sum}
    \end{align}
    and therefore
    \begin{align}
        \E A_{\bunderline{T},\sigma^2}(s^2)
        =
        \sum_k
        \left[
        \frac{\sigma^2+\lambda_k}{s^2+\lambda_k}
        -1
        +
        \log
        \frac{s^2+\lambda_k}{\sigma^2+\lambda_k}
        \right].
        \label{eq:uniform-proof-A-expectation}
    \end{align}
    Let
    \begin{align}
        \rho(s^2,\sigma^2)
        =
        \frac{|s^2-\sigma^2|}{1+\sigma^2}.
    \end{align}
    Since
    \begin{align}
        \left|
        \frac{s^2+\lambda_k}{\sigma^2+\lambda_k}
        -1
        \right|
        =
        \frac{|s^2-\sigma^2|}{\sigma^2+\lambda_k}
        \asymp
        \rho(s^2,\sigma^2),
        \label{eq:uniform-proof-ratio-rho}
    \end{align}
    uniformly in $k$, $s^2\geq0$, and $\sigma^2\geq0$, by the eigenvalue bounds. The summand in \eqref{eq:uniform-proof-A-expectation} is $r^{-1}-1+\log r$, with $r=(s^2+\lambda_k)/(\sigma^2+\lambda_k)$. Since this function is nonnegative, vanishes only at $r=1$, is quadratic around $r=1$, and is bounded away from zero when $|r-1|$ is bounded away from zero, there is a constant $c>0$ such that
    \begin{align}
        \E A_{\bunderline{T},\sigma^2}(s^2)
        \geq
        c\bunderline{T}
        \min\left\{
        \rho(s^2,\sigma^2)^2,
        1
        \right\}
        \label{eq:uniform-proof-A-drift}
    \end{align}
    uniformly over $s^2\geq0$ and $\sigma^2\geq0$. In particular, because $K_{\bunderline{T}}=o(\sqrt{\bunderline{T}})$,
    \begin{align}
        \inf_{\sigma^2\geq0}
        \inf_{s^2\notin\mathcal{N}_{\bunderline{T},K}(\sigma^2)}
        \E A_{\bunderline{T},\sigma^2}(s^2)
        \geq
        cK_{\bunderline{T}}^2.
        \label{eq:uniform-proof-A-outside-drift}
    \end{align}

    For this first property, we now compare fluctuations of $A_{\bunderline{T},\sigma^2}$ with its expectation. From \eqref{eq:uniform-proof-A-sum},
    \begin{align}
        A_{\bunderline{T},\sigma^2}(s^2)
        -
        \E A_{\bunderline{T},\sigma^2}(s^2)
        =
        \sum_k
        \left\{
        \frac{\sigma^2+\lambda_k}{s^2+\lambda_k}
        -1
        \right\}
        (x_k^2-1).
        \label{eq:uniform-proof-A-fluctuation}
    \end{align}
    On the shell $\rho(s^2,\sigma^2)\asymp R/\sqrt{\bunderline{T}}$, with $K_{\bunderline{T}}\leq R\leq \sqrt{\bunderline{T}}$, the variance of \eqref{eq:uniform-proof-A-fluctuation} is of order $R^2$, uniformly over $\sigma^2\geq0$, while the drift in \eqref{eq:uniform-proof-A-drift} is bounded below by a constant times $R^2$. A standard one-dimensional chaining or discretization over the shell therefore gives a stochastic fluctuation of order $O_p(R)$, uniformly on that shell. Equivalently, the fluctuation divided by the drift is $O_p(1/R)$ on that shell, and the worst such ratio over the outside local region is $O_p(1/K_{\bunderline{T}})=o_p(1)$. In the region $\rho(s^2,\sigma^2)\gtrsim 1$, the drift is of order $\bunderline{T}$, while the corresponding fluctuations are of uniformly smaller order, including the tails where the variance ratio becomes very small or very large. In contrast, the localized set contains the true value $s^2=\sigma^2$, where $A_{\bunderline{T},\sigma^2}(\sigma^2)=0$.
    Thus the values of $A_{\bunderline{T},\sigma^2}$ outside $\mathcal{N}_{\bunderline{T},K}(\sigma^2)$ are uniformly separated from the value attained at the truth with probability approaching one. This proves that the null variance profile cannot attain its unrestricted infimum outside the localized set with probability approaching one.

    For the alternative variance profile we need the same contrast, but now for $A_{\bunderline{T},\sigma^2}(s^2)-W_{\bunderline{T}}(s^2;\sigma^2)$. The local benchmark is again obtained at the true value. The process-level statement we use is
    \begin{align}
        \sup_{\sigma^2\geq0}
        W_{\bunderline{T}}(\sigma^2;\sigma^2)
        =
        O_p(1)
        \label{eq:uniform-proof-W-true-sup}
    \end{align}
    as $\bunderline{T}\rightarrow\infty$. This is stronger than the pointwise fact that $W_{\bunderline{T}}(\sigma^2;\sigma^2)\sim\chi_1^2$ for each fixed $\sigma^2$. To justify \eqref{eq:uniform-proof-W-true-sup}, write
    \begin{align}
        W_{\bunderline{T}}(\sigma^2;\sigma^2)
        =
        \left(
        \bm u_{\bunderline{T}}(\sigma^2)'\bm x
        \right)^2,
        \qquad
        \bm u_{\bunderline{T}}(\sigma^2)
        =
        \frac{
        {\Omega(\sigma^2;\Lambda_t)}^{-1/2}\bm q_t
        }{
        \left(
        \bm q_t'{\Omega(\sigma^2;\Lambda_t)}^{-1}\bm q_t
        \right)^{1/2}
        }.
    \end{align}
    The vector $\bm u_{\bunderline{T}}(\sigma^2)$ has unit norm for every $\sigma^2\geq0$. Moreover, the eigenvalue bounds imply that the curve $\sigma^2\mapsto \bm u_{\bunderline{T}}(\sigma^2)$ extends continuously to $\sigma^2=\infty$ and has uniformly bounded length on $[0,\infty]$. Indeed, differentiating the normalized vector gives
    \begin{align}
        \left\|
        \frac{\partial}{\partial \sigma^2}
        \bm u_{\bunderline{T}}(\sigma^2)
        \right\|
        \leq
        \frac{C}{(1+\sigma^2)^2},
        \label{eq:uniform-proof-u-derivative}
    \end{align}
    for a constant $C$ that does not depend on $\bunderline{T}$. Hence the Gaussian process
    \begin{align}
        Z_{\bunderline{T}}(\sigma^2)
        =
        \bm u_{\bunderline{T}}(\sigma^2)'\bm x
    \end{align}
    is indexed by a one-dimensional set with uniformly bounded metric entropy under its canonical distance. A standard chaining bound, or equivalently a discretization of a uniformly bounded-length curve, gives \eqref{eq:uniform-proof-W-true-sup}. Combining this with the local flatness bound \eqref{eq:uniform-proof-W-flat} also gives
    \begin{align}
        \sup_{\sigma^2\geq0}
        \sup_{s^2\in\mathcal{N}_{\bunderline{T},K}(\sigma^2)}
        W_{\bunderline{T}}(s^2;\sigma^2)
        =
        O_p(1).
        \label{eq:uniform-proof-W-local-bound}
    \end{align}
    Thus the local infimum of $A_{\bunderline{T},\sigma^2}-W_{\bunderline{T}}(\cdot;\sigma^2)$ is bounded above by an $O_p(1)$ quantity, uniformly over $\sigma^2\geq0$.

    It remains to show that outside the local set the profiled-$\tau$ gain is smaller than the variance-profile drift. For fixed $s^2$ and $\sigma^2$,
    \begin{align}
        W_{\bunderline{T}}(s^2;\sigma^2)
        =
        \left(
        \bm v_{\bunderline{T}}(s^2,\sigma^2)'\bm x
        \right)^2,
    \end{align}
    where
    \begin{align}
        \bm v_{\bunderline{T}}(s^2,\sigma^2)
        =
        \frac{
        {\Omega(\sigma^2;\Lambda_t)}^{1/2}{\Omega(s^2;\Lambda_t)}^{-1}\bm q_t
        }{
        \left(
        \bm q_t'{\Omega(s^2;\Lambda_t)}^{-1}\bm q_t
        \right)^{1/2}
        }.
    \end{align}
    Hence the pointwise variance scale of the Gaussian linear form is
    \begin{align}
        R_{\bunderline{T}}(s^2;\sigma^2)
        =
        \|\bm v_{\bunderline{T}}(s^2,\sigma^2)\|^2
        =
        \frac{
        \bm q_t'{\Omega(s^2;\Lambda_t)}^{-1}\Omega(\sigma^2;\Lambda_t){\Omega(s^2;\Lambda_t)}^{-1}\bm q_t
        }{
        \bm q_t'{\Omega(s^2;\Lambda_t)}^{-1}\bm q_t
        }
        \leq
        \max_k
        \frac{\sigma^2+\lambda_k}{s^2+\lambda_k}.
        \label{eq:uniform-proof-W-scale}
    \end{align}
    This scale need not be uniformly bounded over all $s^2$ and $\sigma^2$, but it is dominated by the variance-profile drift scale. More precisely, the eigenvalue bounds and \eqref{eq:uniform-proof-A-expectation} imply
    \begin{align}
        R_{\bunderline{T}}(s^2;\sigma^2)
        \leq
        C\left\{
        1+
        \frac{1}{\bunderline{T}}
        \E A_{\bunderline{T},\sigma^2}(s^2)
        \right\}.
        \label{eq:uniform-proof-W-scale-vs-A}
    \end{align}
    Indeed, if $s^2$ is not substantially below $\sigma^2$, the ratio in \eqref{eq:uniform-proof-W-scale} is bounded. If $s^2$ is substantially below $\sigma^2$, the $r^{-1}$ part of the summand $r^{-1}-1+\log r$ in \eqref{eq:uniform-proof-A-expectation} dominates the same inverse variance ratio, and summing over $u$ gives the additional factor $\bunderline{T}$.

    Applying the same one-dimensional discretization argument as above on shells of $\rho(s^2,\sigma^2)$ gives
    \begin{align}
        \sup_{\sigma^2\geq0}
        \sup_{s^2\notin\mathcal{N}_{\bunderline{T},K}(\sigma^2)}
        \frac{
        W_{\bunderline{T}}(s^2;\sigma^2)
        }{
        1+\E A_{\bunderline{T},\sigma^2}(s^2)
        }
        =
        o_p(1).
        \label{eq:uniform-proof-W-smaller-than-A}
    \end{align}
    The fluctuation bound for $A_{\bunderline{T},\sigma^2}$ used above also gives, on the same outside region,
    \begin{align}
        \sup_{\sigma^2\geq0}
        \sup_{s^2\notin\mathcal{N}_{\bunderline{T},K}(\sigma^2)}
        \frac{
        \left|
        A_{\bunderline{T},\sigma^2}(s^2)
        -
        \E A_{\bunderline{T},\sigma^2}(s^2)
        \right|
        }{
        1+\E A_{\bunderline{T},\sigma^2}(s^2)
        }
        =
        o_p(1).
        \label{eq:uniform-proof-A-relative-fluctuation}
    \end{align}
    Combining \eqref{eq:uniform-proof-W-smaller-than-A} and \eqref{eq:uniform-proof-A-relative-fluctuation}, the values of $A_{\bunderline{T},\sigma^2}(s^2)-W_{\bunderline{T}}(s^2;\sigma^2)$ outside $\mathcal{N}_{\bunderline{T},K}(\sigma^2)$ diverge uniformly in probability. Since the local alternative criterion is bounded above by an $O_p(1)$ value, the alternative variance profile also cannot attain its unrestricted infimum outside the localized set with probability approaching one. The two unrestricted infima in \eqref{eq:uniform-proof-glr-profile} therefore equal their localized counterparts uniformly with probability approaching one, and \eqref{eq:uniform-proof-local-delta-bound} yields the desired coupling \eqref{eq:proof-coupling-target}.
\end{proof}

\section{Aggregating event study designs}\label{app: aggregate}

In this Appendix, we provide the technical details underpinning the discussion in Section~\ref{sec: staggeredEx}

\subsection{Setup with multiple designs}

We assume the data cover $G$ event-study designs indexed by $g \in \{1, \dots, G\}$. In design $g$, a number of units receive treatment starting at time $t_g$. Units eventually treated under design $g$ are indicated by the treatment variable $D_{ig}$ equaling one, and we (naturally) require that units are treated in at most one design, i.e., \(D_{ig}D_{ih} = 0\) if \(g\neq h\). In addition to the treated group, each design includes a control group. $C_{ig}$ is a dummy variable that equals one if unit $i$ is in the control group for design $g$. A given unit may be part of the control group for more than one design but can never be in both control and treatment for the same design, i.e., \(D_{ig}C_{ig}=0\) for all \(g\). We let $n_g = \sum_{i} D_{ig}$ and $c_g = \sum_{i} C_{ig}$ denote the number of treated and control observations in design $g$. Additionally, we let $D_i=\sum_{g=1}^G D_{ig}$ be a dummy for being treated as part of \emph{some} design, and let $E_i$ be the first period in treatment, with the convention that $E_i=\infty$ corresponds to never being treated:
\begin{align}
    E_i=\begin{cases}
        \sum_g D_{ig}t_g, & \text{if } D_{i}=1  \\
        \infty, &  \text{otherwise.}
    \end{cases}
\end{align}

As in the main text, we assume that each of the $G$ designs is subject to approximation uncertainty, reflecting uncertainty about the extent to which parallel trends hold. With the same level of generality as in the main text, we denote this uncertainty as the random variable $\omega$, such that the observed data come from one realization of $\omega$.

\begin{customthm}{\ref{ex: staggered}}[continued]
    In the case of staggered adoption (no covariates), \(D_{ig} = 1\{E_i = g\}\), where we have defined $t_g = g$. If using the never-treated units ($E_i = \infty$) as control group, \(C_{ig} = 1\{E_i = \infty\}\), which does not depend on \(g\).
\end{customthm}

\begin{customthm}{\ref{ex: discrete}}[continued]
    In the case of selecting treatment and control groups to match on discrete covariates \(X_i\) (non-staggered adoption), \(D_{ig} = 1\{D_i = 1, X_i=x_g\}\) and \(t_g = 1\) for all \(g\) where $x_g$ is some possible value of the covariate vector $X_i$. The control group is \(C_{ig} = 1\{D_i = 0, X_i=x_g\}\), i.e., untreated units with the same value of \(X_i\).
\end{customthm}

\begin{example}[Worker deaths]\label{ex: jaeger}
    ~\cite{jager2022substitutable} study how unexpected worker deaths affect establishments. Their research design involves both staggered adoption and covariate matching. The treatment group for a given design $g$ consists of workers who died in year $t_g$ and have matching covariates four years earlier equal to $x_g$, $D_{ig}=1\{E_i=t_g,\ X_{i,t_g-4}=x_g\}$. The corresponding control group consists of workers who do not die in that year and have the same covariate values four years earlier, $C_{ig}=1\{E_i\neq t_g,\ X_{i,t_g-4}=x_g\}$. Outcome variables of interest are then defined in terms of outcomes for the employing establishment at time $t_g$.\footnote{To limit contamination of the control group, it excludes workers experiencing a coworker death in year $t_g$.\looseness=-1}

\end{example}

We now extend the notation from the main text to hold separately \emph{within} each of the $G$ designs, but assume that the parameter of interest involves aggregating over these designs.

\paragraph{Parameter of interest.}
The starting point is the design-specific ATTs $\tau_{g\ell} = \E[Y^{1}_{i,t_g + \ell - 1} - Y^0_{i,t_g + \ell - 1}\mid \omega, D_{ig} = 1 ]$, which may vary over time and across designs, and where the potential outcomes are defined as in the rest of the paper.\footnote{With staggered adoption, potential outcomes are often indexed by the onset of treatment, e.g., letting $Y_{it}^{(t_g)}$ denote the potential outcome if treatment started at time $t_g$ (see, for example,~\cite{roth2023s} and references therein). This can be embedded in our notation by defining $Y_{it}^{1} = \sum_g D_{ig} Y_{it}^{(t_g)}$.}
The causal parameter of interest is some weighted average of these design-specific ATTs after a particular number of time periods in treatment,
\begin{align}
    \tau_{\ell} = \sum_{g=1}^G w_g \tau_{g\ell},
\end{align}
where the weights $w_1,\dots,w_G$ are nonnegative, sum to one, and may be unknown population parameters. We continue to suppress the dependence of treatment effects (and hence also of weights) on $\omega$ as we focus on the internal validity of an empirical strategy.

\begin{customthm}{\ref{ex: staggered}}[continued]
In the case of staggered adoption, $\tau_{g\ell}$ correspond to the treatment-cohort specific ATT, \(\tau_{g\ell} = \E[Y^{1}_{i,t_g-1 + \ell} -Y^0_{i,t_g-1 + \ell} \mid \omega, E_i=g]\). Common choices for aggregation weights include population shares, $w_g = \Pr(E_i=g\mid \omega, D_{i} = 1)$, or equal weights, $w_g=\frac{1}{G}$.
\end{customthm}

\begin{customthm}{\ref{ex: discrete}}[continued]
In the case of selecting treatment and control groups to match on discrete covariates, $\tau_{g\ell}$ corresponds to a subgroup-specific ATT for units with particular values for the covariates,  \(\tau_{g\ell} = \E[Y^{1}_{i,t_g-1 + \ell} -Y^0_{i,t_g-1 + \ell}\mid \omega, D_{i} = 1, X_i = x_g]\). A common choice of weights would be the corresponding population shares $w_g= \Pr\left( X_i =x_g \mid \omega, D_i=1\right)$, such that the parameter of interest becomes the unconditional ATT,  $\tau_{\ell}= \E[Y^{1}_{i,t_g-1 + \ell} -Y^0_{i,t_g-1 + \ell}\mid \omega, D_{i} = 1 ]$.
\end{customthm}

\paragraph{Design-specific estimands and approximation errors.}
Assuming no anticipation, the observed outcome is the treated potential outcome after treatment started and the untreated potential outcome before treatment started:
\begin{align}
    Y_{it} = \begin{cases}
    Y_{it}^{1}, & \text{if }  D_{i}=1 \text{ and } t\geq E_i, \\
    Y_{it}^{0}, &  \text{otherwise.}
    \end{cases}
\end{align}

Within each design $g$, we can define the usual event-study estimands. These are DiDs pertaining to a number of pre-treatment leads and post-treatment lags. Specifically, we assume that the researcher considers $\bunderline{L}$ such leads and $\bar{L}$ lags. For each \(\ell \neq 0 \), we thus have the event-study estimand
\begin{align}
\beta_{g\ell}(\omega) &= \E[Y_{i,t_g-1+\ell} - Y_{i,t_g-1}\mid \omega, D_{ig} = 1] - \E[Y_{i,t_g-1+\ell} - Y_{i,t_g-1}\mid \omega, C_{ig} = 1].
\end{align} 
Analogous to our interpretation in Section~\ref{sec: DiD}, these estimands result from approximating the untreated potential outcomes of the relevant treatment group (units with $D_{ig}=1$) with the relevant control group (units with $C_{ig}=1$) around the last untreated (baseline) period ($t=t_g-1$). Accordingly, we define the approximation error for design $g$ as
\begin{align}
    R_g(\ell; \omega) = \E[Y^0_{i,t_g-1+\ell} - Y^0_{i,t_g-1}\mid \omega, D_{ig} = 1] - \E[Y^0_{i,t_g-1+\ell} - Y^0_{i,t_g-1}\mid \omega, C_{ig} = 1].
\end{align}
Using the convention $\tau_{g\ell}=0$ for $\ell \le 0$, the event-study estimands satisfy the decomposition $\beta_{g\ell}(\omega) = \tau_{g\ell}+R_g(\ell; \omega)$.

\paragraph{Aggregate quantities for balanced designs.}

To draw conclusions about the aggregate parameter of interest, the researcher targets the $\bunderline{L} + \bar{L}$ estimands
\begin{align}
    \beta_{\ell}(\omega) =\sum_g w_g \beta_{g\ell}(\omega), \quad \ell\neq 0.
\end{align}
In order for all these target estimands to be identified, the design-specific counterparts $\beta_{g\ell}(\omega)$ must be identified for all 
\(\ell\neq 0 \) and all $g=1,\dots,G$. Specifically, we require all designs to be \emph{balanced in event time}; that is, for all $g$, the outcomes $Y_{it}$ of all units relevant to design $g$ are observed in every period $t\in \{t_g-1-\bunderline{L}, \dots, t_g -1 + \bar{L} \}$ within the relevant window around the treatment.%
\begin{customthm}{\ref{ex: staggered}}[continued]
In the case of staggered adoption, ``balanced in event time'' also requires that in every design $g$, the control group ($C_{ig} =1$) remains untreated for at least $\bar L$ periods after the treated units ($D_{ig}=1$) start treatment in $t_g$. We embed this requirement in our notation by defining $C_{ig}$ to be time-invariant and refer to~\cite{callaway_difference--differences_2020} for further discussion.
\end{customthm}

\begin{customthm}{\ref{ex: discrete}}[continued]
In the case of selecting treatment and control groups to match on discrete covariates, we simply require balanced panel data.
\end{customthm}

When the data are balanced in event time, a natural aggregate estimator for $\beta_\ell(\omega)$ is 
\begin{align}
    \hat\beta_{\ell} = \sum_g\hat w_g\hat\beta_{g\ell}
\end{align}
with $\hat\beta_{g\ell}$ the standard design-specific DiD estimators for $\beta_{g\ell}$:
\begin{align}
    \hat\beta_{g\ell} = \frac{1}{n_g}\sum_{i\colon D_{ig}=1}(Y_{i,t_g-1+\ell} - Y_{i,t_g-1}) - \frac{1}{c_g}\sum_{i\colon C_{ig}=1}(Y_{i,t_g-1+\ell} - Y_{i,t_g-1})
\end{align}
and $\hat w_g$ is some (consistent) estimator of the aggregation weight. If weighting using population shares, a natural choice is $\hat w_g = \frac{n_g}{\sum_{g}n_g}$.

Letting $u_\ell=\hat\beta_{\ell}-\beta_{\ell}(\omega)$ denote the sampling error of the aggregate estimator around its target estimand, the aggregate estimator now satisfies the same decomposition as in the main text
\begin{align}
    \hat\beta_\ell = \tau_\ell + R(\ell; \omega) + u_{\ell}
\end{align}
with $R(\ell; \omega)  = \sum_g  w_g R_g(\ell; \omega)$ the aggregated approximation error.%
\footnote{Note that if using the natural estimator discussed above, the sampling error can be written as  
\begin{align}
    u_\ell = \sum_g \hat w_g u_{g\ell} + \sum_g(\hat w_g - w_g)(\tau_{g\ell}+R_g(\ell; \omega)),
\end{align}
with  $u_{g\ell} = \hat\beta_{g\ell} - \beta_{g\ell}$ being the sampling error of the relevant DiD estimator from design $g$}

\subsection{Restrictions imposed across designs}

Suppose a researcher is willing to use our main framework for each design separately. That is, the design specific approximation error \( R_g( \cdot ; \omega) \) and sampling errors $\bm{u}_{g\ell} = (u_{g,-\bunderline{L}},\dots,u_{g,-1},u_{g\ell})'$ satisfy Assumptions~\ref{ass:stationarity}--\ref{ass:consV} in all designs \(g=1,\dots, G\).  Now, the researcher would like to conduct inference on the aggregate ATT \(\tau_{\ell}\). To do so, we require joint conditions on the sampling errors and approximation errors across designs. We begin by asserting asymptotic normality of the aggregate sampling error, $\bm{u}_{\ell} = (u_{-\bunderline{L}},\dots,u_{-1},u_{\ell})'$, with a limiting variance for which a consistent estimator exists. This is a usual strengthening of marginal restrictions on the sampling error, since marginal convergence does not imply joint convergence. Similarly, we extend design-wise asymptotic independence of sampling and approximation errors to a joint independence restriction that involves all the approximation errors, \(\bm R(\cdot; \omega) = (R_1(\cdot; \omega),\dots, R_G(\cdot; \omega))'\).

\begin{customass}{\color{blue}{A.}\ref{ass:uasymp}}[Asymptotic normality and independence]\label{ass:uasymp2}
There exists a random vector $\tilde{\bm u}_\ell$ such that (i) $\bm{u}_\ell   = \tilde{\bm{u}}_\ell + o_p\big(n^{-1/2}\big)$, (ii)
$\sqrt{n}\tilde{\bm u}_\ell \xrightarrow{d} N\!\left(0, \Upsilon_\ell\right) \text{ as } n \rightarrow \infty \text{ with } \Upsilon_\ell > 0$,
and (iii) $\tilde{\bm{u}}_\ell$ is independent of the collection of approximation errors ${\{\bm{R}(s;\omega) \}}_{s=-\bunderline{L}}^{\bar{L}}$.
\end{customass}

\begin{customass}{\color{blue}{A.}\ref{ass:consV}}[Consistent sampling error variance estimator]\label{ass:consV2}
There exists a variance estimator $\hat{\Upsilon}_\ell$ such that $\hat{\Upsilon}_\ell \xrightarrow{p}\Upsilon_\ell$ as $n \rightarrow \infty$.
\end{customass}

Similarly, we extend the design-wise stationarity and independence restrictions from Assumptions~\ref{ass:stationarity} and~\ref{ass:independent} to hold jointly for all approximation errors.

\begin{customass}{\color{blue}{A.}\ref{ass:stationarity}}[Stationary increments across designs]\label{ass:stationarity_extended}
The distribution of $\bm R(\ell+h; \omega)-\bm R(\ell; \omega)$ depends only on $h$ for any $\ell\in[-\bunderline{L},\bar{L}]$ and any $h\in(0,\bar{L}-\ell]$. 
\end{customass}

\begin{customass}{\color{blue}{A.}\ref{ass:independent}}[Approximation error independence across designs]\label{ass:independent_extended}
Let ${\bm R}_{s}(\ell; \omega)=\bm R(\ell; \omega)-\bm R(s; \omega)$ be the vector of approximation errors if in design $g$ treatment had started in period $t_g+s$.
It holds that ${\{\bm R_{s}(\ell_k; \omega)\}}_{k=1}^K$ and $\bm R_{s}(\ell; \omega)$ are independent for any shift in event time $s \in [-\bunderline{L},\bar{L}]$, any finite collection of pre-treatment leads ${\left\{\ell_k\right\}}_{k=1}^K\in {[-\bunderline{L},s]}^K$, and any post-treatment lag of interest $\ell \in (s,\bar{L}]$.
\end{customass}

Assumption~\ref{ass:stationarity_extended} allows the variability of the approximation errors to differ arbitrarily across designs, e.g., \(\mathrm{Var}(\sqrt{n} R_g(1; \omega)) = S_{gg}\) where $S := \mathrm{Var}( \sqrt{n} \bm R(1;\omega))$ for some covariance matrix $S$. Moreover, it allows arbitrary dependence between approximation errors across designs; that is, \(\mathrm{Cov}(\sqrt{n} R_g(1; \omega),\sqrt{n} R_{g'}(1; \omega)) = S_{gg'}\) may be nonzero for the same lag. However, Assumption~\ref{ass:independent_extended} requires independence between non-overlapping increments, e.g., $R_g(\ell_1; \omega)- R_g(\ell_0; \omega)$ is independent of $R_{g'}(\ell_3; \omega)-R_{g'}(\ell_2; \omega)$ for any \(\ell_0<\ell_1\leq \ell_2<\ell_3\) and any two designs $g$ and $g'$.

The following lemma states the implications of these assumptions on the behavior of the aggregate approximation error $R(\cdot;\omega)$ and the aggregate sampling error $\bm u_\ell$. In particular, writing the aggregate approximation error as  $R(\cdot;\omega) = \bm w'\bm R(\cdot;\omega)$ for $\bm w = ( w_1,\dots,w_G)'$, the relevant nuisance parameter for Theorem~\ref{thm:limitexp} becomes the limit of $\mathrm{Var}(\sqrt{n}R(1;\omega)) = \bm  w'S\bm w $.

\begin{lemma}\label{lem:aggregate_assumptions}
    Suppose that (a) the approximation error and sampling error in each design $g \in \{1,\dots,G\}$ satisfy Assumptions~\ref{ass:stationarity}--\ref{ass:consV}, and (b) Assumptions~\ref{ass:stationarity_extended},~\ref{ass:independent_extended},~\ref{ass:uasymp2}, and~\ref{ass:consV2} are satisfied.
    Then $\{ R(\cdot; \omega), \bm{u}_\ell, \hat \Upsilon_\ell \}$ satisfies Assumptions~\ref{ass:stationarity}--\ref{ass:consV}.
\end{lemma} 

\begin{proof}[Proof of Lemma~\ref{lem:aggregate_assumptions}]
    $R(\cdot; \omega)=\bm w'\bm R(\cdot; \omega)$ is a linear combination of $\bm R(\cdot; \omega)$ where the weights do not depend on $\ell$. Therefore, stationary increments of $\bm R(\ell; \omega)$ (Assumption~\ref{ass:stationarity_extended}) imply stationary increments of $ R(\ell; \omega)$ (Assumption~\ref{ass:stationarity}). By Assumption~\ref{ass:independent_extended}, we have that ${\{\bm R_{s}(\ell_k; \omega)\}}_{k=1}^K$ and $\bm R_{s}(\ell; \omega)$ are independent. Hence, ${\{\bm w' \bm R_{s}(\ell_k; \omega)\}}_{k=1}^K$ and $\bm w'\bm R_{s}(\ell; \omega)$ are independent (Assumption~\ref{ass:independent}), since independence of random vectors implies independence of measurable, real-valued transformations such as linear combinations. $R(\cdot; \omega)$ satisfies Assumption~\ref{ass:approxpar} as $\abs{\E[R(\ell;\omega)]} \le \sum_g w_g \abs{\E[R_g(\ell;\omega)]} \leq \sup_g \abs{\E[R_g(\ell;\omega)]} = o(\ell)$, where we first use that $\sum_g w_g =1$ and $w_g \ge 0$ and the last equality uses that each of the finitely many $R_g(\ell;\omega)$ satisfies Assumption~\ref{ass:approxpar}. Similarly, continuity of each $R_g(\ell;\omega)$ (Assumption~\ref{ass:continuity}) and $w_g$ not depending on $\ell$ immediately implies continuity of $R(\ell;\omega)$. Assumptions~\ref{ass:uasymp2}~and~\ref{ass:consV2} imposes Assumptions~\ref{ass:uasymp}~and~\ref{ass:consV}. 
\end{proof}

\section{Additional simulations}\label{app: addsim}

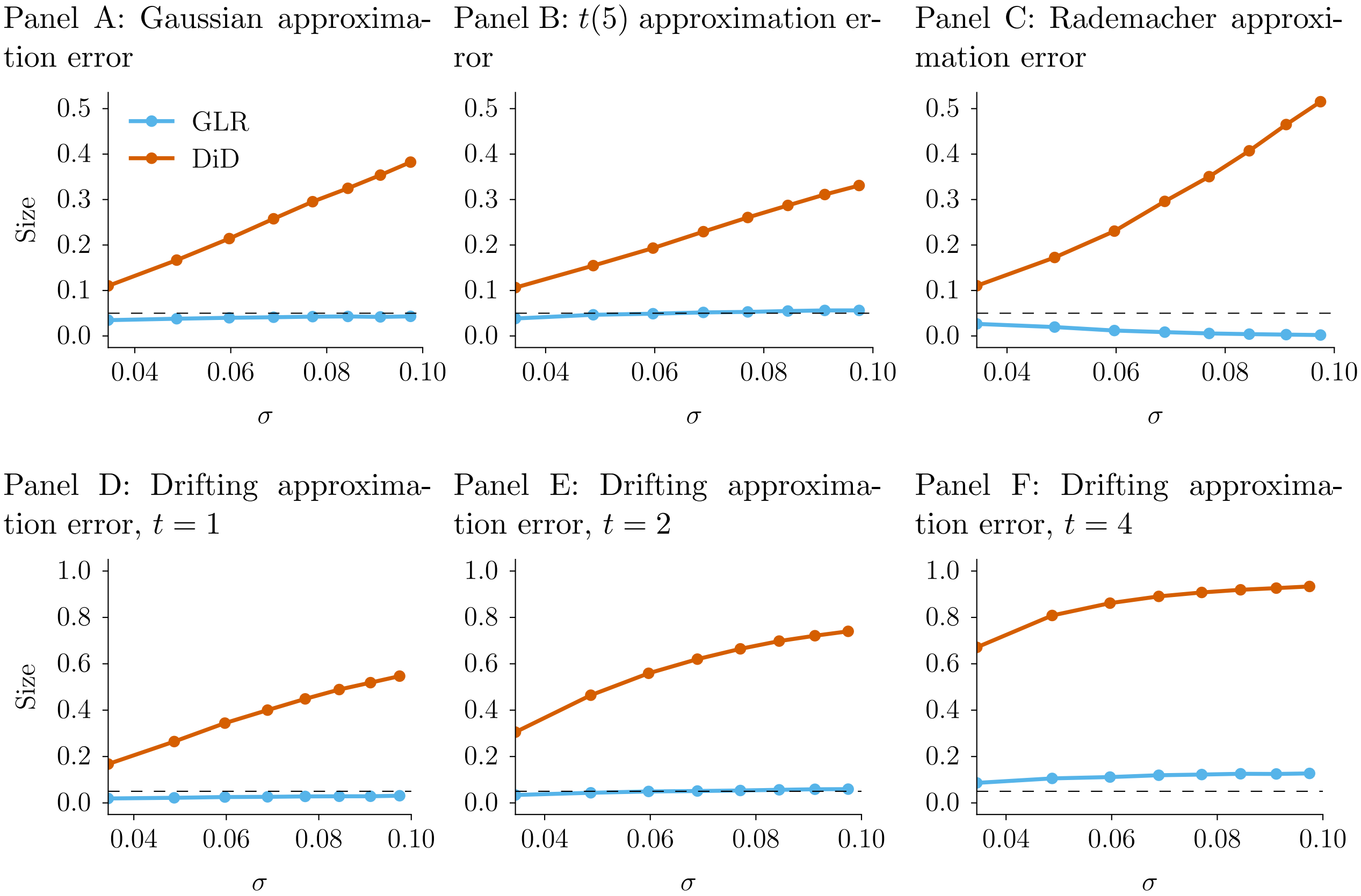
\begin{figure}[htbp]
      \centering
      \begin{subfigure}[t]{0.32\textwidth}
            \centering
            \caption{Gaussian approximation error}
            \vspace{-7pt}
            \begin{tikzpicture}[x=1pt,y=1pt]
\definecolor{fillColor}{RGB}{255,255,255}
\path[use as bounding box,fill=fillColor,fill opacity=0.00] (0,0) rectangle (158.99,129.00);
\begin{scope}
\path[clip] (  0.00,  0.00) rectangle (158.99,129.00);
\definecolor{drawColor}{RGB}{255,255,255}
\definecolor{fillColor}{RGB}{255,255,255}

\path[draw=drawColor,line width= 0.4pt,line join=round,line cap=round,fill=fillColor] (  0.00, -0.00) rectangle (158.99,129.00);
\end{scope}
\begin{scope}
\path[clip] ( 36.78, 33.63) rectangle (146.99,123.04);
\definecolor{fillColor}{RGB}{255,255,255}

\path[fill=fillColor] ( 36.78, 33.63) rectangle (146.99,123.04);
\definecolor{drawColor}{RGB}{86,180,233}

\path[draw=drawColor,line width= 1.4pt,line join=round] ( 36.78, 43.23) --
	( 60.79, 43.73) --
	( 79.21, 44.06) --
	( 94.74, 44.25) --
	(108.42, 44.46) --
	(120.78, 44.53) --
	(132.16, 44.37) --
	(142.74, 44.56);
\definecolor{drawColor}{RGB}{213,94,0}

\path[draw=drawColor,line width= 1.4pt,line join=round] ( 36.78, 55.25) --
	( 60.79, 64.28) --
	( 79.21, 71.83) --
	( 94.74, 78.77) --
	(108.42, 84.76) --
	(120.78, 89.45) --
	(132.16, 94.08) --
	(142.74, 98.63);
\definecolor{drawColor}{RGB}{86,180,233}
\definecolor{fillColor}{RGB}{86,180,233}

\path[draw=drawColor,line width= 0.3pt,line join=round,line cap=round,fill=fillColor] ( 36.78, 43.23) circle (  1.87);

\path[draw=drawColor,line width= 0.3pt,line join=round,line cap=round,fill=fillColor] ( 60.79, 43.73) circle (  1.87);

\path[draw=drawColor,line width= 0.3pt,line join=round,line cap=round,fill=fillColor] ( 79.21, 44.06) circle (  1.87);

\path[draw=drawColor,line width= 0.3pt,line join=round,line cap=round,fill=fillColor] ( 94.74, 44.25) circle (  1.87);

\path[draw=drawColor,line width= 0.3pt,line join=round,line cap=round,fill=fillColor] (108.42, 44.46) circle (  1.87);

\path[draw=drawColor,line width= 0.3pt,line join=round,line cap=round,fill=fillColor] (120.78, 44.53) circle (  1.87);

\path[draw=drawColor,line width= 0.3pt,line join=round,line cap=round,fill=fillColor] (132.16, 44.37) circle (  1.87);

\path[draw=drawColor,line width= 0.3pt,line join=round,line cap=round,fill=fillColor] (142.74, 44.56) circle (  1.87);
\definecolor{drawColor}{RGB}{213,94,0}
\definecolor{fillColor}{RGB}{213,94,0}

\path[draw=drawColor,line width= 0.3pt,line join=round,line cap=round,fill=fillColor] ( 36.78, 55.25) circle (  1.87);

\path[draw=drawColor,line width= 0.3pt,line join=round,line cap=round,fill=fillColor] ( 60.79, 64.28) circle (  1.87);

\path[draw=drawColor,line width= 0.3pt,line join=round,line cap=round,fill=fillColor] ( 79.21, 71.83) circle (  1.87);

\path[draw=drawColor,line width= 0.3pt,line join=round,line cap=round,fill=fillColor] ( 94.74, 78.77) circle (  1.87);

\path[draw=drawColor,line width= 0.3pt,line join=round,line cap=round,fill=fillColor] (108.42, 84.76) circle (  1.87);

\path[draw=drawColor,line width= 0.3pt,line join=round,line cap=round,fill=fillColor] (120.78, 89.45) circle (  1.87);

\path[draw=drawColor,line width= 0.3pt,line join=round,line cap=round,fill=fillColor] (132.16, 94.08) circle (  1.87);

\path[draw=drawColor,line width= 0.3pt,line join=round,line cap=round,fill=fillColor] (142.74, 98.63) circle (  1.87);
\definecolor{drawColor}{RGB}{0,0,0}

\path[draw=drawColor,line width= 0.4pt,dash pattern=on 4pt off 4pt ,line join=round] ( 36.78, 45.66) -- (146.99, 45.66);
\end{scope}
\begin{scope}
\path[clip] (  0.00,  0.00) rectangle (158.99,129.00);
\definecolor{drawColor}{RGB}{0,0,0}

\path[draw=drawColor,line width= 0.4pt,line join=round,line cap=rect] ( 36.78, 33.63) --
	( 36.78,123.04);
\end{scope}
\begin{scope}
\path[clip] (  0.00,  0.00) rectangle (158.99,129.00);
\definecolor{drawColor}{RGB}{0,0,0}

\node[text=drawColor,anchor=base east,inner sep=0pt, outer sep=0pt, scale=  0.80] at ( 30.78, 34.94) {0.0};

\node[text=drawColor,anchor=base east,inner sep=0pt, outer sep=0pt, scale=  0.80] at ( 30.78, 50.88) {0.1};

\node[text=drawColor,anchor=base east,inner sep=0pt, outer sep=0pt, scale=  0.80] at ( 30.78, 66.81) {0.2};

\node[text=drawColor,anchor=base east,inner sep=0pt, outer sep=0pt, scale=  0.80] at ( 30.78, 82.75) {0.3};

\node[text=drawColor,anchor=base east,inner sep=0pt, outer sep=0pt, scale=  0.80] at ( 30.78, 98.69) {0.4};

\node[text=drawColor,anchor=base east,inner sep=0pt, outer sep=0pt, scale=  0.80] at ( 30.78,114.63) {0.5};
\end{scope}
\begin{scope}
\path[clip] (  0.00,  0.00) rectangle (158.99,129.00);
\definecolor{drawColor}{RGB}{0,0,0}

\path[draw=drawColor,line width= 0.4pt,line join=round] ( 34.78, 37.69) --
	( 36.78, 37.69);

\path[draw=drawColor,line width= 0.4pt,line join=round] ( 34.78, 53.63) --
	( 36.78, 53.63);

\path[draw=drawColor,line width= 0.4pt,line join=round] ( 34.78, 69.57) --
	( 36.78, 69.57);

\path[draw=drawColor,line width= 0.4pt,line join=round] ( 34.78, 85.51) --
	( 36.78, 85.51);

\path[draw=drawColor,line width= 0.4pt,line join=round] ( 34.78,101.44) --
	( 36.78,101.44);

\path[draw=drawColor,line width= 0.4pt,line join=round] ( 34.78,117.38) --
	( 36.78,117.38);
\end{scope}
\begin{scope}
\path[clip] (  0.00,  0.00) rectangle (158.99,129.00);
\definecolor{drawColor}{RGB}{0,0,0}

\path[draw=drawColor,line width= 0.4pt,line join=round,line cap=rect] ( 36.78, 33.63) --
	(146.99, 33.63);
\end{scope}
\begin{scope}
\path[clip] (  0.00,  0.00) rectangle (158.99,129.00);
\definecolor{drawColor}{RGB}{0,0,0}

\path[draw=drawColor,line width= 0.4pt,line join=round] ( 46.10, 31.63) --
	( 46.10, 33.63);

\path[draw=drawColor,line width= 0.4pt,line join=round] ( 79.73, 31.63) --
	( 79.73, 33.63);

\path[draw=drawColor,line width= 0.4pt,line join=round] (113.36, 31.63) --
	(113.36, 33.63);

\path[draw=drawColor,line width= 0.4pt,line join=round] (146.99, 31.63) --
	(146.99, 33.63);
\end{scope}
\begin{scope}
\path[clip] (  0.00,  0.00) rectangle (158.99,129.00);
\definecolor{drawColor}{RGB}{0,0,0}

\node[text=drawColor,anchor=base,inner sep=0pt, outer sep=0pt, scale=  0.80] at ( 46.10, 22.12) {0.04};

\node[text=drawColor,anchor=base,inner sep=0pt, outer sep=0pt, scale=  0.80] at ( 79.73, 22.12) {0.06};

\node[text=drawColor,anchor=base,inner sep=0pt, outer sep=0pt, scale=  0.80] at (113.36, 22.12) {0.08};

\node[text=drawColor,anchor=base,inner sep=0pt, outer sep=0pt, scale=  0.80] at (146.99, 22.12) {0.10};
\end{scope}
\begin{scope}
\path[clip] (  0.00,  0.00) rectangle (158.99,129.00);
\definecolor{drawColor}{RGB}{0,0,0}

\node[text=drawColor,anchor=base,inner sep=0pt, outer sep=0pt, scale=  0.80] at ( 91.89,  7.06) {$\sigma$};
\end{scope}
\begin{scope}
\path[clip] (  0.00,  0.00) rectangle (158.99,129.00);
\definecolor{drawColor}{RGB}{0,0,0}

\node[text=drawColor,rotate= 90.00,anchor=base,inner sep=0pt, outer sep=0pt, scale=  0.80] at ( 11.01, 78.33) {Size};
\end{scope}
\begin{scope}
\definecolor{glrColor}{RGB}{86,180,233}
\definecolor{didColor}{RGB}{213,94,0}
\draw[glrColor,line width=1.4pt] (44,113) -- (60,113);
\path[draw=glrColor,fill=glrColor,line width=0.3pt] (52,113) circle (1.87);
\node[anchor=west,inner sep=0pt,outer sep=0pt,scale=0.80] at (66,113) {GLR};
\draw[didColor,line width=1.4pt] (44,100) -- (60,100);
\path[draw=didColor,fill=didColor,line width=0.3pt] (52,100) circle (1.87);
\node[anchor=west,inner sep=0pt,outer sep=0pt,scale=0.80] at (66,100) {DiD};
\end{scope}
\end{tikzpicture}
      \end{subfigure}
      \hfill
      \begin{subfigure}[t]{0.32\textwidth}
            \centering
            \caption{$t(5)$ approximation error}
            \vspace{-7pt}
            \begin{tikzpicture}[x=1pt,y=1pt]
\definecolor{fillColor}{RGB}{255,255,255}
\path[use as bounding box,fill=fillColor,fill opacity=0.00] (0,0) rectangle (158.99,129.00);
\begin{scope}
\path[clip] (  0.00,  0.00) rectangle (158.99,129.00);
\definecolor{drawColor}{RGB}{255,255,255}
\definecolor{fillColor}{RGB}{255,255,255}

\path[draw=drawColor,line width= 0.4pt,line join=round,line cap=round,fill=fillColor] (  0.00, -0.00) rectangle (158.99,129.00);
\end{scope}
\begin{scope}
\path[clip] ( 21.72, 33.63) rectangle (146.99,123.04);
\definecolor{fillColor}{RGB}{255,255,255}

\path[fill=fillColor] ( 21.72, 33.63) rectangle (146.99,123.04);
\definecolor{drawColor}{RGB}{86,180,233}

\path[draw=drawColor,line width= 1.4pt,line join=round] ( 21.72, 43.81) --
	( 49.00, 45.11) --
	( 69.94, 45.49) --
	( 87.59, 45.94) --
	(103.14, 46.12) --
	(117.20, 46.43) --
	(130.13, 46.64) --
	(142.16, 46.65);
\definecolor{drawColor}{RGB}{213,94,0}

\path[draw=drawColor,line width= 1.4pt,line join=round] ( 21.72, 54.64) --
	( 49.00, 62.35) --
	( 69.94, 68.49) --
	( 87.59, 74.25) --
	(103.14, 79.22) --
	(117.20, 83.45) --
	(130.13, 87.27) --
	(142.16, 90.43);
\definecolor{drawColor}{RGB}{86,180,233}
\definecolor{fillColor}{RGB}{86,180,233}

\path[draw=drawColor,line width= 0.3pt,line join=round,line cap=round,fill=fillColor] ( 21.72, 43.81) circle (  1.87);

\path[draw=drawColor,line width= 0.3pt,line join=round,line cap=round,fill=fillColor] ( 49.00, 45.11) circle (  1.87);

\path[draw=drawColor,line width= 0.3pt,line join=round,line cap=round,fill=fillColor] ( 69.94, 45.49) circle (  1.87);

\path[draw=drawColor,line width= 0.3pt,line join=round,line cap=round,fill=fillColor] ( 87.59, 45.94) circle (  1.87);

\path[draw=drawColor,line width= 0.3pt,line join=round,line cap=round,fill=fillColor] (103.14, 46.12) circle (  1.87);

\path[draw=drawColor,line width= 0.3pt,line join=round,line cap=round,fill=fillColor] (117.20, 46.43) circle (  1.87);

\path[draw=drawColor,line width= 0.3pt,line join=round,line cap=round,fill=fillColor] (130.13, 46.64) circle (  1.87);

\path[draw=drawColor,line width= 0.3pt,line join=round,line cap=round,fill=fillColor] (142.16, 46.65) circle (  1.87);
\definecolor{drawColor}{RGB}{213,94,0}
\definecolor{fillColor}{RGB}{213,94,0}

\path[draw=drawColor,line width= 0.3pt,line join=round,line cap=round,fill=fillColor] ( 21.72, 54.64) circle (  1.87);

\path[draw=drawColor,line width= 0.3pt,line join=round,line cap=round,fill=fillColor] ( 49.00, 62.35) circle (  1.87);

\path[draw=drawColor,line width= 0.3pt,line join=round,line cap=round,fill=fillColor] ( 69.94, 68.49) circle (  1.87);

\path[draw=drawColor,line width= 0.3pt,line join=round,line cap=round,fill=fillColor] ( 87.59, 74.25) circle (  1.87);

\path[draw=drawColor,line width= 0.3pt,line join=round,line cap=round,fill=fillColor] (103.14, 79.22) circle (  1.87);

\path[draw=drawColor,line width= 0.3pt,line join=round,line cap=round,fill=fillColor] (117.20, 83.45) circle (  1.87);

\path[draw=drawColor,line width= 0.3pt,line join=round,line cap=round,fill=fillColor] (130.13, 87.27) circle (  1.87);

\path[draw=drawColor,line width= 0.3pt,line join=round,line cap=round,fill=fillColor] (142.16, 90.43) circle (  1.87);
\definecolor{drawColor}{RGB}{0,0,0}

\path[draw=drawColor,line width= 0.4pt,dash pattern=on 4pt off 4pt ,line join=round] ( 21.72, 45.66) -- (146.99, 45.66);
\end{scope}
\begin{scope}
\path[clip] (  0.00,  0.00) rectangle (158.99,129.00);
\definecolor{drawColor}{RGB}{0,0,0}

\path[draw=drawColor,line width= 0.4pt,line join=round,line cap=rect] ( 21.72, 33.63) --
	( 21.72,123.04);
\end{scope}
\begin{scope}
\path[clip] (  0.00,  0.00) rectangle (158.99,129.00);
\definecolor{drawColor}{RGB}{0,0,0}

\node[text=drawColor,anchor=base east,inner sep=0pt, outer sep=0pt, scale=  0.80] at ( 15.72, 34.94) {0.0};

\node[text=drawColor,anchor=base east,inner sep=0pt, outer sep=0pt, scale=  0.80] at ( 15.72, 50.88) {0.1};

\node[text=drawColor,anchor=base east,inner sep=0pt, outer sep=0pt, scale=  0.80] at ( 15.72, 66.81) {0.2};

\node[text=drawColor,anchor=base east,inner sep=0pt, outer sep=0pt, scale=  0.80] at ( 15.72, 82.75) {0.3};

\node[text=drawColor,anchor=base east,inner sep=0pt, outer sep=0pt, scale=  0.80] at ( 15.72, 98.69) {0.4};

\node[text=drawColor,anchor=base east,inner sep=0pt, outer sep=0pt, scale=  0.80] at ( 15.72,114.63) {0.5};
\end{scope}
\begin{scope}
\path[clip] (  0.00,  0.00) rectangle (158.99,129.00);
\definecolor{drawColor}{RGB}{0,0,0}

\path[draw=drawColor,line width= 0.4pt,line join=round] ( 19.72, 37.69) --
	( 21.72, 37.69);

\path[draw=drawColor,line width= 0.4pt,line join=round] ( 19.72, 53.63) --
	( 21.72, 53.63);

\path[draw=drawColor,line width= 0.4pt,line join=round] ( 19.72, 69.57) --
	( 21.72, 69.57);

\path[draw=drawColor,line width= 0.4pt,line join=round] ( 19.72, 85.51) --
	( 21.72, 85.51);

\path[draw=drawColor,line width= 0.4pt,line join=round] ( 19.72,101.44) --
	( 21.72,101.44);

\path[draw=drawColor,line width= 0.4pt,line join=round] ( 19.72,117.38) --
	( 21.72,117.38);
\end{scope}
\begin{scope}
\path[clip] (  0.00,  0.00) rectangle (158.99,129.00);
\definecolor{drawColor}{RGB}{0,0,0}

\path[draw=drawColor,line width= 0.4pt,line join=round,line cap=rect] ( 21.72, 33.63) --
	(146.99, 33.63);
\end{scope}
\begin{scope}
\path[clip] (  0.00,  0.00) rectangle (158.99,129.00);
\definecolor{drawColor}{RGB}{0,0,0}

\path[draw=drawColor,line width= 0.4pt,line join=round] ( 32.31, 31.63) --
	( 32.31, 33.63);

\path[draw=drawColor,line width= 0.4pt,line join=round] ( 70.54, 31.63) --
	( 70.54, 33.63);

\path[draw=drawColor,line width= 0.4pt,line join=round] (108.76, 31.63) --
	(108.76, 33.63);

\path[draw=drawColor,line width= 0.4pt,line join=round] (146.99, 31.63) --
	(146.99, 33.63);
\end{scope}
\begin{scope}
\path[clip] (  0.00,  0.00) rectangle (158.99,129.00);
\definecolor{drawColor}{RGB}{0,0,0}

\node[text=drawColor,anchor=base,inner sep=0pt, outer sep=0pt, scale=  0.80] at ( 32.31, 22.12) {0.04};

\node[text=drawColor,anchor=base,inner sep=0pt, outer sep=0pt, scale=  0.80] at ( 70.54, 22.12) {0.06};

\node[text=drawColor,anchor=base,inner sep=0pt, outer sep=0pt, scale=  0.80] at (108.76, 22.12) {0.08};

\node[text=drawColor,anchor=base,inner sep=0pt, outer sep=0pt, scale=  0.80] at (146.99, 22.12) {0.10};
\end{scope}
\begin{scope}
\path[clip] (  0.00,  0.00) rectangle (158.99,129.00);
\definecolor{drawColor}{RGB}{0,0,0}

\node[text=drawColor,anchor=base,inner sep=0pt, outer sep=0pt, scale=  0.80] at ( 84.36,  7.06) {$\sigma$};
\end{scope}
\end{tikzpicture}
      \end{subfigure}
      \hfill \vspace{-7pt}  
      \begin{subfigure}[t]{0.32\textwidth}
            \centering
            \caption{Rademacher approximation error}
            \vspace{-7pt}
            \begin{tikzpicture}[x=1pt,y=1pt]
\definecolor{fillColor}{RGB}{255,255,255}
\path[use as bounding box,fill=fillColor,fill opacity=0.00] (0,0) rectangle (158.99,129.00);
\begin{scope}
\path[clip] (  0.00,  0.00) rectangle (158.99,129.00);
\definecolor{drawColor}{RGB}{255,255,255}
\definecolor{fillColor}{RGB}{255,255,255}

\path[draw=drawColor,line width= 0.4pt,line join=round,line cap=round,fill=fillColor] (  0.00, -0.00) rectangle (158.99,129.00);
\end{scope}
\begin{scope}
\path[clip] ( 21.72, 33.63) rectangle (146.99,123.04);
\definecolor{fillColor}{RGB}{255,255,255}

\path[fill=fillColor] ( 21.72, 33.63) rectangle (146.99,123.04);
\definecolor{drawColor}{RGB}{86,180,233}

\path[draw=drawColor,line width= 1.4pt,line join=round] ( 21.72, 41.92) --
	( 49.00, 40.81) --
	( 69.94, 39.59) --
	( 87.59, 39.03) --
	(103.14, 38.57) --
	(117.20, 38.33) --
	(130.13, 38.16) --
	(142.16, 38.01);
\definecolor{drawColor}{RGB}{213,94,0}

\path[draw=drawColor,line width= 1.4pt,line join=round] ( 21.72, 55.29) --
	( 49.00, 65.20) --
	( 69.94, 74.44) --
	( 87.59, 84.87) --
	(103.14, 93.54) --
	(117.20,102.60) --
	(130.13,111.80) --
	(142.16,119.81);
\definecolor{drawColor}{RGB}{86,180,233}
\definecolor{fillColor}{RGB}{86,180,233}

\path[draw=drawColor,line width= 0.3pt,line join=round,line cap=round,fill=fillColor] ( 21.72, 41.92) circle (  1.87);

\path[draw=drawColor,line width= 0.3pt,line join=round,line cap=round,fill=fillColor] ( 49.00, 40.81) circle (  1.87);

\path[draw=drawColor,line width= 0.3pt,line join=round,line cap=round,fill=fillColor] ( 69.94, 39.59) circle (  1.87);

\path[draw=drawColor,line width= 0.3pt,line join=round,line cap=round,fill=fillColor] ( 87.59, 39.03) circle (  1.87);

\path[draw=drawColor,line width= 0.3pt,line join=round,line cap=round,fill=fillColor] (103.14, 38.57) circle (  1.87);

\path[draw=drawColor,line width= 0.3pt,line join=round,line cap=round,fill=fillColor] (117.20, 38.33) circle (  1.87);

\path[draw=drawColor,line width= 0.3pt,line join=round,line cap=round,fill=fillColor] (130.13, 38.16) circle (  1.87);

\path[draw=drawColor,line width= 0.3pt,line join=round,line cap=round,fill=fillColor] (142.16, 38.01) circle (  1.87);
\definecolor{drawColor}{RGB}{213,94,0}
\definecolor{fillColor}{RGB}{213,94,0}

\path[draw=drawColor,line width= 0.3pt,line join=round,line cap=round,fill=fillColor] ( 21.72, 55.29) circle (  1.87);

\path[draw=drawColor,line width= 0.3pt,line join=round,line cap=round,fill=fillColor] ( 49.00, 65.20) circle (  1.87);

\path[draw=drawColor,line width= 0.3pt,line join=round,line cap=round,fill=fillColor] ( 69.94, 74.44) circle (  1.87);

\path[draw=drawColor,line width= 0.3pt,line join=round,line cap=round,fill=fillColor] ( 87.59, 84.87) circle (  1.87);

\path[draw=drawColor,line width= 0.3pt,line join=round,line cap=round,fill=fillColor] (103.14, 93.54) circle (  1.87);

\path[draw=drawColor,line width= 0.3pt,line join=round,line cap=round,fill=fillColor] (117.20,102.60) circle (  1.87);

\path[draw=drawColor,line width= 0.3pt,line join=round,line cap=round,fill=fillColor] (130.13,111.80) circle (  1.87);

\path[draw=drawColor,line width= 0.3pt,line join=round,line cap=round,fill=fillColor] (142.16,119.81) circle (  1.87);
\definecolor{drawColor}{RGB}{0,0,0}

\path[draw=drawColor,line width= 0.4pt,dash pattern=on 4pt off 4pt ,line join=round] ( 21.72, 45.66) -- (146.99, 45.66);
\end{scope}
\begin{scope}
\path[clip] (  0.00,  0.00) rectangle (158.99,129.00);
\definecolor{drawColor}{RGB}{0,0,0}

\path[draw=drawColor,line width= 0.4pt,line join=round,line cap=rect] ( 21.72, 33.63) --
	( 21.72,123.04);
\end{scope}
\begin{scope}
\path[clip] (  0.00,  0.00) rectangle (158.99,129.00);
\definecolor{drawColor}{RGB}{0,0,0}

\node[text=drawColor,anchor=base east,inner sep=0pt, outer sep=0pt, scale=  0.80] at ( 15.72, 34.94) {0.0};

\node[text=drawColor,anchor=base east,inner sep=0pt, outer sep=0pt, scale=  0.80] at ( 15.72, 50.88) {0.1};

\node[text=drawColor,anchor=base east,inner sep=0pt, outer sep=0pt, scale=  0.80] at ( 15.72, 66.81) {0.2};

\node[text=drawColor,anchor=base east,inner sep=0pt, outer sep=0pt, scale=  0.80] at ( 15.72, 82.75) {0.3};

\node[text=drawColor,anchor=base east,inner sep=0pt, outer sep=0pt, scale=  0.80] at ( 15.72, 98.69) {0.4};

\node[text=drawColor,anchor=base east,inner sep=0pt, outer sep=0pt, scale=  0.80] at ( 15.72,114.63) {0.5};
\end{scope}
\begin{scope}
\path[clip] (  0.00,  0.00) rectangle (158.99,129.00);
\definecolor{drawColor}{RGB}{0,0,0}

\path[draw=drawColor,line width= 0.4pt,line join=round] ( 19.72, 37.69) --
	( 21.72, 37.69);

\path[draw=drawColor,line width= 0.4pt,line join=round] ( 19.72, 53.63) --
	( 21.72, 53.63);

\path[draw=drawColor,line width= 0.4pt,line join=round] ( 19.72, 69.57) --
	( 21.72, 69.57);

\path[draw=drawColor,line width= 0.4pt,line join=round] ( 19.72, 85.51) --
	( 21.72, 85.51);

\path[draw=drawColor,line width= 0.4pt,line join=round] ( 19.72,101.44) --
	( 21.72,101.44);

\path[draw=drawColor,line width= 0.4pt,line join=round] ( 19.72,117.38) --
	( 21.72,117.38);
\end{scope}
\begin{scope}
\path[clip] (  0.00,  0.00) rectangle (158.99,129.00);
\definecolor{drawColor}{RGB}{0,0,0}

\path[draw=drawColor,line width= 0.4pt,line join=round,line cap=rect] ( 21.72, 33.63) --
	(146.99, 33.63);
\end{scope}
\begin{scope}
\path[clip] (  0.00,  0.00) rectangle (158.99,129.00);
\definecolor{drawColor}{RGB}{0,0,0}

\path[draw=drawColor,line width= 0.4pt,line join=round] ( 32.31, 31.63) --
	( 32.31, 33.63);

\path[draw=drawColor,line width= 0.4pt,line join=round] ( 70.54, 31.63) --
	( 70.54, 33.63);

\path[draw=drawColor,line width= 0.4pt,line join=round] (108.76, 31.63) --
	(108.76, 33.63);

\path[draw=drawColor,line width= 0.4pt,line join=round] (146.99, 31.63) --
	(146.99, 33.63);
\end{scope}
\begin{scope}
\path[clip] (  0.00,  0.00) rectangle (158.99,129.00);
\definecolor{drawColor}{RGB}{0,0,0}

\node[text=drawColor,anchor=base,inner sep=0pt, outer sep=0pt, scale=  0.80] at ( 32.31, 22.12) {0.04};

\node[text=drawColor,anchor=base,inner sep=0pt, outer sep=0pt, scale=  0.80] at ( 70.54, 22.12) {0.06};

\node[text=drawColor,anchor=base,inner sep=0pt, outer sep=0pt, scale=  0.80] at (108.76, 22.12) {0.08};

\node[text=drawColor,anchor=base,inner sep=0pt, outer sep=0pt, scale=  0.80] at (146.99, 22.12) {0.10};
\end{scope}
\begin{scope}
\path[clip] (  0.00,  0.00) rectangle (158.99,129.00);
\definecolor{drawColor}{RGB}{0,0,0}

\node[text=drawColor,anchor=base,inner sep=0pt, outer sep=0pt, scale=  0.80] at ( 84.36,  7.06) {$\sigma$};
\end{scope}
\end{tikzpicture}
      \end{subfigure}
      \hfill
      \begin{subfigure}[t]{0.32\textwidth}
            \centering
            \caption{Drifting approximation error, $t=1$}
            \vspace{-7pt}
            \begin{tikzpicture}[x=1pt,y=1pt]
\definecolor{fillColor}{RGB}{255,255,255}
\path[use as bounding box,fill=fillColor,fill opacity=0.00] (0,0) rectangle (158.99,129.00);
\begin{scope}
\path[clip] (  0.00,  0.00) rectangle (158.99,129.00);
\definecolor{drawColor}{RGB}{255,255,255}
\definecolor{fillColor}{RGB}{255,255,255}

\path[draw=drawColor,line width= 0.4pt,line join=round,line cap=round,fill=fillColor] ( -0.00, -0.00) rectangle (158.99,129.00);
\end{scope}
\begin{scope}
\path[clip] ( 36.78, 33.63) rectangle (142.99,123.04);
\definecolor{fillColor}{RGB}{255,255,255}

\path[fill=fillColor] ( 36.78, 33.63) rectangle (142.99,123.04);
\definecolor{drawColor}{RGB}{86,180,233}

\path[draw=drawColor,line width= 1.4pt,line join=round] ( 36.78, 39.25) --
	( 59.92, 39.48) --
	( 77.67, 39.75) --
	( 92.63, 39.82) --
	(105.82, 39.97) --
	(117.74, 40.01) --
	(128.70, 40.02) --
	(138.90, 40.21);
\definecolor{drawColor}{RGB}{213,94,0}

\path[draw=drawColor,line width= 1.4pt,line join=round] ( 36.78, 51.32) --
	( 59.92, 59.20) --
	( 77.67, 65.66) --
	( 92.63, 70.22) --
	(105.82, 74.16) --
	(117.74, 77.43) --
	(128.70, 79.85) --
	(138.90, 82.14);
\definecolor{drawColor}{RGB}{86,180,233}
\definecolor{fillColor}{RGB}{86,180,233}

\path[draw=drawColor,line width= 0.3pt,line join=round,line cap=round,fill=fillColor] ( 36.78, 39.25) circle (  1.87);

\path[draw=drawColor,line width= 0.3pt,line join=round,line cap=round,fill=fillColor] ( 59.92, 39.48) circle (  1.87);

\path[draw=drawColor,line width= 0.3pt,line join=round,line cap=round,fill=fillColor] ( 77.67, 39.75) circle (  1.87);

\path[draw=drawColor,line width= 0.3pt,line join=round,line cap=round,fill=fillColor] ( 92.63, 39.82) circle (  1.87);

\path[draw=drawColor,line width= 0.3pt,line join=round,line cap=round,fill=fillColor] (105.82, 39.97) circle (  1.87);

\path[draw=drawColor,line width= 0.3pt,line join=round,line cap=round,fill=fillColor] (117.74, 40.01) circle (  1.87);

\path[draw=drawColor,line width= 0.3pt,line join=round,line cap=round,fill=fillColor] (128.70, 40.02) circle (  1.87);

\path[draw=drawColor,line width= 0.3pt,line join=round,line cap=round,fill=fillColor] (138.90, 40.21) circle (  1.87);
\definecolor{drawColor}{RGB}{213,94,0}
\definecolor{fillColor}{RGB}{213,94,0}

\path[draw=drawColor,line width= 0.3pt,line join=round,line cap=round,fill=fillColor] ( 36.78, 51.32) circle (  1.87);

\path[draw=drawColor,line width= 0.3pt,line join=round,line cap=round,fill=fillColor] ( 59.92, 59.20) circle (  1.87);

\path[draw=drawColor,line width= 0.3pt,line join=round,line cap=round,fill=fillColor] ( 77.67, 65.66) circle (  1.87);

\path[draw=drawColor,line width= 0.3pt,line join=round,line cap=round,fill=fillColor] ( 92.63, 70.22) circle (  1.87);

\path[draw=drawColor,line width= 0.3pt,line join=round,line cap=round,fill=fillColor] (105.82, 74.16) circle (  1.87);

\path[draw=drawColor,line width= 0.3pt,line join=round,line cap=round,fill=fillColor] (117.74, 77.43) circle (  1.87);

\path[draw=drawColor,line width= 0.3pt,line join=round,line cap=round,fill=fillColor] (128.70, 79.85) circle (  1.87);

\path[draw=drawColor,line width= 0.3pt,line join=round,line cap=round,fill=fillColor] (138.90, 82.14) circle (  1.87);
\definecolor{drawColor}{RGB}{0,0,0}

\path[draw=drawColor,line width= 0.4pt,dash pattern=on 4pt off 4pt ,line join=round] ( 36.78, 41.76) -- (142.99, 41.76);
\end{scope}
\begin{scope}
\path[clip] (  0.00,  0.00) rectangle (158.99,129.00);
\definecolor{drawColor}{RGB}{0,0,0}

\path[draw=drawColor,line width= 0.4pt,line join=round,line cap=rect] ( 36.78, 33.63) --
	( 36.78,123.04);
\end{scope}
\begin{scope}
\path[clip] (  0.00,  0.00) rectangle (158.99,129.00);
\definecolor{drawColor}{RGB}{0,0,0}

\node[text=drawColor,anchor=base east,inner sep=0pt, outer sep=0pt, scale=  0.80] at ( 30.78, 34.94) {0.0};

\node[text=drawColor,anchor=base east,inner sep=0pt, outer sep=0pt, scale=  0.80] at ( 30.78, 51.20) {0.2};

\node[text=drawColor,anchor=base east,inner sep=0pt, outer sep=0pt, scale=  0.80] at ( 30.78, 67.45) {0.4};

\node[text=drawColor,anchor=base east,inner sep=0pt, outer sep=0pt, scale=  0.80] at ( 30.78, 83.71) {0.6};

\node[text=drawColor,anchor=base east,inner sep=0pt, outer sep=0pt, scale=  0.80] at ( 30.78, 99.96) {0.8};

\node[text=drawColor,anchor=base east,inner sep=0pt, outer sep=0pt, scale=  0.80] at ( 30.78,116.22) {1.0};
\end{scope}
\begin{scope}
\path[clip] (  0.00,  0.00) rectangle (158.99,129.00);
\definecolor{drawColor}{RGB}{0,0,0}

\path[draw=drawColor,line width= 0.4pt,line join=round] ( 34.78, 37.69) --
	( 36.78, 37.69);

\path[draw=drawColor,line width= 0.4pt,line join=round] ( 34.78, 53.95) --
	( 36.78, 53.95);

\path[draw=drawColor,line width= 0.4pt,line join=round] ( 34.78, 70.21) --
	( 36.78, 70.21);

\path[draw=drawColor,line width= 0.4pt,line join=round] ( 34.78, 86.46) --
	( 36.78, 86.46);

\path[draw=drawColor,line width= 0.4pt,line join=round] ( 34.78,102.72) --
	( 36.78,102.72);

\path[draw=drawColor,line width= 0.4pt,line join=round] ( 34.78,118.98) --
	( 36.78,118.98);
\end{scope}
\begin{scope}
\path[clip] (  0.00,  0.00) rectangle (158.99,129.00);
\definecolor{drawColor}{RGB}{0,0,0}

\path[draw=drawColor,line width= 0.4pt,line join=round,line cap=rect] ( 36.78, 33.63) --
	(142.99, 33.63);
\end{scope}
\begin{scope}
\path[clip] (  0.00,  0.00) rectangle (158.99,129.00);
\definecolor{drawColor}{RGB}{0,0,0}

\path[draw=drawColor,line width= 0.4pt,line join=round] ( 45.76, 31.63) --
	( 45.76, 33.63);

\path[draw=drawColor,line width= 0.4pt,line join=round] ( 78.17, 31.63) --
	( 78.17, 33.63);

\path[draw=drawColor,line width= 0.4pt,line join=round] (110.58, 31.63) --
	(110.58, 33.63);

\path[draw=drawColor,line width= 0.4pt,line join=round] (142.99, 31.63) --
	(142.99, 33.63);
\end{scope}
\begin{scope}
\path[clip] (  0.00,  0.00) rectangle (158.99,129.00);
\definecolor{drawColor}{RGB}{0,0,0}

\node[text=drawColor,anchor=base,inner sep=0pt, outer sep=0pt, scale=  0.80] at ( 45.76, 22.12) {0.04};

\node[text=drawColor,anchor=base,inner sep=0pt, outer sep=0pt, scale=  0.80] at ( 78.17, 22.12) {0.06};

\node[text=drawColor,anchor=base,inner sep=0pt, outer sep=0pt, scale=  0.80] at (110.58, 22.12) {0.08};

\node[text=drawColor,anchor=base,inner sep=0pt, outer sep=0pt, scale=  0.80] at (142.99, 22.12) {0.10};
\end{scope}
\begin{scope}
\path[clip] (  0.00,  0.00) rectangle (158.99,129.00);
\definecolor{drawColor}{RGB}{0,0,0}

\node[text=drawColor,anchor=base,inner sep=0pt, outer sep=0pt, scale=  0.80] at ( 89.89,  7.06) {$\sigma$};
\end{scope}
\begin{scope}
\path[clip] (  0.00,  0.00) rectangle (158.99,129.00);
\definecolor{drawColor}{RGB}{0,0,0}

\node[text=drawColor,rotate= 90.00,anchor=base,inner sep=0pt, outer sep=0pt, scale=  0.80] at ( 11.01, 78.33) {Size};
\end{scope}
\end{tikzpicture}
      \end{subfigure}
      \hfill
      \begin{subfigure}[t]{0.32\textwidth}
            \centering
            \caption{Drifting approximation error, $t=2$}
            \vspace{-7pt}
            \begin{tikzpicture}[x=1pt,y=1pt]
\definecolor{fillColor}{RGB}{255,255,255}
\path[use as bounding box,fill=fillColor,fill opacity=0.00] (0,0) rectangle (158.99,129.00);
\begin{scope}
\path[clip] (  0.00,  0.00) rectangle (158.99,129.00);
\definecolor{drawColor}{RGB}{255,255,255}
\definecolor{fillColor}{RGB}{255,255,255}

\path[draw=drawColor,line width= 0.4pt,line join=round,line cap=round,fill=fillColor] (  0.00, -0.00) rectangle (158.99,129.00);
\end{scope}
\begin{scope}
\path[clip] ( 21.72, 33.63) rectangle (142.99,123.04);
\definecolor{fillColor}{RGB}{255,255,255}

\path[fill=fillColor] ( 21.72, 33.63) rectangle (142.99,123.04);
\definecolor{drawColor}{RGB}{86,180,233}

\path[draw=drawColor,line width= 1.4pt,line join=round] ( 21.72, 40.46) --
	( 48.13, 41.24) --
	( 68.40, 41.71) --
	( 85.49, 41.86) --
	(100.54, 42.04) --
	(114.15, 42.28) --
	(126.67, 42.47) --
	(138.32, 42.52);
\definecolor{drawColor}{RGB}{213,94,0}

\path[draw=drawColor,line width= 1.4pt,line join=round] ( 21.72, 62.50) --
	( 48.13, 75.45) --
	( 68.40, 83.13) --
	( 85.49, 88.09) --
	(100.54, 91.70) --
	(114.15, 94.42) --
	(126.67, 96.30) --
	(138.32, 97.84);
\definecolor{drawColor}{RGB}{86,180,233}
\definecolor{fillColor}{RGB}{86,180,233}

\path[draw=drawColor,line width= 0.3pt,line join=round,line cap=round,fill=fillColor] ( 21.72, 40.46) circle (  1.87);

\path[draw=drawColor,line width= 0.3pt,line join=round,line cap=round,fill=fillColor] ( 48.13, 41.24) circle (  1.87);

\path[draw=drawColor,line width= 0.3pt,line join=round,line cap=round,fill=fillColor] ( 68.40, 41.71) circle (  1.87);

\path[draw=drawColor,line width= 0.3pt,line join=round,line cap=round,fill=fillColor] ( 85.49, 41.86) circle (  1.87);

\path[draw=drawColor,line width= 0.3pt,line join=round,line cap=round,fill=fillColor] (100.54, 42.04) circle (  1.87);

\path[draw=drawColor,line width= 0.3pt,line join=round,line cap=round,fill=fillColor] (114.15, 42.28) circle (  1.87);

\path[draw=drawColor,line width= 0.3pt,line join=round,line cap=round,fill=fillColor] (126.67, 42.47) circle (  1.87);

\path[draw=drawColor,line width= 0.3pt,line join=round,line cap=round,fill=fillColor] (138.32, 42.52) circle (  1.87);
\definecolor{drawColor}{RGB}{213,94,0}
\definecolor{fillColor}{RGB}{213,94,0}

\path[draw=drawColor,line width= 0.3pt,line join=round,line cap=round,fill=fillColor] ( 21.72, 62.50) circle (  1.87);

\path[draw=drawColor,line width= 0.3pt,line join=round,line cap=round,fill=fillColor] ( 48.13, 75.45) circle (  1.87);

\path[draw=drawColor,line width= 0.3pt,line join=round,line cap=round,fill=fillColor] ( 68.40, 83.13) circle (  1.87);

\path[draw=drawColor,line width= 0.3pt,line join=round,line cap=round,fill=fillColor] ( 85.49, 88.09) circle (  1.87);

\path[draw=drawColor,line width= 0.3pt,line join=round,line cap=round,fill=fillColor] (100.54, 91.70) circle (  1.87);

\path[draw=drawColor,line width= 0.3pt,line join=round,line cap=round,fill=fillColor] (114.15, 94.42) circle (  1.87);

\path[draw=drawColor,line width= 0.3pt,line join=round,line cap=round,fill=fillColor] (126.67, 96.30) circle (  1.87);

\path[draw=drawColor,line width= 0.3pt,line join=round,line cap=round,fill=fillColor] (138.32, 97.84) circle (  1.87);
\definecolor{drawColor}{RGB}{0,0,0}

\path[draw=drawColor,line width= 0.4pt,dash pattern=on 4pt off 4pt ,line join=round] ( 21.72, 41.76) -- (142.99, 41.76);
\end{scope}
\begin{scope}
\path[clip] (  0.00,  0.00) rectangle (158.99,129.00);
\definecolor{drawColor}{RGB}{0,0,0}

\path[draw=drawColor,line width= 0.4pt,line join=round,line cap=rect] ( 21.72, 33.63) --
	( 21.72,123.04);
\end{scope}
\begin{scope}
\path[clip] (  0.00,  0.00) rectangle (158.99,129.00);
\definecolor{drawColor}{RGB}{0,0,0}

\node[text=drawColor,anchor=base east,inner sep=0pt, outer sep=0pt, scale=  0.80] at ( 15.72, 34.94) {0.0};

\node[text=drawColor,anchor=base east,inner sep=0pt, outer sep=0pt, scale=  0.80] at ( 15.72, 51.20) {0.2};

\node[text=drawColor,anchor=base east,inner sep=0pt, outer sep=0pt, scale=  0.80] at ( 15.72, 67.45) {0.4};

\node[text=drawColor,anchor=base east,inner sep=0pt, outer sep=0pt, scale=  0.80] at ( 15.72, 83.71) {0.6};

\node[text=drawColor,anchor=base east,inner sep=0pt, outer sep=0pt, scale=  0.80] at ( 15.72, 99.96) {0.8};

\node[text=drawColor,anchor=base east,inner sep=0pt, outer sep=0pt, scale=  0.80] at ( 15.72,116.22) {1.0};
\end{scope}
\begin{scope}
\path[clip] (  0.00,  0.00) rectangle (158.99,129.00);
\definecolor{drawColor}{RGB}{0,0,0}

\path[draw=drawColor,line width= 0.4pt,line join=round] ( 19.72, 37.69) --
	( 21.72, 37.69);

\path[draw=drawColor,line width= 0.4pt,line join=round] ( 19.72, 53.95) --
	( 21.72, 53.95);

\path[draw=drawColor,line width= 0.4pt,line join=round] ( 19.72, 70.21) --
	( 21.72, 70.21);

\path[draw=drawColor,line width= 0.4pt,line join=round] ( 19.72, 86.46) --
	( 21.72, 86.46);

\path[draw=drawColor,line width= 0.4pt,line join=round] ( 19.72,102.72) --
	( 21.72,102.72);

\path[draw=drawColor,line width= 0.4pt,line join=round] ( 19.72,118.98) --
	( 21.72,118.98);
\end{scope}
\begin{scope}
\path[clip] (  0.00,  0.00) rectangle (158.99,129.00);
\definecolor{drawColor}{RGB}{0,0,0}

\path[draw=drawColor,line width= 0.4pt,line join=round,line cap=rect] ( 21.72, 33.63) --
	(142.99, 33.63);
\end{scope}
\begin{scope}
\path[clip] (  0.00,  0.00) rectangle (158.99,129.00);
\definecolor{drawColor}{RGB}{0,0,0}

\path[draw=drawColor,line width= 0.4pt,line join=round] ( 31.97, 31.63) --
	( 31.97, 33.63);

\path[draw=drawColor,line width= 0.4pt,line join=round] ( 68.98, 31.63) --
	( 68.98, 33.63);

\path[draw=drawColor,line width= 0.4pt,line join=round] (105.99, 31.63) --
	(105.99, 33.63);

\path[draw=drawColor,line width= 0.4pt,line join=round] (142.99, 31.63) --
	(142.99, 33.63);
\end{scope}
\begin{scope}
\path[clip] (  0.00,  0.00) rectangle (158.99,129.00);
\definecolor{drawColor}{RGB}{0,0,0}

\node[text=drawColor,anchor=base,inner sep=0pt, outer sep=0pt, scale=  0.80] at ( 31.97, 22.12) {0.04};

\node[text=drawColor,anchor=base,inner sep=0pt, outer sep=0pt, scale=  0.80] at ( 68.98, 22.12) {0.06};

\node[text=drawColor,anchor=base,inner sep=0pt, outer sep=0pt, scale=  0.80] at (105.99, 22.12) {0.08};

\node[text=drawColor,anchor=base,inner sep=0pt, outer sep=0pt, scale=  0.80] at (142.99, 22.12) {0.10};
\end{scope}
\begin{scope}
\path[clip] (  0.00,  0.00) rectangle (158.99,129.00);
\definecolor{drawColor}{RGB}{0,0,0}

\node[text=drawColor,anchor=base,inner sep=0pt, outer sep=0pt, scale=  0.80] at ( 82.36,  7.06) {$\sigma$};
\end{scope}
\end{tikzpicture}
      \end{subfigure}
      \hfill \vspace{-20pt}  
      \begin{subfigure}[t]{0.32\textwidth}
            \centering
            \caption{Drifting approximation error, $t=4$}
            \vspace{-7pt}
            \begin{tikzpicture}[x=1pt,y=1pt]
\definecolor{fillColor}{RGB}{255,255,255}
\path[use as bounding box,fill=fillColor,fill opacity=0.00] (0,0) rectangle (158.99,129.00);
\begin{scope}
\path[clip] (  0.00,  0.00) rectangle (158.99,129.00);
\definecolor{drawColor}{RGB}{255,255,255}
\definecolor{fillColor}{RGB}{255,255,255}

\path[draw=drawColor,line width= 0.4pt,line join=round,line cap=round,fill=fillColor] (  0.00, -0.00) rectangle (158.99,129.00);
\end{scope}
\begin{scope}
\path[clip] ( 21.72, 33.63) rectangle (142.99,123.04);
\definecolor{fillColor}{RGB}{255,255,255}

\path[fill=fillColor] ( 21.72, 33.63) rectangle (142.99,123.04);
\definecolor{drawColor}{RGB}{86,180,233}

\path[draw=drawColor,line width= 1.4pt,line join=round] ( 21.72, 44.71) --
	( 48.13, 46.28) --
	( 68.40, 46.75) --
	( 85.49, 47.39) --
	(100.54, 47.63) --
	(114.15, 47.90) --
	(126.67, 47.84) --
	(138.32, 48.03);
\definecolor{drawColor}{RGB}{213,94,0}

\path[draw=drawColor,line width= 1.4pt,line join=round] ( 21.72, 92.23) --
	( 48.13,103.40) --
	( 68.40,107.72) --
	( 85.49,110.09) --
	(100.54,111.47) --
	(114.15,112.40) --
	(126.67,112.99) --
	(138.32,113.57);
\definecolor{drawColor}{RGB}{86,180,233}
\definecolor{fillColor}{RGB}{86,180,233}

\path[draw=drawColor,line width= 0.3pt,line join=round,line cap=round,fill=fillColor] ( 21.72, 44.71) circle (  1.87);

\path[draw=drawColor,line width= 0.3pt,line join=round,line cap=round,fill=fillColor] ( 48.13, 46.28) circle (  1.87);

\path[draw=drawColor,line width= 0.3pt,line join=round,line cap=round,fill=fillColor] ( 68.40, 46.75) circle (  1.87);

\path[draw=drawColor,line width= 0.3pt,line join=round,line cap=round,fill=fillColor] ( 85.49, 47.39) circle (  1.87);

\path[draw=drawColor,line width= 0.3pt,line join=round,line cap=round,fill=fillColor] (100.54, 47.63) circle (  1.87);

\path[draw=drawColor,line width= 0.3pt,line join=round,line cap=round,fill=fillColor] (114.15, 47.90) circle (  1.87);

\path[draw=drawColor,line width= 0.3pt,line join=round,line cap=round,fill=fillColor] (126.67, 47.84) circle (  1.87);

\path[draw=drawColor,line width= 0.3pt,line join=round,line cap=round,fill=fillColor] (138.32, 48.03) circle (  1.87);
\definecolor{drawColor}{RGB}{213,94,0}
\definecolor{fillColor}{RGB}{213,94,0}

\path[draw=drawColor,line width= 0.3pt,line join=round,line cap=round,fill=fillColor] ( 21.72, 92.23) circle (  1.87);

\path[draw=drawColor,line width= 0.3pt,line join=round,line cap=round,fill=fillColor] ( 48.13,103.40) circle (  1.87);

\path[draw=drawColor,line width= 0.3pt,line join=round,line cap=round,fill=fillColor] ( 68.40,107.72) circle (  1.87);

\path[draw=drawColor,line width= 0.3pt,line join=round,line cap=round,fill=fillColor] ( 85.49,110.09) circle (  1.87);

\path[draw=drawColor,line width= 0.3pt,line join=round,line cap=round,fill=fillColor] (100.54,111.47) circle (  1.87);

\path[draw=drawColor,line width= 0.3pt,line join=round,line cap=round,fill=fillColor] (114.15,112.40) circle (  1.87);

\path[draw=drawColor,line width= 0.3pt,line join=round,line cap=round,fill=fillColor] (126.67,112.99) circle (  1.87);

\path[draw=drawColor,line width= 0.3pt,line join=round,line cap=round,fill=fillColor] (138.32,113.57) circle (  1.87);
\definecolor{drawColor}{RGB}{0,0,0}

\path[draw=drawColor,line width= 0.4pt,dash pattern=on 4pt off 4pt ,line join=round] ( 21.72, 41.76) -- (142.99, 41.76);
\end{scope}
\begin{scope}
\path[clip] (  0.00,  0.00) rectangle (158.99,129.00);
\definecolor{drawColor}{RGB}{0,0,0}

\path[draw=drawColor,line width= 0.4pt,line join=round,line cap=rect] ( 21.72, 33.63) --
	( 21.72,123.04);
\end{scope}
\begin{scope}
\path[clip] (  0.00,  0.00) rectangle (158.99,129.00);
\definecolor{drawColor}{RGB}{0,0,0}

\node[text=drawColor,anchor=base east,inner sep=0pt, outer sep=0pt, scale=  0.80] at ( 15.72, 34.94) {0.0};

\node[text=drawColor,anchor=base east,inner sep=0pt, outer sep=0pt, scale=  0.80] at ( 15.72, 51.20) {0.2};

\node[text=drawColor,anchor=base east,inner sep=0pt, outer sep=0pt, scale=  0.80] at ( 15.72, 67.45) {0.4};

\node[text=drawColor,anchor=base east,inner sep=0pt, outer sep=0pt, scale=  0.80] at ( 15.72, 83.71) {0.6};

\node[text=drawColor,anchor=base east,inner sep=0pt, outer sep=0pt, scale=  0.80] at ( 15.72, 99.96) {0.8};

\node[text=drawColor,anchor=base east,inner sep=0pt, outer sep=0pt, scale=  0.80] at ( 15.72,116.22) {1.0};
\end{scope}
\begin{scope}
\path[clip] (  0.00,  0.00) rectangle (158.99,129.00);
\definecolor{drawColor}{RGB}{0,0,0}

\path[draw=drawColor,line width= 0.4pt,line join=round] ( 19.72, 37.69) --
	( 21.72, 37.69);

\path[draw=drawColor,line width= 0.4pt,line join=round] ( 19.72, 53.95) --
	( 21.72, 53.95);

\path[draw=drawColor,line width= 0.4pt,line join=round] ( 19.72, 70.21) --
	( 21.72, 70.21);

\path[draw=drawColor,line width= 0.4pt,line join=round] ( 19.72, 86.46) --
	( 21.72, 86.46);

\path[draw=drawColor,line width= 0.4pt,line join=round] ( 19.72,102.72) --
	( 21.72,102.72);

\path[draw=drawColor,line width= 0.4pt,line join=round] ( 19.72,118.98) --
	( 21.72,118.98);
\end{scope}
\begin{scope}
\path[clip] (  0.00,  0.00) rectangle (158.99,129.00);
\definecolor{drawColor}{RGB}{0,0,0}

\path[draw=drawColor,line width= 0.4pt,line join=round,line cap=rect] ( 21.72, 33.63) --
	(142.99, 33.63);
\end{scope}
\begin{scope}
\path[clip] (  0.00,  0.00) rectangle (158.99,129.00);
\definecolor{drawColor}{RGB}{0,0,0}

\path[draw=drawColor,line width= 0.4pt,line join=round] ( 31.97, 31.63) --
	( 31.97, 33.63);

\path[draw=drawColor,line width= 0.4pt,line join=round] ( 68.98, 31.63) --
	( 68.98, 33.63);

\path[draw=drawColor,line width= 0.4pt,line join=round] (105.99, 31.63) --
	(105.99, 33.63);

\path[draw=drawColor,line width= 0.4pt,line join=round] (142.99, 31.63) --
	(142.99, 33.63);
\end{scope}
\begin{scope}
\path[clip] (  0.00,  0.00) rectangle (158.99,129.00);
\definecolor{drawColor}{RGB}{0,0,0}

\node[text=drawColor,anchor=base,inner sep=0pt, outer sep=0pt, scale=  0.80] at ( 31.97, 22.12) {0.04};

\node[text=drawColor,anchor=base,inner sep=0pt, outer sep=0pt, scale=  0.80] at ( 68.98, 22.12) {0.06};

\node[text=drawColor,anchor=base,inner sep=0pt, outer sep=0pt, scale=  0.80] at (105.99, 22.12) {0.08};

\node[text=drawColor,anchor=base,inner sep=0pt, outer sep=0pt, scale=  0.80] at (142.99, 22.12) {0.10};
\end{scope}
\begin{scope}
\path[clip] (  0.00,  0.00) rectangle (158.99,129.00);
\definecolor{drawColor}{RGB}{0,0,0}

\node[text=drawColor,anchor=base,inner sep=0pt, outer sep=0pt, scale=  0.80] at ( 82.36,  7.06) {$\sigma$};
\end{scope}
\end{tikzpicture}
      \end{subfigure}
      \caption{Size of the GLR and DiD tests under violations of Assumptions~\ref{ass:approxpar}~and~\ref{ass:continuity}}
      \label{fig:app_size_sim}
\end{figure}

We next examine the size of the GLR test when Assumption~\ref{ass:approxpar} or~\ref{ass:continuity} fails in two additional simulation exercises. We follow the baseline setup of the power study described in Section~\ref{subsec:illustration}, but compare our approach to a conventional DiD-based t-test that ignores approximation uncertainty and rejects whenever $|\hat \beta_t| / (\bm e'V_t\bm e/n)^{1/2}> q_{1-\alpha/2}(N(0,1))$. 
To focus on validity, we report the size of both tests at each value of $\sigma$ on the grid. The first exercise investigates departures from the continuity restriction in Assumption~\ref{ass:continuity}. We replace the Gaussian first differences of the approximation errors with independent draws from either a $\mathrm{t}_5$ distribution or a Rademacher distribution, and scale them to have variance $\sigma^2$ at each grid point. As in the power study, this exercise considers the first post-treatment period, $t=1$. The second exercise investigates departures from the locally vanishing approximation bias condition in Assumption~\ref{ass:approxpar} by adding a linear drift with slope $\sigma$ to the Gaussian approximation errors. As a consequence, the post-treatment DiD estimator is distributed as $\hat\beta_t\sim N(\tau_t + \sigma t/\sqrt{n}, (\sigma^2t + \bm e 'V_t\bm e)/n)$ and therefore carries a bias on top of the approximation uncertainty. For this exercise, we test the null of no treatment effect at horizons $t=1, 2, 4$.

Both exercises show that the GLR test is fairly robust to violations of Assumptions~\ref{ass:approxpar} and~\ref{ass:continuity}.
Panels A--C of Figure~\ref{fig:app_size_sim} report the results of the first exercise.
Panel A confirms that, with Gaussian approximation errors, the GLR test controls size at every level of approximation uncertainty, whereas the conventional test does not.
In Panel B, the heavier tails of the $\mathrm{t}_5$-distributed approximation errors cause only minor size distortions in our test, and only at large values of $\sigma^2$.
In Panel C, the approximation errors never exceed $\sqrt{2}\sigma$ in magnitude, so our test, which is calibrated to Gaussian errors, becomes conservative.
Panels D--F show the effect of a linear drift in the approximation errors at different post-treatment horizons. At $t=1$ and $t=2$, the GLR test controls size despite the systematic bias: because the drift also appears in the pre-treatment periods, our confidence interval widens appropriately near the baseline period. Further from the baseline, the bias dominates, and the GLR test loses size control. Across all settings, the conventional DiD-based t-test has substantial size distortions.

\end{document}